\documentclass[12pt]{article}
\pdfoutput=1
\usepackage{amsmath,amssymb,amsthm,mathtools,bm,mathdots,mathrsfs,xfrac}
\usepackage{graphicx,float,array,multirow,multicol,rotfloat,caption,subcaption,booktabs}
\usepackage{enumerate,parskip,adjustbox}
\usepackage[shortlabels]{enumitem}
\usepackage[normalem]{ulem}
\usepackage{xcolor}
\usepackage{pdflscape}
\usepackage{rotating}
\usepackage{empheq}

\usepackage{geometry}
\usepackage{dsfont}
\usepackage{pifont}
\DeclareSymbolFont{largesymbolsA}{U}{jkpexa}{m}{n}
\SetSymbolFont{largesymbolsA}{bold}{U}{jkpexa}{bx}{n}
\DeclareMathSymbol{\varprod}{\mathop}{largesymbolsA}{16}

\usepackage[vcentermath]{youngtab}
\usepackage[boxsize=.8em]{ytableau}
\usepackage[all]{xy}
\usepackage{tikz,tikz-cd}
\usetikzlibrary{arrows,shapes.misc,positioning,decorations.pathmorphing,decorations.markings,decorations.pathreplacing,matrix,patterns,backgrounds,calc}
\usepackage{pgfplots}
\pgfplotsset{compat=1.18}
\usepgfplotslibrary{fillbetween}

\tikzset{
    scale cd/.style={every label/.append style={scale=#1}, cells={nodes={scale=#1}}},
    gauge/.style={rounded rectangle, draw=black!100, thick, minimum size=2mm}, 
    gaugeD/.style={rounded rectangle, draw=black!100,double,thick,minimum size=2mm},  
    empty/.style={rounded rectangle, draw=white!100, thick, minimum size=2mm}, 
    flavor/.style={rectangle, draw=black!100, thick, minimum size=2mm},
    flavorD/.style={rectangle, draw=black!100, double,thick, minimum size=2mm},
    node/.style={circle, thick, draw=black!100,fill=white!100,  minimum size=2mm, inner sep=0pt},
    sqnode/.style={rectangle, thick, draw=black!100,fill=white!100,  minimum size=2mm, inner sep=0pt},
    sonode/.style={circle, thick, draw=black!100,fill=red!100,  minimum size=2mm, inner sep=0pt},
    spnode/.style={circle, thick, draw=black!100,fill=blue!100,  minimum size=2mm, inner sep=0pt},
    fnode/.style={rectangle, thick, draw=black!100,fill=white!100,  minimum size=2mm, inner sep=0pt},
    tnode/.style={rounded rectangle, outer sep=0pt, thick, minimum size=2mm},
    brace/.style={decoration={brace, mirror},decorate},
    ncbar angle/.initial=90,
    ncbar/.style={
        to path=(\tikztostart)
        -- ($(\tikztostart)!#1!\pgfkeysvalueof{/tikz/ncbar angle}:(\tikztotarget)$)
        -- ($(\tikztotarget)!($(\tikztostart)!#1!\pgfkeysvalueof{/tikz/ncbar angle}:(\tikztotarget)$)!\pgfkeysvalueof{/tikz/ncbar angle}:(\tikztostart)$)
        -- (\tikztotarget)
    },
    ncbar/.default=0.5cm,
    square left brace/.style={ncbar=0.2cm},
    square right brace/.style={ncbar=-0.2cm},
    snake it/.style={decorate, decoration={snake, amplitude=.4mm, segment length=2mm, post length=0mm,pre length=0mm}}
}

\usepackage[numbers,sort&compress]{natbib}
\usepackage{csquotes}
\usepackage{hhline}
\usepackage{longtable}
\usepackage{listings}
\graphicspath{{figs/}}

\lstdefinestyle{mqpython}{
    language=Python,
    basicstyle=\ttfamily\footnotesize,
    keywordstyle=\color{blue!80!black}\bfseries,
    commentstyle=\color{green!50!black}\itshape,
    stringstyle=\color{purple!80!black},
    showstringspaces=false,
    breaklines=true,
    frame=single,
    rulecolor=\color{black!25},
    backgroundcolor=\color{black!2},
    xleftmargin=1em,
    xrightmargin=1em,
    aboveskip=0.8em,
    belowskip=0.8em,
    columns=flexible
}
\lstdefinestyle{mqoutput}{
    basicstyle=\ttfamily\footnotesize,
    showstringspaces=false,
    breaklines=true,
    frame=single,
    rulecolor=\color{black!15},
    backgroundcolor=\color{white},
    xleftmargin=1em,
    xrightmargin=1em,
    aboveskip=0.4em,
    belowskip=0.8em,
    columns=flexible
}
\usepackage[hidelinks,linktocpage]{hyperref}
\usepackage[capitalise,sort]{cleveref}

\hypersetup{
	pdftitle={MQTools: A Python module for N=4 3d Superconformal Field Theories},
	pdfauthor={Alessandro Mininno},
	pdfsubject={hep-th},
	pdfcreator={pdfLaTex},
	pdfproducer={LaTex},
	pdfkeywords={},
	colorlinks=true,
    urlcolor=blue,
    anchorcolor=blue,
    citecolor=purple,
    filecolor=blue,
    linkcolor=orange,
    menucolor=blue,
    linktocpage=true
}

\crefname{figure}{Figure}{Figures}
\crefname{table}{Table}{Tables}
\crefname{definition}{Definition}{Definitions}
\crefname{proposition}{Proposition}{Propositions}
\crefname{claim}{Claim}{Claims}
\crefname{conjecture}{Conjecture}{Conjectures}

\numberwithin{equation}{section}
\allowdisplaybreaks[1]
\tikzset{
  gtp edge/.style={line width=0.85pt,black},
  black point/.style={circle,fill=black,draw=black,minimum size=5.4pt,inner sep=0pt},
  white point/.style={circle,fill=white,draw=black,line width=0.85pt,
                      minimum size=5.4pt,inner sep=0pt},
  dots label/.style={fill=white,inner xsep=1.5pt,inner ysep=0.6pt,
                     font=\footnotesize},
  block brace/.style={decorate,decoration={brace,amplitude=5pt},line width=0.7pt}
}

\makeatletter
\def\myrotate{\ifodd\c@page\else+\fi 90}
\g@addto@macro{\landscape}{\PLS@Rotate{\myrotate}}
\makeatother

\newcommand{\Lpagenumber}{\ifdim\textwidth=\linewidth\else\bgroup
	\dimendef\margin=0 
	\ifodd\value{page}\margin=\oddsidemargin
	\else\margin=\evensidemargin
	\fi
	\raisebox{\dimexpr -3\topmargin-\headheight-\headsep-0.5\linewidth}[0pt][0pt]{%
		\rlap{\hspace{\dimexpr \margin+\textheight+3\footskip}%
			\llap{\rotatebox{90}{\hspace{-4.5cm}\thepage\hfill}}}}%
	\egroup\fi}
\AddToHook{shipout/background}{\Lpagenumber}%

\theoremstyle{plain}
\newtheorem*{thm*}{Theorem}

\DeclareMathOperator{\UU}{U}
\DeclareMathOperator{\SU}{SU}
\DeclareMathOperator{\SO}{SO}

\DeclareMathOperator{\GL}{GL}
\DeclareMathOperator{\Sp}{Sp}
\DeclareMathOperator{\USp}{USp}

\DeclareMathOperator{\rank}{rank}

\DeclareMathOperator{\adj}{Ad}

\DeclareMathOperator{\sign}{sign}

\DeclareMathOperator{\im}{Im}
\DeclareMathOperator{\Tr}{Tr}

\def\uu{\mathfrak{u}}
\def\su{\mathfrak{su}}
\def\sl{\mathfrak{sl}}

\def\so{\mathfrak{so}}

\def\usp{\mathfrak{usp}}
\def\fg{\mathfrak{g}}

\newcommand{\CC}{\mathbb{C}}

\newcommand{\ZZ}{\mathbb{Z}}
\newcommand{\FF}{\mathbb{F}}
\newcommand{\ID}{\mathds{1}}

\newcommand{\coma}{\ensuremath{\,,\quad}}
\newcommand{\fstop}{\ensuremath{\,.}}

\newcommand{\UV}{\text{UV}}
\newcommand{\IR}{\text{IR}}

\newcommand{\ii}{{\rm i}}

\newcommand{\PE}{\text{PE}}
\newcommand{\PL}{\text{PL}}
\newcommand{\HS}{\text{HS}}
\newcommand{\sslash}{\mathbin{/\mkern-6mu/}}

\newcommand{\mailref}[1]{\href{mailto:#1}{\color{black}\nolinkurl{#1}}}


\begin{document}

\begin{titlepage}
\begin{center}
\vspace{1.7cm}
{\LARGE\bfseries \texttt{MQTools}: A Python module for 3d $\mathcal{N}=4$ Superconformal Field Theories}
\vspace{0.4cm}

{\large Alessandro Mininno}\\
\vspace{.6cm}

{Department of Physics, University of Wisconsin--Madison,\\1150 University Avenue, Madison, WI 53706, USA}\par
\vspace{.2cm}

\scalebox{0.8}{\tt\mailref{mininno@physics.wisc.edu}}
\vspace{0.3cm}

\textbf{Abstract}
\end{center}

\vspace{0.3cm}
\noindent \texttt{MQTools} is a Python package for the study of three-dimensional $\mathcal{N}=4$ quiver gauge theories. It contains tools to define framed and unframed quivers admitting classical and exceptional gauge groups. In the current version of \texttt{MQTools}, the user is able to define quivers, classify them, and compute their Higgs and Coulomb branch Hilbert series. Moreover, it includes a self-contained module for Lie algebras and compact Lie groups that, together with character-decomposition routines, makes it possible to identify the flavor symmetries of a gauge theory. Further functions are described in the main text, as well as in the \href{https://www.amininno.com/mqtools/}{online documentation}. The package is open-source and in continuous development, available on \href{https://github.com/alexmininno/mqtools}{GitHub}.

\vspace{1cm}
\vfill 
\end{titlepage}

\tableofcontents
\bigskip\medskip
\hrule
\bigskip\bigskip

\section{Introduction}\label{sec:intro}

In a three-dimensional $\mathcal{N}=4$ gauge theory, the moduli space of supersymmetric vacua contains two hyperk\"ahler cones, the Higgs branch $\mathcal{M}_H$ and the Coulomb branch $\mathcal{M}_C$ \cite{Intriligator:1996ex,Hanany:1996ie,deBoer:1996mp}. Here, $\mathcal{M}_H$ is a hyperk\"ahler quotient \cite{Hitchin:1986ea} and receives no quantum corrections \cite{Argyres:1996eh,Intriligator:1996ex}. On the other hand, $\mathcal{M}_C$ receives both perturbative and non-perturbative corrections from monopole operators \cite{Seiberg:1996nz,Borokhov:2002ib,Borokhov:2002cg,Gaiotto:2008ak,Bullimore:2015lsa}, while 3d mirror symmetry exchanges $\mathcal{M}_H$ and $\mathcal{M}_C$ between dual SCFTs in the infrared \cite{Intriligator:1996ex,Hanany:1996ie}. Beyond three dimensions, the Higgs branch of eight-supercharge SCFTs in $4 \le d \le 6$ dimensions has been studied through brane constructions and geometric engineering \cite{Gaiotto:2009we,Benini:2010uu,Chacaltana:2012zy,Cremonesi:2015lsa,Ferlito:2017xdq,Mekareeya:2017jgc,Cabrera:2018jxt,Hanany:2018uhm,Cabrera:2019izd,Cabrera:2019dob,Bourget:2019aer,Bourget:2020gzi,Closset:2020scj,Carta:2021whq,vanBeest:2021xyt,Bourget:2023uhe,Giacomelli:2024ycb,Giacomelli:2025zqn}.\footnote{See \cite{Akhond:2021xio,Argyres:2022mnu} for reviews of higher-dimensional SCFTs.} Most such SCFTs lack a conventional Lagrangian. We can nevertheless study the Higgs branch of a strongly coupled theory $\mathcal{T}$ (or one of its hyperk\"ahler cones) by finding a 3d $\mathcal{N}=4$ quiver $Q$, known as a magnetic quiver \cite{Hanany:1996ie,Ferlito:2017xdq,Cabrera:2018jxt,Cabrera:2019izd}, whose Coulomb branch satisfies
\begin{equation}\label{eq:mq_isomorphism}
\mathcal{M}_H(\mathcal{T}) \cong \mathcal{M}_C(Q) \fstop
\end{equation}

We first check the balance of each gauge node in $Q$ \cite{Gaiotto:2008ak}. The Hilbert series of the chiral ring is then computed from the monopole formula on $\mathcal{M}_C(Q)$ \cite{Cremonesi:2013lqa} or the Molien--Weyl contour integral on $\mathcal{M}_H(Q)$ \cite{Benvenuti:2006qr,Feng:2007ur,Gray:2008yu,Benvenuti:2010pq}, including discrete gaugings and wreathed quivers \cite{Bourget:2018ond,Bourget:2020bxh,Arias-Tamargo:2021ppf,Lawrie:2025exx}. Refined Hilbert series carry further information about symmetries and vacuum phases. From the refined expansion, one reads off the flavor algebra and decomposes operators into Weyl characters or Highest Weight Generating (HWG) functions \cite{Hanany:2014dia}, while quiver subtractions \cite{Cabrera:2018ann,Bourget:2019aer} and Fayet--Iliopoulos (FI) deformations \cite{vanBeest:2021xyt,Bourget:2023uhe,Giacomelli:2024ycb} trace out the symplectic stratification of the moduli space and its renormalization-group (RG) flows. In practice, however, physicists often divide these steps between Mathematica notebooks for Hilbert series and packages such as \texttt{LieART} \cite{Feger:2012bs,Feger:2019tvk} or \texttt{GroupMath} \cite{Fonseca:2020vke} for character decompositions. Quiver subtractions are often drawn by hand. Translating polynomials between Slansky \cite{Slansky:1981yr} and Bourbaki conventions for Dynkin labels, or between half-integer and integer gradings of the R-charge, becomes error-prone and impractical when one scans large families of quivers.

We developed \texttt{MQTools} to perform all of these calculations in a single Python package where optional arguments select the conventions and the algebraic building blocks can be used on their own for independent checks. The package also writes outputs to Mathematica (\texttt{.to\_\allowbreak{}mathematica()}) and to LaTeX or TikZ (\texttt{.to\_\allowbreak{}latex()} and \texttt{.to\_\allowbreak{}tikz()}), simplifying comparisons with existing Mathematica notebooks.

\texttt{v1.0.0} of \texttt{MQTools} will be released together with an upcoming study of Class $\mathcal{S}$ theories and their permutation orbifolds \cite{Lawrie:2026xxx}, while the current version is labeled as \texttt{v0.8.0}.\footnote{During the final steps of development, \texttt{QuiverLab} \cite{Zhong:2026yrv} appeared with similar goals, and \texttt{MQTools} reproduces $1{,}639/1{,}639$ ($100\%$) of the Hilbert series tabulated in its catalog. We thank the author of \cite{Zhong:2026yrv} for making this catalog of $1{,}639$ quivers available. The converted archive in \texttt{.mqdb} format is distributed in the repository.} It complements browser tools (QuiverLab \cite{Zhong:2026yrv}) and Mathematica packages for Lie algebras (LieART \cite{Feger:2012bs,Feger:2019tvk} and GroupMath \cite{Fonseca:2020vke}), as well as general algebra systems (SageMath \cite{Sagemath} and LiE \cite{LiE}, or GAP/SLA \cite{GAP4,SLA}) and Macaulay2 \cite{M2}. In the \href{https://github.com/alexmininno/mqtools}{GitHub} repository, a test suite in \texttt{tests/} checks all $240$ public symbols against closed-form Hilbert series on both branches, mirror dualities, identities for Weyl characters and HWGs, obstructions from discrete anomalies, and quiver-subtraction rules. The \href{https://www.amininno.com/mqtools/}{online documentation} ($19$ guides and a function reference) accompanies the repository, together with $20$ tutorials in Python and Jupyter notebooks.

In the following sections, we illustrate the main capabilities of \texttt{MQTools} (summarized in \Cref{tab:architecture}) through worked examples. Complete lists of functions and options are given in the \href{https://www.amininno.com/mqtools/}{online documentation}.

Let us start with the self-mirror quiver $T[\SU(3)]$ in \Cref{fig:tsu3}, checking its mirror Hilbert series and $\su(3)$ HWG:
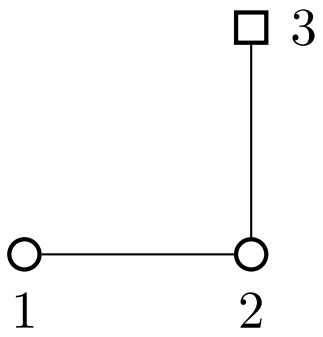
\begin{figure}[ht!]
\centering
\begin{tikzpicture}[baseline=0,font=\footnotesize]
    \node[node, label=below:{$1$}] (n0) at (0.0, 0.0) {};
    \node[node, label=below:{$2$}] (n1) at (1.5, 0.0) {};
    \node[sqnode, label=right:{$3$}] (n2) at (1.5, 1.5) {};
    \draw (n0) -- (n1);
    \draw (n1) -- (n2);
\end{tikzpicture}
\caption{The quiver $T[\SU(3)] = \UU(1) - \UU(2) - [\UU(3)]$, generated by \texttt{mq.t\_su(3).to\_tikz()}.}
\label{fig:tsu3}
\end{figure}
\begin{lstlisting}[style=mqpython]
import mqtools as mq
q = mq.t_su(3)
hs_ref = q.coulomb_hs(order=2, refined=True)
alg = hs_ref.identify_algebra()["algebra"]
hwg_pl = hs_ref.to_hwg("A2", ["m1", "m2"]).pl()
orbs = [o.label for o in mq.hasse_diagram(q).identify_nilpotent_orbit("A2")]
print("Mirror symmetry (order 4):", q.coulomb_hs(order=4) == q.higgs_hs(order=4))
print("Resummed Hilbert series  :", q.coulomb_hs(order=8).resum())
print("Global symmetry & HWG PL :", alg, "->", hwg_pl)
print("Nilpotent orbit in A2    :", orbs)
\end{lstlisting}
\begin{lstlisting}[style=mqoutput]
Mirror symmetry (order 4): True
Resummed Hilbert series  : (1 + 2*t + 2*t**2 + t**3)/(1 - t)**6
Global symmetry & HWG PL : A2 -> m1*m2*t + m1*m2*t**2
Nilpotent orbit in A2    : ['[3]']
\end{lstlisting}

\begin{table}[t!]
\centering
\renewcommand{\arraystretch}{1.18}
\scriptsize
\setlength{\tabcolsep}{4pt}
\begin{tabular}{@{}>{\raggedright\arraybackslash}p{0.20\textwidth}>{\raggedright\arraybackslash}p{0.31\textwidth}>{\raggedright\arraybackslash}p{0.21\textwidth}>{\raggedright\arraybackslash}p{0.23\textwidth}@{}}
\toprule
\textbf{Section \& Domain} & \textbf{Physical \& Mathematical Scope} & \textbf{Main Functions} & \textbf{Online Guides} \\
\midrule
\textbf{\Cref{sec:quivers}: Quiver Construction \& Balance} & Classical/exceptional gauge and flavor nodes, tensor and hyperedge matter, unframing, plotting and TikZ export, balance and branch dimensions & \texttt{Quiver}, \texttt{classify\_\allowbreak{}quiver}, \texttt{.unframe}, \texttt{.to\_tikz} & \href{https://www.amininno.com/mqtools/guides/01_quiver_construction/}{01: Quiver Construction}, \href{https://www.amininno.com/mqtools/guides/02_topology_and_symmetries/}{02: Topology \& Symmetries}, \href{https://www.amininno.com/mqtools/guides/16_exotic_gauge_groups/}{16: Exotic Gauge Groups} \\
\textbf{\Cref{sec:lie_algebras}: Lie Algebras, Orbits \& Punctured Quivers} & Bourbaki/Slansky root systems, branching rules, Kac automorphisms, Chevalley lifts, compact global forms, Stiefel--Whitney obstructions, nilpotent orbits, $T_\rho^\sigma[G]$ \& Class $\mathcal{S}$ stars & \texttt{irrep}, \texttt{kac\_\allowbreak{}automorphisms}, \texttt{lifting\_\allowbreak{}obstruction}, \texttt{t\_rho\_\allowbreak{}sigma}, \texttt{star\_\allowbreak{}quiver} & \href{https://www.amininno.com/mqtools/guides/08_lie_algebras_and_reps/}{08: Lie Algebras}, \href{https://www.amininno.com/mqtools/guides/09_branching_rules/}{09: Branching Rules}, \href{https://www.amininno.com/mqtools/guides/11_nilpotent_orbits/}{11: Nilpotent Orbits}, \href{https://www.amininno.com/mqtools/guides/14_twisted_affine_algebras/}{14: Twisted Affine}, \href{https://www.amininno.com/mqtools/guides/15_global_lie_groups/}{15: Global Lie Groups} \\
\textbf{\Cref{sec:hilbert_series}: Hilbert Series, Gauging \& Wreathing} & Plethystic functions, Pad\'e resummation, monopole and Molien--Weyl series, continuous/discrete gauging, $\mathrm{Aut}(Q)$ subgroups and wreathing & \texttt{SeriesResult}, \texttt{.coulomb\_hs}, \texttt{.higgs\_hs}, \texttt{.wreathed\_hs}, \texttt{integrate\_\allowbreak{}series} & \href{https://www.amininno.com/mqtools/guides/03_hilbert_series/}{03: Hilbert Series}, \href{https://www.amininno.com/mqtools/guides/04_plethystics/}{04: Plethystics}, \href{https://www.amininno.com/mqtools/guides/05_monopole_building_blocks/}{05: Monopole Blocks}, \href{https://www.amininno.com/mqtools/guides/06_gauging_and_integration/}{06: Gauging}, \href{https://www.amininno.com/mqtools/guides/07_wreathing/}{07: Wreathing}, \href{https://www.amininno.com/mqtools/guides/18_parallel_hilbert_series/}{18: Parallel HS} \\
\textbf{\Cref{sec:symmetry_hwg}: Global Symmetries \& HWGs} & Flavor algebra identification, free-hypermultiplet stripping, Weyl character expansions, HWG maps & \texttt{identify\_\allowbreak{}algebra}, \texttt{AlgebraMatch}, \texttt{.to\_hwg}, \texttt{hwg\_to\_hs} & \href{https://www.amininno.com/mqtools/guides/10_global_symmetries_and_hwg/}{10: Global Symmetries \& HWGs} \\
\textbf{\Cref{sec:subtractions_hasse}: Subtractions, Hasse Diagrams \& FI Flows} & Kraft--Procesi quiver subtraction, Hasse diagrams of symplectic leaves, hyperk\"ahler quotients, Fayet--Iliopoulos flows & \texttt{subtract\_\allowbreak{}quiver}, \texttt{hasse\_\allowbreak{}diagram}, \texttt{quotient\_\allowbreak{}subtract}, \texttt{deform\_\allowbreak{}quiver}, \texttt{deformation\_\allowbreak{}diagram} & \href{https://www.amininno.com/mqtools/guides/12_quiver_subtractions/}{12: Quiver Subtractions}, \href{https://www.amininno.com/mqtools/guides/13_hasse_diagrams/}{13: Hasse Diagrams} \\
\textbf{\Cref{sec:databases_classification}: Catalogs, RG-Flow Scans \& \texttt{.mqdb} Files} & Graph-shape checks, star catalogs in Class $\mathcal{S}$ and catalogs of connected quivers with $n$ unitary nodes, FI-deformation scans through non-star intermediates, \texttt{.mqdb} archives & \texttt{star\_\allowbreak{}quiver\_\allowbreak{}database}, \texttt{connected\_\allowbreak{}quiver\_\allowbreak{}database}, \texttt{run\_bfs\_\allowbreak{}pipeline}, \texttt{Quiver\allowbreak{}Database} & \href{https://www.amininno.com/mqtools/guides/17_catalogs_and_star_mergers/}{17: Catalogs \& Star Mergers}, \href{https://www.amininno.com/mqtools/guides/19_database_io_and_serialization/}{19: \texttt{.mqdb} Databases}, \href{https://www.amininno.com/mqtools/llms.txt}{\texttt{llms.txt}} \\
\bottomrule
\end{tabular}
\caption{Overview of the modules of \texttt{MQTools}, organized by section and paired with the online guides on \href{https://www.amininno.com/mqtools/}{\texttt{amininno.com/mqtools}}.}
\label{tab:architecture}
\end{table}

\subsubsection*{Structure of the Paper}

The paper is organized as follows. In \Cref{sec:quivers}, we introduce quiver construction and plotting in \texttt{MQTools}, together with balance classification. \Cref{sec:lie_algebras} describes the module for Lie algebras and compact groups, covering root systems (finite and twisted affine) and branching rules, as well as global forms and nilpotent orbits. We then present in \Cref{sec:hilbert_series} the plethystic routines for Coulomb and Higgs branch Hilbert series (including Pad\'e resummations), as well as continuous or discrete flavor gauging and quiver wreathing. \Cref{sec:symmetry_hwg} covers the identification of flavor algebras and expansions in Weyl characters or HWGs, while \Cref{sec:subtractions_hasse} treats quiver subtractions and hyperk\"ahler quotients together with FI deformations, and \Cref{sec:databases_classification} details catalog generation in the \texttt{.mqdb} format. Finally, \Cref{sec:future} outlines planned extensions.

\subsubsection*{Installation}

\texttt{MQTools} requires Python $\ge 3.11$.\footnote{We have developed it using Python 3.13.} For daily work, we create a separate working directory and install \texttt{MQTools} as a package into its virtual environment from PyPI or from GitHub, using either \texttt{venv} with \texttt{pip} or \texttt{uv} (see the \href{https://www.amininno.com/mqtools/getting_started/installation/}{Installation} guide online for optional dependencies):
\begin{lstlisting}[style=mqoutput]
mkdir my_project && cd my_project
python3 -m venv .venv && source .venv/bin/activate   # Option A: venv + pip
pip install mqtools   # or git+https://github.com/alexmininno/mqtools.git
uv init --python 3.13                                # Option B: uv project
uv add mqtools        # or git+https://github.com/alexmininno/mqtools.git
\end{lstlisting}
Since \texttt{ipykernel} is included among the core dependencies, \texttt{python -m ipykernel\allowbreak{} install --user --name my\_project} registers that environment for Jupyter notebooks as well.

If one instead wishes to run the tutorials and \texttt{tests/} suite or modify the package source, cloning the repository sets up an editable environment:
\begin{lstlisting}[style=mqoutput]
git clone https://github.com/alexmininno/mqtools.git && cd mqtools
uv sync --all-extras                     # or: pip install -e ".[dev]"
uv run pytest -m "not slow"              # run the test suite (or uv run pytest)
uv run python -m ipykernel install --user \
    --name mqtools --display-name "Python 3 (mqtools)"
\end{lstlisting}

\section{Quiver Construction and Balance Classification}\label{sec:quivers}

\subsection{Defining, Unframing, and Plotting Quivers}\label{subsec:quiver_construction}

In \texttt{mqtools.core}, a quiver $Q = (V_{\text{gauge}} \sqcup V_{\text{flavor}}, E)$ is stored as a \texttt{Quiver} graph whose vertices carry a Lie algebra $\fg_v \in \{A, B, C, D,\allowbreak G_2,\allowbreak F_4,\allowbreak E_6,\allowbreak E_7,\allowbreak E_8\}$, with circles marking gauge nodes and squares flavor nodes. Here, $r_v = \rank(\fg_v)$ denotes the rank. Each vertex $v$ records both $r_v$ (\texttt{node.rank}) and the dimension $N_v$ of its defining representation (\texttt{node.N}).

We can construct a quiver either by listing its nodes and edges or through the string notation, where hyphens denote bifundamental edges and square brackets \texttt{[...]} mark flavor nodes. Unitary nodes accept integer labels such as \texttt{"(3)-[4]"}. For other algebras and global forms ($\UU$ and $\SU$, orthogonal or spin groups $\SO$, $\mathrm{Spin}$, $\mathrm{O}^\pm$, $\mathrm{Pin}^\pm$, symplectic $\USp$, or $G_2$--$E_8$), one writes the group label inside the quiver string itself, such as \texttt{"Spin(7)-[USp(8)]"}, without separate options.\footnote{In low rank, $\SO(1)$ and $\mathrm{O}(1)$ carry $(r_v, N_v) = (0, 1)$, whereas $\SO(2)$ and $\mathrm{O}(2)$ carry $(r_v, N_v) = (1, 2)$, and $\USp(2r_v) \equiv \Sp(r_v)$ has defining dimension $N_v = 2r_v$. The exceptional labels $G_2, F_4, E_6, E_7, E_8$ assign $(r_v, N_v) = (2, 7), (4, 26), (6, 27), (7, 56), (8, 248)$, while the adjoint forms $E_6/\ZZ_3$ and $E_7/\ZZ_2$ are written \texttt{"E6\_Ad"} and \texttt{"E7\_Ad"}.}

Bond multiplicities and non-simply-laced arrows can likewise be specified in strings or adjacency matrices, while self-loops attach adjoint (\texttt{@adj}) or determinant (\texttt{@det}) matter, as well as symmetric (\texttt{@sym}) and antisymmetric (\texttt{@asym}) tensors. Matter fields can also couple three or more nodes. In particular, \texttt{q.add\_\allowbreak{}hyperedge(...)} attaches trifundamental or multilinear hypermultiplets (full or half) \cite{Zhong:2026voe}, as documented in \href{https://www.amininno.com/mqtools/guides/01_quiver_construction/}{Guide~01} and \href{https://www.amininno.com/mqtools/guides/16_exotic_gauge_groups/}{Guide~16} and illustrated in \Cref{subsec:hwg}.

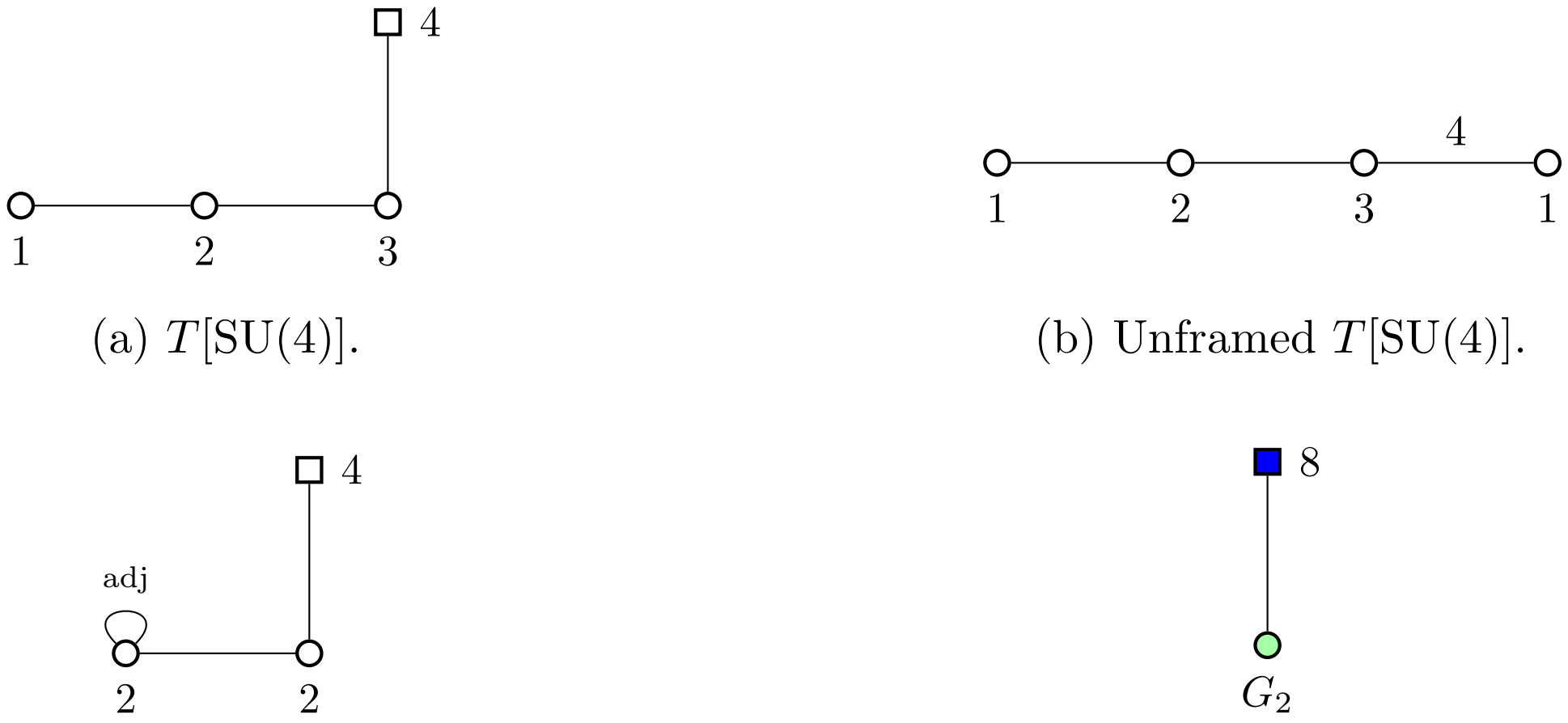
\begin{figure}[t!]
\captionsetup[subfigure]{justification=centering}
\centering
\begin{subfigure}[b]{0.46\textwidth}
\centering
\begin{tikzpicture}[baseline=0,font=\footnotesize]
    \node[node, label=below:{$1$}] (n0) at (0.0, 0.0) {};
    \node[node, label=below:{$2$}] (n1) at (1.5, 0.0) {};
    \node[node, label=below:{$3$}] (n2) at (3.0, 0.0) {};
    \node[sqnode, label=right:{$4$}] (n3) at (3.0, 1.5) {};
    \draw (n0) -- (n1);
    \draw (n1) -- (n2);
    \draw (n2) -- (n3);
\end{tikzpicture}
\caption{$T[\SU(4)]$.}
\label{fig:tsu4_framed}
\end{subfigure}
\hfill
\begin{subfigure}[b]{0.50\textwidth}
\centering
\begin{tikzpicture}[baseline=0,font=\footnotesize]
    \node[node, label=below:{$1$}] (n0) at (0.0, 0.0) {};
    \node[node, label=below:{$2$}] (n1) at (1.5, 0.0) {};
    \node[node, label=below:{$3$}] (n2) at (3.0, 0.0) {};
    \node[node, label=below:{$1$}] (n3) at (4.5, 0.0) {};
    \draw (n0) -- (n1);
    \draw (n1) -- (n2);
    \draw (n2) -- node[midway, above] {$4$} (n3);
\end{tikzpicture}
\vspace{0.35cm}
\caption{Unframed $T[\SU(4)]$.}
\label{fig:tsu4_unframed}
\end{subfigure}

\vspace{0.45cm}

\begin{subfigure}[b]{0.46\textwidth}
\centering
\begin{tikzpicture}[baseline=0,font=\footnotesize]
    \node[node, label=below:{$2$}] (n0) at (0.0, 0.0) {};
    \node[node, label=below:{$2$}] (n1) at (1.5, 0.0) {};
    \node[sqnode, label=right:{$4$}] (n2) at (1.5, 1.5) {};
    \draw (n0) to[out=45, in=135, loop, min distance=5mm] node[above] {$\scriptstyle \text{adj}$} (n0);
    \draw (n0) -- (n1);
    \draw (n1) -- (n2);
\end{tikzpicture}
\caption{$\UU(2)_{\text{adj}} - \UU(2) - [\UU(4)]$.}
\label{fig:quiver_adj}
\end{subfigure}
\hfill
\begin{subfigure}[b]{0.50\textwidth}
\centering
\begin{tikzpicture}[baseline=0,font=\footnotesize]
    \node[node, label=below:{$G_{2}$},fill=green!35] (n0) at (0.0, 0.0) {};
    \node[sqnode, label=right:{$8$},fill=blue] (n1) at (0.0, 1.5) {};
    \draw (n0) -- (n1);
\end{tikzpicture}
\caption{$G_2 - [\USp(8)]$.}
\label{fig:g2_usp8}
\end{subfigure}
\caption{Quiver diagrams generated by \texttt{.to\_tikz()} for the examples constructed in \Cref{subsec:quiver_construction}.}
\label{fig:sec2_quivers}
\end{figure}

Let us compare these ways of defining a quiver on $T[\SU(4)]$ (\Cref{fig:tsu4_framed}). We can construct $T[\SU(4)]$ from the $T_\rho^\sigma[\SU(N)]$ routine, a quiver string, node and edge lists, \texttt{Quiver.linear}, or an adjacency matrix, while \texttt{q1.is\_\allowbreak{}isomorphic(...)} confirms that all five definitions give isomorphic quivers. When a framed quiver of unitary nodes is simply laced and carries no self-loops charged under the overall $\UU(1)$, \texttt{q1.unframe()} (\Cref{fig:tsu4_unframed}) merges all flavor nodes $[\UU(M_f)]$ into a $\UU(1)$ node of edge multiplicity $M_f$ and decouples the overall $\UU(1)$ \cite{Cremonesi:2013lqa,Cabrera:2018ann,Bourget:2019aer,Hanany:2023tvn}, preserving $\mathcal{M}_H$ by Crawley--Boevey's theorem \cite{Crawley-Boevey2001} and $\mathcal{M}_C$ regardless of which gauge node is ungauged \cite[Claim~2 and Appendix~B]{Hanany:2020jzl}:
\begin{lstlisting}[style=mqpython]
q1 = mq.t_su(4)
q2 = mq.Quiver("(1)-(2)-(3)-[4]")
q3 = mq.Quiver([1, 2, 3, "[4]"], [(0, 1), (1, 2), (2, 3)])
q4 = mq.Quiver.linear([1, 2, 3], flavors={2: 4})
adj = [[0, 1, 0, 0], [1, 0, 1, 0], [0, 1, 0, 1], [0, 0, 1, 0]]
q5 = mq.Quiver.from_adjacency(adj, [1, 2, 3, "[4]"])
print("All T[SU(4)] isomorphic:",
      all(q1.is_isomorphic(q) for q in [q2, q3, q4, q5]))
print(q1)
print(q1.unframe())
\end{lstlisting}
\begin{lstlisting}[style=mqoutput]
All T[SU(4)] isomorphic: True
(1) - (2) - (3) - [U(4)]
dim_CB = 6 | dim_HB = 6 | balance = Good (excess: {0:0, 1:0, 2:0})
(1) - (2) - (3) =4= (1)
dim_CB = 6 | dim_HB = 6 | balance = Good (excess: {0:0, 1:0, 2:0, 3:10})
\end{lstlisting}

Self-loops admit the same options. In particular, we can build $\UU(2)_{\text{adj}} - \UU(2) - [\UU(4)]$ (\Cref{fig:quiver_adj}), which carries an adjoint hypermultiplet on its first $\UU(2)$ node, using the \texttt{@adj} suffix, a self-loop \texttt{(0, 0)}, \texttt{.add\_matter(0, "adjoint")}, or a diagonal entry in the adjacency matrix:
\begin{lstlisting}[style=mqpython]
qa1 = mq.Quiver("(2)@adj-(2)-[4]")
qa2 = mq.Quiver([2, 2, "[4]"], [(0, 0), (0, 1), (1, 2)])
qa3 = mq.Quiver([2, 2, "[4]"], [(0, 1), (1, 2)]).add_matter(0, "adjoint")
qa4 = mq.Quiver.from_adjacency([[1, 1, 0], [1, 0, 1], [0, 1, 0]], [2, 2, "[4]"])
print("All adjoint quivers isomorphic:",
      all(qa1.is_isomorphic(q) for q in [qa2, qa3, qa4]))
print(qa1)
\end{lstlisting}
\begin{lstlisting}[style=mqoutput]
All adjoint quivers isomorphic: True
(2)@adj - (2) - [U(4)]
dim_CB = 4 | dim_HB = 8 | balance = Good (excess: {0:2, 1:2})
\end{lstlisting}

In the case of non-unitary or exceptional gauge groups, the string notation follows the same rules, as illustrated below for $G_2 - [\USp(8)]$ (\Cref{fig:g2_usp8}). Here, $G_2$ couples to eight fundamental half-hypermultiplets. Any quiver can then be plotted with Matplotlib (\texttt{q.plot()}) or exported to TikZ (\texttt{q.to\_tikz()}, used throughout \Cref{fig:sec2_quivers}) as well as Mathematica associations (\texttt{q.to\_\allowbreak{}mathematica()}) and JSON or \texttt{.mqdb} archives (\Cref{sec:databases_classification}):
\begin{lstlisting}[style=mqpython]
q_g2 = mq.Quiver("G2-[USp(8)]")
print(q_g2)
m_head, m_tail = q_g2.to_mathematica().split(', "Edges"')
print(f'{m_head},\n  "Edges"{m_tail}')
\end{lstlisting}
\begin{lstlisting}[style=mqoutput]
(G2) - [USp(8)]
dim_CB = 2 | dim_HB = 14 | balance = Good (excess: {0:0})
<|"Nodes" -> {"G2", "[USp(8)]"}, "Adjacency" -> {{0, 1}, {1, 0}},
  "Edges" -> {{0, 1, 1}}, "Hyperedges" -> {}, "FreeHypers" -> 0|>
\end{lstlisting}

\subsection{Balance Classification and Moduli-Space Dimensions}\label{subsec:balance_automorphisms}

For a gauge node $v \in V_{\text{gauge}}(Q)$ with Lie algebra $\fg_v$ coupled to $N_{f,v}$ fundamental hypermultiplets (or $2N_{f,v}$ half-hypermultiplets), the node excess returned by \texttt{compute\_\allowbreak{}excess(q)} (\texttt{q.excess}) extends the balance parameter of \cite{Gaiotto:2008ak,Cremonesi:2013lqa,Bourget:2021jwo} and is given by
\begin{equation}\label{eq:node_excess}
e_v = \begin{cases}
N_{f,v} - 2N_v & \text{for } \fg_v = \uu(N_v)\coma \\
N_{f,v} - 2N_v + 1 & \text{for } \fg_v = \su(N_v)\coma \\
N_{f,v} - N_v + 1 & \text{for } \fg_v = \so(N_v)\coma \\
N_{f,v} - 2r_v - 1 & \text{for } \fg_v = \usp(2r_v)\coma \\
N_{f,v} - s(\fg_v) & \text{for } \fg_v \in \{\fg_2, \mathfrak{f}_4, \mathfrak{e}_6, \mathfrak{e}_7, \mathfrak{e}_8\}\coma
\end{cases}
\end{equation}
where $(s(\fg_2), s(\mathfrak{f}_4), s(\mathfrak{e}_6), s(\mathfrak{e}_7), s(\mathfrak{e}_8)) = (4, 3, 4, 3, 2)$. A node with $e_v = 0$ is called balanced.\footnote{The $+1$ shift on $\su(N_v)$ and the exceptional thresholds $s(\fg_v) = \lfloor (2h^\vee(\fg_v) - 2)/\kappa(\fg_v) \rfloor + 1$ follow from imposing $\Delta(\theta_{\text{long}}^\vee) = \kappa(\fg_v)N_{f,v} - 2(h^\vee(\fg_v) - 1) > 1/2$ on the coroot flux $\theta_{\text{long}}^\vee$ dual to the highest root, where $\kappa(\fg_v) = \tfrac{1}{2}\sum_{w \in V_{\text{fund}}}|\langle w, \theta_{\text{long}}^\vee \rangle|$ equals $1$ on $\su(N_v)$ (\cite{Bourget:2021jwo} writes $b = e_v - 1 \ge -1$) and $(2, 6, 6, 12, 58)$ on $\fg_2$--$\mathfrak{e}_8$ (matching $N_{f,v} > 3$ for $G_2$ and $N_{f,v} > 2$ for $F_4$ in \cite[Section~5.5]{Cremonesi:2013lqa}). On an affine quiver $\fg^{(1)}$ with gauge nodes $\uu(N_i)$ and $\gcd_i N_i = 1$, the balance condition $e_i = 0$ holds if and only if the gauge ranks match the dual comarks $N_i = a_i^\vee$ rather than the Kac marks $a_i$ (\Cref{sec:lie_algebras}). Therefore, \texttt{mq.affine\_\allowbreak{}dynkin\_\allowbreak{}quiver} sets $N_i = a_i^\vee$ so that $\dim_{\mathbb{H}}\mathcal{M}_C(\fg^{(1)}) = h^\vee - 1$ \cite{Cremonesi:2014xha}.} Nodes with $e_v > 0$ are called overbalanced, whereas nodes with $e_v < 0$ are called underbalanced.

From \eqref{eq:node_excess}, \texttt{classify\_\allowbreak{}quiver(q)} (\texttt{q.status}) classifies a unitary quiver as good when every gauge node satisfies $e_v \ge 0$, so that monopole operators obey the unitarity bound $\Delta > 1/2$ \cite{Gaiotto:2008ak}. Conversely, the quiver is ugly when $\min_v e_v = -1$ (saturating $\Delta = 1/2$, where a twisted hypermultiplet decouples), whereas any node with $e_v < -1$ drives $\Delta \le 0$ and makes the theory bad (\texttt{Good}, \texttt{Ugly}, and \texttt{Bad}) \cite{Yaakov:2013fza,Assel:2017jgo}.\footnote{On $\su$ as well as $\so$ and $\usp$ nodes, a node is \textit{good} for $e_v \ge 0$, whereas $-1 < e_v < 0$ is \textit{ugly} and $e_v \le -1$ is \textit{bad} (shifted by $+1/2$ on $\mathrm{Spin}(2)$ and $\mathrm{Pin}^\pm(2)$); exceptional nodes require $e_v \ge 0$. On unitary quivers with multiple nodes, this routine also checks monopole fluxes supported on connected subquivers, which can reach $\Delta \le 1/2$ even when every node has $e_v \ge 0$ \cite{Cremonesi:2013lqa,Cremonesi:2014xha}. On orthosymplectic subgraphs where adjacent $\SO(N \ge 3)$ or $\USp(2r)$ nodes do not alternate, it uses the submodularity of $\Delta(\bm{m})$ to minimize $2\Delta(\bm{m})$ over diagonal fluxes of rank $1$ on connected subsets of nodes, identifying $\Delta \le 0$ configurations such as two balanced $\USp(2)$ nodes coupled by a full hypermultiplet in the bifundamental \cite{Gaiotto:2008ak} while keeping overbalanced pairs coupled by two such hypermultiplets good \cite[Sections~3.4--3.5]{Akhond:2022jts}. See \href{https://www.amininno.com/mqtools/guides/02_topology_and_symmetries/}{Guide~02} and Tutorial~02 for details.}

In 4d $\mathcal{N}=2$ gauge theories, marginality of the gauge coupling imposes the one-loop $\beta$-function bound $\sum_{\text{full}} T_v(R_i) + \tfrac{1}{2}\sum_{\text{half}} T_v(\tilde{R}_j) \le h^\vee(G_v)$ on the Dynkin indices $T_v$ and excludes charged $\UU(1)$ factors \cite{Bhardwaj:2013qia}. Three-dimensional $\mathcal{N}=4$ couplings instead carry mass dimension $[g_{3\text{d}}^2] = 1$, making every Lagrangian gauge theory asymptotically free in the $\UV$ and replacing that bound with the monopole bound $\Delta(\bm{m}) > 1/2$ \cite{Gaiotto:2008ak}. Assuming complete Higgsing, \texttt{q.dim\_cb} and \texttt{q.dim\_hb} compute the quaternionic dimensions of the Coulomb and Higgs branches from
\begin{equation}\label{eq:moduli_dims}
\begin{aligned}
\dim_{\mathbb{H}}\mathcal{M}_C(Q) &= \sum_{v \in V_{\text{gauge}}} r_v - n_{\text{decouple}} \coma \\
\dim_{\mathbb{H}}\mathcal{M}_H(Q) &= \frac{1}{2}\dim_{\CC}\mathcal{R}_{\text{half}} - \dim(G) + n_{\text{decouple}} + h_{\text{free}} \coma
\end{aligned}
\end{equation}
where $\dim(G) = \sum_{v \in V_{\text{gauge}}}\dim(\fg_v)$ counts the $\mathcal{N}=4$ vector multiplets and $\mathcal{R}_{\text{half}}$ is the pseudo-real representation of all half-hypermultiplets entering the Molien--Weyl integrand \eqref{eq:molien_weyl}. Here, $n_{\text{decouple}}$ counts decoupled $\UU(1)$ factors acting as the identity on all matter fields, while $h_{\text{free}} = \text{\texttt{q.free\_hypers}}$ counts free hypermultiplets. Non-simply-laced bonds require a separate check in \eqref{eq:moduli_dims}. Whereas full hypermultiplets \cite{Nakajima:2015txa,Braverman:2016wma} and half-hypermultiplets in $\mathcal{R}_{\text{half}}$ define both $\mathcal{M}_C$ and $\mathcal{M}_H$ in 3d $\mathcal{N}=4$, directed bonds with $|q_v| > 1$ on non-abelian nodes represent folded or orientifold quivers \cite{Bourget:2020bxh,Bourget:2021xex} without a Lagrangian Higgs branch in 3d, leaving $\dim_{\mathbb{H}}\mathcal{M}_H$ undefined (\texttt{q.dim\_hb} is \texttt{None}) \cite{Cremonesi:2014xha}.

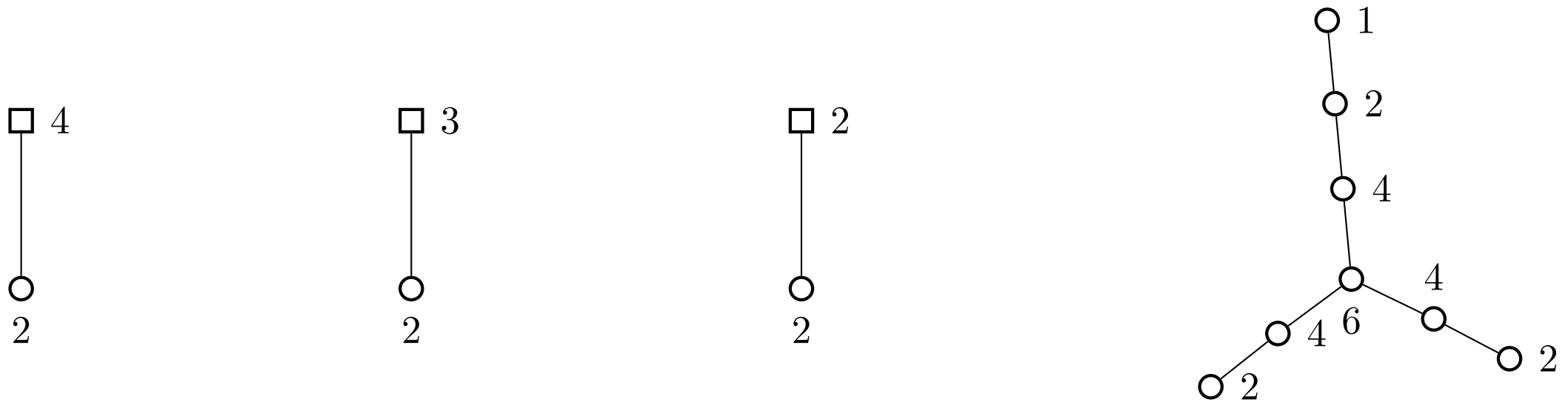
\begin{figure}[t!]
\captionsetup[subfigure]{justification=centering}
\centering
\begin{subfigure}[b]{0.19\textwidth}
\centering
\begin{tikzpicture}[baseline=0,font=\footnotesize]
    \node[node, label=below:{$2$}] (n0) at (0.0, 0.0) {};
    \node[sqnode, label=right:{$4$}] (n1) at (0.0, 1.5) {};
    \draw (n0) -- (n1);
\end{tikzpicture}
\vspace{0.55cm}
\caption{\texttt{Good}, $e=0$.}
\label{fig:sqcd_good}
\end{subfigure}
\hfill
\begin{subfigure}[b]{0.19\textwidth}
\centering
\begin{tikzpicture}[baseline=0,font=\footnotesize]
    \node[node, label=below:{$2$}] (n0) at (0.0, 0.0) {};
    \node[sqnode, label=right:{$3$}] (n1) at (0.0, 1.5) {};
    \draw (n0) -- (n1);
\end{tikzpicture}
\vspace{0.55cm}
\caption{\texttt{Ugly}, $e=-1$.}
\label{fig:sqcd_ugly}
\end{subfigure}
\hfill
\begin{subfigure}[b]{0.19\textwidth}
\centering
\begin{tikzpicture}[baseline=0,font=\footnotesize]
    \node[node, label=below:{$2$}] (n0) at (0.0, 0.0) {};
    \node[sqnode, label=right:{$2$}] (n1) at (0.0, 1.5) {};
    \draw (n0) -- (n1);
\end{tikzpicture}
\vspace{0.55cm}
\caption{\texttt{Bad}, $e=-2$.}
\label{fig:sqcd_bad}
\end{subfigure}
\hfill
\begin{subfigure}[b]{0.37\textwidth}
\centering
\begin{tikzpicture}[baseline=0,font=\footnotesize,scale=0.68]
    \node[node, label=below:{$6$}] (n0) at (0.037, -0.399) {};
    \node[node, label=right:{$4$}] (n1) at (-0.074, 0.788) {};
    \node[node, label=right:{$2$}] (n2) at (-0.178, 1.905) {};
    \node[node, label=right:{$1$}] (n3) at (-0.281, 3.0) {};
    \node[node, label=right:{$4$}] (n4) at (-0.928, -1.114) {};
    \node[node, label=right:{$2$}] (n5) at (-1.809, -1.813) {};
    \node[node, label=above:{$4$}] (n6) at (1.119, -0.922) {};
    \node[node, label=right:{$2$}] (n7) at (2.114, -1.445) {};
    \draw (n0) -- (n1);
    \draw (n0) -- (n4);
    \draw (n0) -- (n6);
    \draw (n1) -- (n2);
    \draw (n2) -- (n3);
    \draw (n4) -- (n5);
    \draw (n6) -- (n7);
\end{tikzpicture}
\caption{Overextended $k=2$ $E_6^{(1)}-\UU(1)$.}
\label{fig:overext_e6}
\end{subfigure}
\caption{Quiver diagrams generated by \texttt{.to\_tikz()} for (a)--(c) $\UU(2)$ SQCD with $N_f = 4, 3, 2$ flavors and (d) the overextended quiver for two $E_6$ instantons, which has $e_v \ge 0$ on every node but is classified as \texttt{Ugly} due to a collective monopole with $\Delta = 1/2$.}
\label{fig:sec2_balance}
\end{figure}

We first check \texttt{q.status} and \eqref{eq:moduli_dims} on $\UU(2)$ SQCD with $N_f \in \{4, 3, 2\}$ fundamental hypermultiplets (\Cref{fig:sqcd_good,fig:sqcd_ugly,fig:sqcd_bad}), where $e = N_f - 4$ steps from $e = 0$ (\texttt{Good}) down to $e = -1$ (\texttt{Ugly}) and $e = -2$ (\texttt{Bad}).

A subtler test case appears in \Cref{fig:overext_e6}. We construct the overextended quiver for two $E_6$ instantons by attaching a $\UU(1)$ node to one outer $\UU(2)$ leg of the $k = 2$ $E_6^{(1)}$ quiver \cite{Cremonesi:2014xha}. Since every node has non-negative excess ($e = 1$ on the $\UU(2)$ node adjacent to $\UU(1)$ and $e = 0$ on the remaining nodes), balance holds on each node (\texttt{mq.validate\_\allowbreak{}excess(q\_e6)} gives \texttt{True}), yet a collective monopole supported on the $k = 2$ $E_6^{(1)}$ subquiver saturates $\Delta = 1/2$ and leads \texttt{q\_e6.status} to classify the theory as \texttt{Ugly}:
\begin{lstlisting}[style=mqpython]
for nf in [4, 3, 2]:
    q = mq.Quiver(f"(2)-[{nf}]")
    print(f"U(2)-[{nf}]: status={q.status:4s}, excess={q.excess[0]:2d}, "
          f"dims=({q.dim_cb}, {q.dim_hb})")
q_e6 = mq.Quiver.star(6, [[4, 2, 1], [4, 2], [4, 2]])
print("k=2 E6^(1)-U(1):", q_e6.status,
      "| validate_excess =", mq.validate_excess(q_e6),
      "| dims =", (q_e6.dim_cb, q_e6.dim_hb))
print("Node excesses  :", q_e6.excess)
\end{lstlisting}
\begin{lstlisting}[style=mqoutput]
U(2)-[4]: status=Good, excess= 0, dims=(2, 4)
U(2)-[3]: status=Ugly, excess=-1, dims=(2, 2)
U(2)-[2]: status=Bad , excess=-2, dims=(2, 0)
k=2 E6^(1)-U(1): Ugly | validate_excess = True | dims = (24, 2)
Node excesses  : {0: 0, 1: 0, 2: 1, 3: 0, 4: 0, 5: 0, 6: 0, 7: 0}
\end{lstlisting}
In the online documentation, further examples of quiver construction and balance checks for orthosymplectic quivers are given in \href{https://www.amininno.com/mqtools/guides/01_quiver_construction/}{Guides~01} and~\href{https://www.amininno.com/mqtools/guides/02_topology_and_symmetries/}{02}, as well as \href{https://www.amininno.com/mqtools/guides/16_exotic_gauge_groups/}{Guide~16}. The corresponding Python tutorials are collected in \texttt{tutorials/}.

\section{Lie Algebras, Global Groups, and Nilpotent Orbits}\label{sec:lie_algebras}

In this section, we describe the modules \texttt{mqtools.\allowbreak{}liealgebras} and \texttt{mqtools.\allowbreak{}generation} underlying the quiver constructions below.

The chiral-ring analysis of a 3d $\mathcal{N}=4$ quiver requires root and weight lattices for Weyl-character decompositions (\Cref{sec:symmetry_hwg}), together with diagram automorphisms for quiver wreathing (\Cref{sec:hilbert_series}). Group centers enter checks of discrete anomalies. Nilpotent orbits, on the other hand, govern both Hasse diagrams (\Cref{sec:subtractions_hasse}) and the construction of $T_\rho^\sigma[G]$ tails or star quivers of Class $\mathcal{S}$ (\Cref{subsec:t_rho_sigma_stars}). Passing character polynomials to Mathematica packages such as \texttt{LieART} \cite{Feger:2012bs,Feger:2019tvk} or \texttt{GroupMath} \cite{Fonseca:2020vke} forces a change of environment and fixes the Slansky root numbering \cite{Slansky:1981yr} throughout the calculation, while omitting both Kac automorphisms and nilpotent orbit closures. We therefore implement these operations for Lie algebras and compact Lie groups in Python inside \texttt{MQTools}.

\subsection{Root Systems, Representations, and Branching Rules}\label{subsec:conventions}

Let us consider a semisimple or reductive Lie algebra $\fg$ of rank $r$, which \texttt{RootSpace} builds from Cartan labels or direct sums such as \texttt{"D5+U1"}. Its simple roots $\{\alpha_1, \dots, \alpha_r\}$ and coroots $\alpha_j^\vee$, dual to the fundamental weights $\omega_i$, satisfy \cite{Bourbaki:1968,Humphreys:1980dw}
\begin{equation}\label{eq:cartan_matrix}
A_{ij} = \frac{2(\alpha_i, \alpha_j)}{(\alpha_j, \alpha_j)} \coma \alpha_j^\vee = \frac{2\alpha_j}{(\alpha_j, \alpha_j)} \coma \langle \omega_i, \alpha_j^\vee \rangle = \delta_{ij} \coma
\end{equation}
so that $\alpha_i = \sum_{j=1}^r A_{ij}\omega_j$.

\texttt{MQTools} orders simple roots according to Bourbaki \cite{Bourbaki:1968} unless \texttt{slansky=True} is passed. Particle-physics tables and \texttt{LieART} instead adopt the Slansky convention \cite{Slansky:1981yr,Feger:2019tvk}, which coincides with Bourbaki on every classical series as well as on $F_4$. On $G_2$, however, they swap root lengths. For the exceptional series $E_r$ ($r \in \{6, 7, 8\}$), Bourbaki numbers the horizontal chain as $(1, 3, 4, \dots, r)$ with node $2$ attached to node $4$, whereas Slansky labels the main chain $(1, 2, \dots, r-1)$ and attaches the branch node $r$ to node $3$. We convert any vector of Dynkin labels $\lambda^{\text{B}}$ to $\lambda^{\text{S}}$ using \texttt{dynkin\_\allowbreak{}bourbaki\_\allowbreak{}to\_\allowbreak{}slansky} (with inverse \texttt{dynkin\_\allowbreak{}slansky\_\allowbreak{}to\_\allowbreak{}bourbaki}) according to
\begin{equation}\label{eq:bourbaki_slansky}
\lambda^{\text{S}} = \begin{cases}
(\lambda_1^{\text{B}}, \lambda_3^{\text{B}}, \lambda_4^{\text{B}}, \dots, \lambda_r^{\text{B}}, \lambda_2^{\text{B}}) & \text{for } \fg = E_r \ (r = 6, 7, 8)\coma \\
(\lambda_2^{\text{B}}, \lambda_1^{\text{B}}) & \text{for } \fg = G_2\coma \\
\lambda^{\text{B}} & \text{otherwise}\fstop
\end{cases}
\end{equation}

An irreducible representation $V(\Lambda)$ of highest weight $\Lambda = \sum_{i=1}^r \lambda_i \omega_i$ ($\lambda_i \in \ZZ_{\ge 0}$) is constructed with \texttt{irrep}, which accepts vectors of Dynkin labels or names such as \texttt{"adjoint"} together with dimension labels carrying conjugation or triality markers (for instance, \texttt{"27*"} or \texttt{"351'"}). Its dimension and Casimir invariants are given by
\begin{equation}\label{eq:weyl_casimir_index}
\dim V(\Lambda) = \prod_{\alpha \in \Phi^+} \frac{(\Lambda + \rho, \alpha)}{(\rho, \alpha)} \coma C_2(\Lambda) = \frac{1}{2}(\Lambda, \Lambda + 2\rho) \coma l(\Lambda) = \frac{2\dim V(\Lambda)}{r_{\fg}\,\dim \fg}\, C_2(\Lambda) \fstop
\end{equation}
Here, $\Phi^+$ denotes the positive-root system with Weyl vector $\rho = \frac{1}{2}\sum_{\alpha \in \Phi^+}\alpha = \sum_{i=1}^r \omega_i$, while the short-root normalization $(\alpha_{\text{short}}, \alpha_{\text{short}}) = 2$ and lacing ratio $r_{\fg} = (\alpha_{\text{long}}, \alpha_{\text{long}})/\allowbreak(\alpha_{\text{short}}, \alpha_{\text{short}}) \in \{1, 2, 3\}$ fix the Dynkin index $l(\Lambda) = 2T(\Lambda)$ so that $l(\text{adj}) = 2h^\vee(\fg)$.

Each representation records \texttt{.dim} together with \texttt{.casimir} and \texttt{.index}. Weight-space multiplicities are determined from Freudenthal's recursion \cite{Freudenthal:1954,Humphreys:1980dw,Moody:1982}, whereas \texttt{r1 * r2} decomposes tensor products $V(\Lambda_1) \otimes V(\Lambda_2)$ into irreducible summands by means of the Brauer--Klimyk character formula \cite{Brauer:1937,klimyk_1967}, as we verify for $\mathfrak{e}_6$ below:
\begin{lstlisting}[style=mqpython]
adj_b = mq.irrep("E6", "adjoint")
adj_s = mq.irrep("E6", "adjoint", slansky=True)
r351, r351p = mq.irrep("E6", "351"), mq.irrep("E6", "351'")
r27, r27b = mq.irrep("E6", "27"), mq.irrep("E6", "27*")
print("E6 adj (B -> S):", tuple(adj_b.highest_weight), "->",
      mq.dynkin_bourbaki_to_slansky("E6", adj_b.highest_weight))
print("351 vs 351'    :", (tuple(r351.highest_weight), r351.casimir),
      "vs", (tuple(r351p.highest_weight), r351p.casimir))
print("27 x 27*       :", (r27 * r27b).by_name, "| Slansky adj:",
      tuple(adj_s.highest_weight))
\end{lstlisting}
\begin{lstlisting}[style=mqoutput]
E6 adj (B -> S): (0, 1, 0, 0, 0, 0) -> (0, 0, 0, 0, 0, 1)
351 vs 351'    : ((0, 0, 1, 0, 0, 0), 50/3) vs ((2, 0, 0, 0, 0, 0), 56/3)
27 x 27*       : {'1': 1, '650': 1, '78': 1} | Slansky adj: (0, 0, 0, 0, 0, 1)
\end{lstlisting}

For subalgebra embeddings $\mathfrak{h} \subset \fg$ in Dynkin's classification of regular \cite{Borel:1949,Dynkin:1957um} and special \cite{Dynkin:1957um,Dynkin:1957dm} subalgebras, \texttt{projection\_\allowbreak{}matrix} builds the weight-restriction map $w \mapsto P w$, while \texttt{.branch\_to} decomposes any representation into $\mathfrak{h}$-multiplets (plotted with \texttt{plot\_dynkin} or \texttt{plot\_branching}). Whenever several inequivalent embeddings exist for the same pair $(\fg, \mathfrak{h})$, \texttt{embedding\_\allowbreak{}index} selects among them.

Let us illustrate both operations on $\mathfrak{e}_6 \to \mathfrak{d}_5 \oplus \uu(1)$ and on the three embeddings $\so(7) \subset \so(8)$ permuted by $D_4$ triality:
\begin{lstlisting}[style=mqpython]
print("E6 27 -> D5+U1 :", mq.irrep("E6", "27").branch_to("D5+U1").names)
for lbl in ["8_v", "8_s", "8_c"]:
    r8 = mq.irrep("SO(8)", lbl)
    tri = [r8.branch_to("SO(7)", embedding_index=k).names for k in range(3)]
    print(f"SO(8) {lbl} -> SO(7):", tri)
\end{lstlisting}
\begin{lstlisting}[style=mqoutput]
E6 27 -> D5+U1 : ['(\\overline{16}_{c}, 1)', '(10_{v}, -2)', '(1, 4)']
SO(8) 8_v -> SO(7): [['7_{v}', '1'], ['8_{s}'], ['8_{s}']]
SO(8) 8_s -> SO(7): [['8_{s}'], ['7_{v}', '1'], ['8_{s}']]
SO(8) 8_c -> SO(7): [['8_{s}'], ['8_{s}'], ['7_{v}', '1']]
\end{lstlisting}

\subsection{Affine Lie Algebras, Kac Automorphisms, and Global Lie Groups}\label{subsec:kac_groups}

\begin{figure}[t!]
\centering
\begin{tikzpicture}[baseline=0,font=\footnotesize]
    \node[node, label=below:{$1$}] (n0) at (0.0, 0.0) {};
    \node[node, label=below:{$2$}] (n1) at (1.5, 0.0) {};
    \node[node, label=below:{$3$}] (n2) at (3.0, 0.0) {};
    \node[node, label=below:{$2$}] (n3) at (4.5, 0.0) {};
    \node[node, label=below:{$1$}] (n4) at (6.0, 0.0) {};
    \draw (n0) -- (n1);
    \draw (n1) -- (n2);
    \draw[snake it] (n2) -- (n3);
    \draw (n3) -- (n4);
\end{tikzpicture}
\caption{The quiver $F_4^{(1)}$ with dual comarks $(1, 2, 3, 2, 1)$ and a $(2, 1)$ bond (wavy line), generated by \texttt{mq.affine\_\allowbreak{}dynkin\_\allowbreak{}quiver("F4").\allowbreak{}to\_tikz()}.}
\label{fig:f4_affine}
\end{figure}
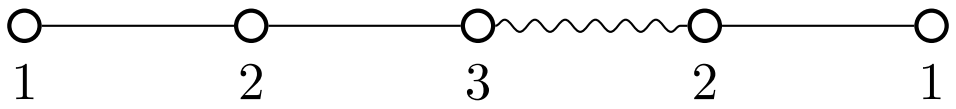

Given a simple Lie algebra $\fg$ and a diagram automorphism $\vartheta \in \mathrm{Out}(\fg)$ of order $\ell \in \{1, 2, 3\}$, the Kac--Moody algebra $\fg^{(\ell)}$ (untwisted for $\ell = 1$ and twisted for $\ell > 1$) has a generalized Cartan matrix $A^{(\ell)}$ of size $(p+1) \times (p+1)$ (\texttt{RootSpace.\allowbreak{}affine\_\allowbreak{}cartan\_\allowbreak{}matrix}) \cite{Kac_1990}.\footnote{The twisted series ($\ell > 1$) comprise $A_{2n}^{(2)}$ and $A_{2n-1}^{(2)}$ together with $D_{n+1}^{(2)}$ and $E_6^{(2)}$ for $\ell = 2$, as well as $D_4^{(3)}$ for $\ell = 3$. On $A_{2k}^{(2)}$ ($k \ge 1$), setting $a_0 = 1$ gives $a = (1, 2, \dots, 2)$ and $a^\vee = (2, \dots, 2, 1)$ with $\fg^\vartheta = \so(2k+1)$ \cite[Theorem~8.6]{Kac_1990}, reversing nodes $0 \leftrightarrow k$ relative to \cite[Table~Aff~2]{Kac_1990}.} The function \texttt{kac\_marks} computes the Kac marks $a = (a_0, \dots, a_p)$ (or the dual comarks $a^\vee$ when \texttt{dual=True}). Normalizing these left and right null vectors by $a_0 = 1$ so that deleting node $0$ recovers $\fg^\vartheta$, we have
\begin{equation}\label{eq:kac_marks_coxeter}
\sum_{i=0}^{p} a_i\, A_{ij}^{(\ell)} = 0 \coma \sum_{j=0}^{p} A_{ij}^{(\ell)}\, a_j^\vee = 0 \coma h = \sum_{i=0}^{r} a_i \coma h^\vee = \sum_{i=0}^{r} a_i^\vee \coma
\end{equation}
where $h$ and $h^\vee$ denote the Coxeter and dual Coxeter numbers of $\fg^{(1)}$ ($p = r$, $a_0 = a_0^\vee = 1$). We saw in \Cref{subsec:balance_automorphisms} that a unitary quiver $\fg^{(1)}$ with $\gcd_i N_i = 1$ is balanced ($e_i = 0$ in \eqref{eq:node_excess}) if and only if its gauge ranks match the dual comarks $N_i = a_i^\vee$ \cite{Intriligator:1996ex,Cremonesi:2014xha}. For instance, \texttt{affine\_\allowbreak{}dynkin\_\allowbreak{}quiver("F4")} assigns the dual comarks $a^\vee = (1, 2, 3, 2, 1)$ ($h^\vee = 9$, $\dim_{\mathbb{H}}\mathcal{M}_C = 8$) rather than $a = (1, 2, 3, 4, 2)$ ($h = 12$), drawing the $(2, 1)$ bond from $\UU(3)$ to $\UU(2)$ in \Cref{fig:f4_affine} as a wavy edge.

By Kac's theorem \cite{Kac_1990,Reeder:2010}, every conjugacy class of automorphisms $\sigma \in \mathrm{Aut}(\fg)$ of finite order $m$ is parameterized on the Dynkin diagram of $\fg^{(\ell)}$ by a twist $\ell \in \{1, 2, 3\}$ and coprime integers $\mathbf{s} = (s_0, \dots, s_p)$ (\texttt{kac\_\allowbreak{}automorphisms}) satisfying
\begin{equation}\label{eq:kac_order}
m = \ell \sum_{i=0}^{p} a_i s_i \coma \qquad \gcd(s_0, s_1, \dots, s_p) = 1 \fstop
\end{equation}
Deleting positive labels isolates $\fg^\sigma$. More precisely, the subdiagram $\{i \mid s_i = 0\}$ generates the semisimple part of $\fg^\sigma$ (\texttt{.fixed\_\allowbreak{}subalgebra}), accompanied by $\uu(1)^k$ of rank $k = |\{i \mid s_i > 0\}| - 1$.

Let us compute the marks and comarks of $F_4^{(1)}$ together with the four Kac classes of order $2$ in $\mathfrak{e}_6$:
\begin{lstlisting}[style=mqpython]
q_f4 = mq.affine_dynkin_quiver("F4")
print("F4^(1) marks vs comarks:", mq.kac_marks("F4"), "vs",
      mq.kac_marks("F4", dual=True), "| CB =", q_f4.dim_cb)
print("E6 order-2 Kac classes :",
      [(a.twist, a.fixed_subalgebra) for a in mq.kac_automorphisms("E6", 2)])
\end{lstlisting}
\begin{lstlisting}[style=mqoutput]
F4^(1) marks vs comarks: (1, 2, 3, 4, 2) vs (1, 2, 3, 2, 1) | CB = 8
E6 order-2 Kac classes : [(1, 'D5 + U1'), (1, 'A1 + A5'), (2, 'F4'), (2, 'C4')]
\end{lstlisting}

When $\fg^{(1)}$ is wreathed by a diagram subgroup $H \le \mathrm{Aut}(\widetilde{D}(\fg))$ (\texttt{affine\_\allowbreak{}diagram\_\allowbreak{}automorphisms}), the Chevalley lift \cite{Carter:2005,Reeder:2012} (\texttt{canonical\_\allowbreak{}automorphism\_\allowbreak{}lift}) constructs an integer representation $\widehat{\rho} : \mathrm{Aut}(\widetilde{D}(\fg)) \to \GL(\fg)$ on the Chevalley basis of $\fg$. The Reynolds projector \cite{Arias-Tamargo:2026rrf} reads
\begin{equation}\label{eq:carter_lift_reynolds}
P_H = \frac{1}{|H|} \sum_{\gamma \in H} \widehat{\rho}(\gamma) \coma \qquad \fg^{\widehat{\rho}(H)} = \im(P_H) \coma
\end{equation}
and its image $\fg^{\widehat{\rho}(H)}$ (\texttt{.fixed\_\allowbreak{}point\_\allowbreak{}subalgebra}) identifies the spin-$1$ symmetry preserved on the Coulomb branch.

We cross-check $\fg^{\widehat{\rho}(H)}$ for each diagram subgroup $H$ against the Hilbert series of wreathed $E_6^{(1)}$ in \Cref{sec:symmetry_hwg} \cite{Bourget:2020bxh,Arias-Tamargo:2026rrf}:
\begin{lstlisting}[style=mqpython]
q_e6 = mq.affine_dynkin_quiver("E6")
hom_e6 = mq.canonical_automorphism_lift("E6")
for sg in q_e6.get_subgroups().representatives():
    print(f"E6^(1) H={sg.name:2s} (|H|={sg.order}) -> g^H = "
          f"{hom_e6.fixed_point_subalgebra(sg, quiver=q_e6)}")
\end{lstlisting}
\begin{lstlisting}[style=mqoutput]
E6^(1) H=1  (|H|=1) -> g^H = E6
E6^(1) H=Z2 (|H|=2) -> g^H = F4
E6^(1) H=Z3 (|H|=3) -> g^H = D4 + U1 + U1
E6^(1) H=S3 (|H|=6) -> g^H = D4
\end{lstlisting}

At the group level, \texttt{center\_of} determines the center $Z(\widetilde{G}) \cong P^\vee / Q^\vee \cong \ZZ^r / A\ZZ^r$ of the simply connected group $\widetilde{G}$ from the Smith normal form of $A$, while \texttt{global\_forms} enumerates all central quotients \cite{Aharony:2013hda}
\begin{equation}\label{eq:center_global_forms}
G = \widetilde{G} / Z_{\text{quot}} \coma \qquad Z_{\text{quot}} \cong \pi_1(G) \subset Z(\widetilde{G}) \fstop
\end{equation}
A representation $V(\Lambda)$ of $\fg$ descends to $G$ (\texttt{.admits\_\allowbreak{}representation}) if and only if $\langle \Lambda, z \rangle \in \ZZ$ for all $z \in Z_{\text{quot}}$. Otherwise, $Z_{\text{quot}}$ acts projectively on $V(\Lambda)$.

The three index-$2$ quotients of $\mathrm{Spin}(12)$ ($Z \cong \ZZ_2 \times \ZZ_2$) keep either $\mathbf{12}_v$ or one semispinor $\mathbf{32}_{s,c}$, whereas only $\mathbf{66}$ descends to $\mathrm{PSO}(12)$:
\begin{lstlisting}[style=mqpython]
print("Z(Spin(12)):", mq.center_of("D6").group_name)
for g in mq.global_forms("D6"):
    adm = [r for r in ["12_v", "32_s", "32_c", "66"]
           if g.admits_representation(r)]
    print(f"  {g.standard_name:8s} (pi_1={g.fundamental_group_name:7s}): {adm}")
\end{lstlisting}
\begin{lstlisting}[style=mqoutput]
Z(Spin(12)): Z2 x Z2
  Spin(12) (pi_1=1      ): ['12_v', '32_s', '32_c', '66']
  Ss(12)   (pi_1=Z2     ): ['32_s', '66']
  SO(12)   (pi_1=Z2     ): ['12_v', '66']
  Sc(12)   (pi_1=Z2     ): ['32_c', '66']
  PSO(12)  (pi_1=Z2 x Z2): ['66']
\end{lstlisting}

Let us now consider an inner automorphism $\sigma$ of order $m$ characterized by the rational coweight $\mu_\sigma^\vee = \frac{1}{m}\sum_{i=1}^r s_i \omega_i^\vee$, which we construct in \texttt{MQTools} with \texttt{kac\_\allowbreak{}automorphism}. Its $m$-th power inside $\widetilde{G}$ defines a central element $z_{\text{obs}}$. Whenever $z_{\text{obs}} \in Z_{\text{quot}}$ (\texttt{lands\_in\_group=True}), the function \texttt{lifting\_\allowbreak{}obstruction} computes the Stiefel--Whitney obstruction class $[\varphi^*\widetilde{w}_2] = [z_{\text{obs}}]$ \cite[Section~2.2]{Tachikawa:2017gyf} (computed from Kac labels as in \cite[Section~2.3]{Arias-Tamargo:2026rrf}) preventing the lift of a principal bundle $\ZZ_m \to G$ to the universal cover $\widetilde{G}$, where
\begin{equation}\label{eq:global_group_obstruction}
z_{\text{obs}} = \exp(2\pi\ii m \mu_\sigma^\vee) \in Z(\widetilde{G}) \coma \qquad [\varphi^*\widetilde{w}_2] \in H^2(B\ZZ_m, \pi_1(G)) \cong Z_{\text{quot}} / (m\,Z_{\text{quot}}) \fstop
\end{equation}
A vanishing cohomology class in \eqref{eq:global_group_obstruction} guarantees that the principal bundle lifts to $\widetilde{G}$. Note that this check computes $[\varphi^*\widetilde{w}_2]$ in \eqref{eq:global_group_obstruction} rather than spin-bordism anomalies.\footnote{In quantum field theory, $[\varphi^*\widetilde{w}_2] \neq 0$ signals a projective phase on matter charged under $Z_{\text{quot}}$ or a mixed anomaly under gauging \cite{Gaiotto:2014kfa,Tachikawa:2017gyf,Apruzzi:2021vcu,Sacchi:2023omn,Giacomelli:2024sex,Arias-Tamargo:2026rrf}; it also characterizes Stiefel--Whitney fluxes in twisted compactifications \cite{Ohmori:2018ona,Heckman:2022suy}. On a diagram subgroup $H \le \mathrm{Aut}(\widetilde{D}(\fg))$, \texttt{lifting\_\allowbreak{}obstruction} restricts to the inner subgroup $H \cap Z(\widetilde{G})$ and checks cyclic pullbacks element by element.} For the inner involution of $D_5$ with $\mathbf{s} = (1, 1, 0, 0, 0, 0)$ fixing the subalgebra $\so(8) \oplus \uu(1)$, for example, the central element $z_{\text{obs}}$ has order $2$ inside $Z(\mathrm{Spin}(10)) \cong \ZZ_4$. The involution therefore fails to close at order $2$ in $\mathrm{Spin}(10)$. We instead obtain a non-trivial class $(1,) \in \ZZ_2$ in $\SO(10)$, while the adjoint quotient $\mathrm{PSO}(10) = \mathrm{Spin}(10)/\ZZ_4$ lifts without obstruction:
\begin{lstlisting}[style=mqpython]
kac_d5 = mq.kac_automorphism("D5", (1, 1, 0, 0, 0, 0), twist=1)
print("D5 Kac (1,1,0,0,0,0) -> g^sigma =", kac_d5.fixed_subalgebra)
for g_name in ["Spin(10)", "SO(10)", "PSO(10)"]:
    obs = mq.lifting_obstruction(kac_d5, g_name)
    print(f"  {g_name:8s}: lands={str(obs.lands_in_group):5s}, "
          f"H^2={obs.cohomology_group_name:2s}, class={obs.obstruction_class}, "
          f"lifts={obs.lifts_to_simply_connected}")
\end{lstlisting}
\begin{lstlisting}[style=mqoutput]
D5 Kac (1,1,0,0,0,0) -> g^sigma = D4 + U1
  Spin(10): lands=False, H^2=1 , class=None, lifts=False
  SO(10)  : lands=True , H^2=Z2, class=(1,), lifts=False
  PSO(10) : lands=True , H^2=Z2, class=(0,), lifts=True
\end{lstlisting}

\subsection{Nilpotent Orbits and Spaltenstein Duality}\label{subsec:nilpotent_orbits}

Nilpotent orbits $\mathcal{O} \subset \fg$ of classical Lie algebras are classified by integer partitions $\lambda = (\lambda_1 \ge \dots \ge \lambda_\ell > 0)$ \cite{CollingwoodMcGovern1993}. Even parts must appear with even multiplicity in $\so(2n+1)$ ($B_n$) and $\so(2n)$ ($D_n$), whereas odd parts have even multiplicity in $\usp(2n)$ ($C_n$), and very-even partitions of $D_n$ split further into two spinor orbits $\mathcal{O}^{\mathrm{I}, \mathrm{II}}$ (\texttt{spinor="I"} or \texttt{"II"}). Exceptional orbits follow Bala--Carter labels \cite{MR417306,MR417307}. We retrieve classical or exceptional orbits with \texttt{get\_\allowbreak{}nilpotent\_\allowbreak{}orbit} (or list them with \texttt{nilpotent\_\allowbreak{}orbits}), where by the Jacobson--Morozov theorem \cite{CollingwoodMcGovern1993} each orbit corresponds up to conjugacy to an $\sl_2$-triple $(E, H, F) \subset \fg$ that grades $\fg = \bigoplus_{k \in \ZZ} \fg_k$ into $\mathrm{ad}_H$-eigenspaces (\texttt{.branch\_\allowbreak{}sl2\_\allowbreak{}adjoint}) \cite{Hanany:2017ooe} of dimensions
\begin{equation}\label{eq:orbit_dim_jm}
\dim_{\CC}\mathcal{O} = \dim \fg - \dim \fg_0 - \dim \fg_1 \coma \qquad \dim_{\mathbb{H}}\overline{\mathcal{O}} = \frac{1}{2}\dim_{\CC}\mathcal{O} \fstop
\end{equation}

Both the orbit dimensions (\texttt{.dim} and \texttt{.quaternionic\_dim}) and the reductive centralizer $\mathfrak{f} \subset \fg$ (\texttt{.centralizer}) follow \cite{CollingwoodMcGovern1993}. \texttt{collapse\_\allowbreak{}partition} projects any partition onto the largest $B$-, $C$-, or $D$-partition $(\cdot)_{B,C,D}$ that it dominates. In turn, \texttt{.spaltenstein\_\allowbreak{}dual()} computes the Spaltenstein dual orbit $\sigma^\vee$ inside the Langlands dual algebra $\fg^\vee$ \cite{Spaltenstein:1982,barbasch_vogan_1985,Cremonesi:2014uva} via
\begin{equation}\label{eq:spaltenstein_classical}
\renewcommand*{\arraystretch}{1.2}
\begin{array}{rcrclrcrcl}
    A_n &: & \sigma^\vee & = & \sigma^T \coma & D_n &: &  \sigma^\vee & = & (\sigma^T)_D \coma \\
    B_n & : & \sigma^\vee & = & \bigl((\sigma^T)^-\bigr)_C \coma & C_n & : & \sigma^\vee & = & \bigl((\sigma \sqcup \{1\})^T\bigr)_B \coma
\end{array}
\end{equation}
where $\nu^-$ decreases the smallest positive part of $\nu$ by $1$.

Let us inspect $\sl_2$ branching on $\mathfrak{e}_6$ and partition collapse from $B_3$ to $C_3$ below:
\begin{lstlisting}[style=mqpython]
orb_e6 = mq.get_nilpotent_orbit("E6", "2A2")
print(f"E6 2A2: dim_C={orb_e6.dim}, dim_H={orb_e6.quaternionic_dim}, "
      f"f={orb_e6.centralizer}, dual={orb_e6.spaltenstein_dual().label}")
print("  sl(2) adjoint:", orb_e6.branch_sl2_adjoint(),
      "| dim =", orb_e6.dim_from_branching())
p_b3 = mq.collapse_partition([4, 2, 1], "B")
orb_c3 = mq.get_nilpotent_orbit("B3", p_b3).spaltenstein_dual()
print(f"B3 collapse [4, 2, 1] -> {p_b3} | dual: {orb_c3.algebra} "
      f"{orb_c3.label} (dim_H={orb_c3.quaternionic_dim})")
\end{lstlisting}
\begin{lstlisting}[style=mqoutput]
E6 2A2: dim_C=48, dim_H=24, f=G2, dual=D4
  sl(2) adjoint: 8*(4,) + 8*(2,) + 14*(0,) | dim = 48
B3 collapse [4, 2, 1] -> [3, 3, 1] | dual: C3 [2, 2, 2] (dim_H=6)
\end{lstlisting}

\subsection{Physical Realizations: \texorpdfstring{$T_\rho^\sigma[G]$}{T\_rho\^sigma[G]} Tails and Class \texorpdfstring{$\mathcal{S}$}{S} Star Quivers}\label{subsec:t_rho_sigma_stars}

In 3d $\mathcal{N}=4$ gauge theory, the partition pairs of \Cref{subsec:nilpotent_orbits} fix the boundary data of linear quivers $T_\rho^\sigma[G]$ \cite{Gaiotto:2008ak,Cremonesi:2014uva}, which \texttt{t\_rho\_sigma(rho, sigma, algebra=...)} builds for any classical group $G \in \{\SU(N), \SO(2n), \SO(2n+1), \USp(2n), \USp'(2n)\}$ from partitions $\rho$ of $G^\vee$ and $\sigma$ of $G$ satisfying $\sigma^T > \rho$.\footnote{Passing an integer $N$ to a function such as \texttt{t\_su(4)} sets $\rho$ and $\sigma$ to the trivial partitions $[1^{\dots}]$ and builds the full theory $T[G]$. Pairs violating the Hanany--Witten $s$-rule ($N_j < 0$) instead return an empty quiver.} Let us recall their moduli spaces. The Higgs and Coulomb branches of $T_\rho^\sigma[G]$ are intersections of nilpotent orbit closures with Slodowy slices $\mathcal{S}$ \cite{slodowy1980simple,Gaiotto:2008ak,Cremonesi:2014uva,Hanany:2016gbz,Cabrera:2018ldc}, i.e.,
\begin{equation}\label{eq:t_rho_sigma_moduli}
\mathcal{M}_H\bigl(T_\rho^\sigma[G]\bigr) = \overline{\mathcal{O}}_{\rho^\vee}(G) \cap \mathcal{S}_\sigma(G) \coma \qquad \mathcal{M}_C\bigl(T_\rho^\sigma[G]\bigr) = \overline{\mathcal{O}}_{\sigma^\vee}(G^\vee) \cap \mathcal{S}_\rho(G^\vee) \coma
\end{equation}
so that 3d mirror symmetry exchanges $T_\rho^\sigma[G] \leftrightarrow T_\sigma^\rho[G^\vee]$ together with $(\dim_{\mathbb{H}}\mathcal{M}_C, \dim_{\mathbb{H}}\mathcal{M}_H)$.

For $G = \SU(N)$ with $\rho = (\rho_1, \dots, \rho_\ell)$ and transpose $\sigma^T = (\sigma_1^T, \dots, \sigma_{\ell''}^T)$, the gauge ranks $\UU(N_j)$ and flavor multiplicities $[\UU(M_j)]$ along the chain of $\ell - 1$ nodes are
\begin{equation}\label{eq:tsu_ranks}
N_j = \sum_{k=j+1}^{\ell} \rho_k - \sum_{k=j+1}^{\ell''} \sigma_k^T \coma \qquad M_j = \sigma_j^T - \sigma_{j+1}^T \qquad (j = 1, \dots, \ell - 1) \coma
\end{equation}
where boundary slots with $N_j = 0$ are omitted. Orthosymplectic chains instead alternate $\SO$ and $\USp$ nodes on O3-planes \cite{Feng:2000eq}. We build these four families with \texttt{t\_so\_even} and \texttt{t\_so\_odd} or with \texttt{t\_usp} and \texttt{t\_usp\_prime}, where coupling to flavors of multiplicity $M_j = \sigma_j^T - \sigma_{j+1}^T$ fixes the gauge parameters \cite{Cremonesi:2014uva}
\begin{equation}\label{eq:tosp_ranks}
N_j = \left[\delta_j + \sum_{k=j+1}^{\ell} \rho_k\right]_{\epsilon_j} - \sum_{k=j+1}^{\ell''} \sigma_k^T \coma
\end{equation}
with $[x]_\pm$ rounding $x$ up ($+$) or down ($-$) to an even integer in $2\ZZ$, while $[x]_{\tilde{+}} = \min\{2m + 1 \in 2\ZZ + 1 \mid 2m + 1 \ge x\}$ and $\delta_j \in \{0, 1\}$ alternate with $G$. Every orthogonal gauge node along the chain carries the connected group $\SO(N)$ unless specified otherwise. The option \texttt{ortho\_\allowbreak{}global\_\allowbreak{}form} switches those nodes (on all orthogonal vertices, by dimension parity, or per node) to $\mathrm{O}^\pm(N)$ or to the covers $\mathrm{Spin}(N)$ and $\mathrm{Pin}^\pm(N)$ \cite{Cremonesi:2014uva,Cabrera:2017ucb,Harding:2025vov}.

Let us illustrate mirror pairs for $\SU(4)$ and $\SO(5) \leftrightarrow \USp(4)$ below, deferring checks of their Hilbert series to \Cref{sec:hilbert_series}:
\begin{lstlisting}[style=mqpython]
q_orig = mq.t_su([1, 1, 1, 1], [2, 2])
q_mirr = mq.t_su([2, 2], [1, 1, 1, 1])
q_so5 = mq.t_so_odd([2, 2], [1] * 5)
q_usp4 = mq.t_usp([1] * 5, [2, 2])
q_usp4_o = mq.t_usp([1] * 5, [2, 2], ortho_global_form="O+")
print("t_rho_sigma == t_su  :",
      q_orig.is_isomorphic(mq.t_rho_sigma([1] * 4, [2, 2], algebra="SU")))
for lbl, q in [
    ("T_[1^4]^[2,2][SU(4)]", q_orig),
    ("T_[2,2]^[1^4][SU(4)]", q_mirr),
    ("T_[2,2]^[1^5][SO(5)]", q_so5),
    ("T_[1^5]^[2,2][USp(4)]", q_usp4),
    ("T_[1^5]^[2,2][USp(4)] O+", q_usp4_o),
]:
    print(f"{lbl:24s}: {str(q).splitlines()[0]} | dims=({q.dim_cb}, {q.dim_hb})")
\end{lstlisting}
\begin{lstlisting}[style=mqoutput]
t_rho_sigma == t_su  : True
T_[1^4]^[2,2][SU(4)]    : (1) - (2)([U(2)]) - (1) | dims=(4, 2)
T_[2,2]^[1^4][SU(4)]    : (2) - [U(4)] | dims=(2, 4)
T_[2,2]^[1^5][SO(5)]    : (SO(1)) - (USp(2)) - [SO(5)] | dims=(1, 3)
T_[1^5]^[2,2][USp(4)]   : (SO(2)) - (USp(2))([SO(2)]) - (SO(2)) | dims=(3, 1)
T_[1^5]^[2,2][USp(4)] O+: (O+(2)) - (USp(2))([SO(2)]) - (O+(2)) | dims=(3, 1)
\end{lstlisting}

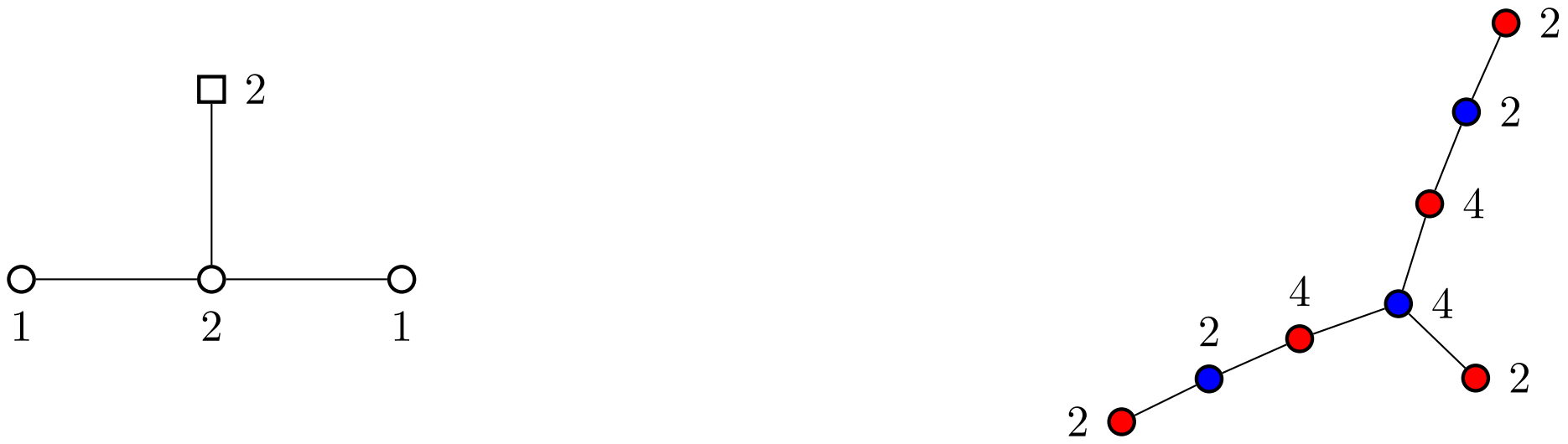
\begin{figure}[t!]
\captionsetup[subfigure]{justification=centering}
\centering
\begin{subfigure}[b]{0.44\textwidth}
\centering
\begin{tikzpicture}[baseline=0,font=\footnotesize]
    \node[node, label=below:{$1$}] (n0) at (0.0, 0.0) {};
    \node[node, label=below:{$2$}] (n1) at (1.5, 0.0) {};
    \node[sqnode, label=right:{$2$}] (n2) at (1.5, 1.5) {};
    \node[node, label=below:{$1$}] (n3) at (3.0, 0.0) {};
    \draw (n0) -- (n1);
    \draw (n1) -- (n2);
    \draw (n1) -- (n3);
\end{tikzpicture}
\vspace{0.65cm}
\caption{$T_{[1^4]}^{[2,2]}[\SU(4)]$.}
\label{fig:tsu4_1111_22}
\end{subfigure}
\hfill
\begin{subfigure}[b]{0.52\textwidth}
\centering
\begin{tikzpicture}[baseline=0,font=\footnotesize,scale=0.65]
    \node[node, label=right:{$4$},fill=blue] (n0) at (0.426, -0.41) {};
    \node[node, label=right:{$2$},fill=red] (n1) at (1.732, 3.0) {};
    \node[node, label=right:{$2$},fill=blue] (n2) at (1.251, 1.92) {};
    \node[node, label=right:{$4$},fill=red] (n3) at (0.805, 0.804) {};
    \node[node, label=left:{$2$},fill=red] (n4) at (-2.933, -1.844) {};
    \node[node, label=above:{$2$},fill=blue] (n5) at (-1.872, -1.323) {};
    \node[node, label=above:{$4$},fill=red] (n6) at (-0.773, -0.835) {};
    \node[node, label=right:{$2$},fill=red] (n7) at (1.363, -1.313) {};
    \draw (n0) -- (n3);
    \draw (n0) -- (n6);
    \draw (n0) -- (n7);
    \draw (n1) -- (n2);
    \draw (n2) -- (n3);
    \draw (n4) -- (n5);
    \draw (n5) -- (n6);
\end{tikzpicture}
\caption{Orthosymplectic star for $E_6$ (\texttt{E6\_OS}).}
\label{fig:e6_os_star}
\end{subfigure}
\caption{Quiver diagrams generated by \texttt{.to\_\allowbreak{}tikz()} for (a) $T_{[1^4]}^{[2,2]}[\SU(4)]$, mirror to $T_{[2,2]}^{[1^4]}[\SU(4)] = \UU(2) - [\UU(4)]$ (\Cref{fig:sqcd_good}), and (b) the orthosymplectic star quiver of Class $\mathcal{S}$ centered on $\USp(4)$ (with $\SO(N)$ nodes in red and $\USp(2n)$ nodes in blue), whose Coulomb branch reproduces $\overline{\mathcal{O}}_{\min}(E_6)$.}
\label{fig:sec3_stars}
\end{figure}

Given $k$ puncture tails $T_{\rho_a}[G] \equiv T_{\rho_a}^{[1^{\dots}]}[G]$ with trivial $\sigma$, gauging their common flavor symmetry $G$ produces the 3d mirror of a genus-$0$ theory of Class $\mathcal{S}$ with $k$ punctures (a three-punctured fixture for $k = 3$) \cite{Gaiotto:2009we,Tachikawa:2009rb,Chacaltana:2010ks,Chacaltana:2012zy} as an unframed star quiver \cite{Benini:2010uu,Cremonesi:2014vla,Bourget:2020xdz}, constructed with \texttt{star\_quiver} as follows:
\begin{equation}\label{eq:star_gluing}
Q_{\text{star}}(\rho_1, \dots, \rho_k;\, G) = \left(\bigotimes_{a=1}^{k} T_{\rho_a}[G]\right) \sslash G \fstop
\end{equation}
\texttt{.get\_\allowbreak{}legs\_\allowbreak{}lengths()} counts both gauge and flavor vertices along each star branch. When the central node is gauged and all branches are unframed $T_{\rho_a}[G]$ tails (from partitions or from node ranks in \texttt{Quiver.star}), \texttt{get\_\allowbreak{}generating\_\allowbreak{}partitions} recovers the leg partitions $[\rho_1, \dots, \rho_k]$.

On the other hand, \texttt{Quiver.star(center, legs)} (\Cref{subsec:balance_automorphisms,sec:databases_classification}) also builds framed star quivers combining gauge and flavor nodes. A framed branch can either realize a leg $T_{\rho_a}^{\sigma_a}[\tilde{G}]$ with non-trivial $(\rho_a, \sigma_a)$ or carry flavor framing that is not associated with any classical partition. Single-partition inversion applies only to unframed stars. We construct below the orthosymplectic star quivers \texttt{E6\_OS} (\Cref{fig:e6_os_star}) centered on $\USp(4)$ as well as \texttt{E7\_OS} (\Cref{fig:e7_os_star}) and \texttt{E8\_OS} centered on $\SO(6)$ and $\SO(8)$ \cite{Benini:2010uu,Chacaltana:2011ze,Chacaltana:2012ch,Bourget:2020xdz}, whose Coulomb branches reproduce the closures of the minimal nilpotent orbits of $E_{6,7,8}$. In the same listing, we recover the puncture partitions of unframed stars (unitary and orthosymplectic) before comparing them with a framed star that lies outside Class $\mathcal{S}$:
\begin{lstlisting}[style=mqpython]
os_stars = [
    ("E6_OS", mq.star_quiver([[1] * 5, [1] * 5, [3, 1, 1]], "USp")),
    ("E7_OS", mq.star_quiver([[1] * 6, [1] * 6, [3, 1, 1, 1]], "SO_even")),
    ("E8_OS", mq.star_quiver([[1] * 8, [1] * 8, [5, 3]], "SO_even")),
]
for lbl, qs in os_stars:
    e_min = mq.nilpotent_orbits(lbl[:2]).minimal.quaternionic_dim
    print(f"{lbl}: nodes={qs.n:2d}, dims=({qs.dim_cb:2d}, {qs.dim_hb}), "
          f"min_orb={e_min:2d}, legs={qs.get_legs_lengths()}")
print("E6_OS partitions :", mq.get_generating_partitions(os_stars[0][1]))
q_u_cls = mq.Quiver.star(4, [[3, 2, 1], [2, 1], [2]])
print("Unframed star rho:", mq.get_generating_partitions(q_u_cls))
q_framed = mq.Quiver.star(3, [[4, "[5]"], [2, 1], [1]])
print(f"Framed Quiver.star: {q_framed.classify_quiver()}, "
      f"legs={q_framed.get_legs_lengths()}, "
      f"dims=({q_framed.dim_cb}, {q_framed.dim_hb})")
\end{lstlisting}
\begin{lstlisting}[style=mqoutput]
E6_OS: nodes= 8, dims=(11, 1), min_orb=11, legs=[1, 3, 3]
E7_OS: nodes=11, dims=(17, 1), min_orb=17, legs=[2, 4, 4]
E8_OS: nodes=14, dims=(29, 1), min_orb=29, legs=[1, 6, 6]
E6_OS partitions : [[1, 1, 1, 1, 1], [1, 1, 1, 1, 1], [3, 1, 1]]
Unframed star rho: [[1, 1, 1, 1], [2, 1, 1], [2, 2]]
Framed Quiver.star: Good, legs=[1, 2, 2], dims=(11, 12)
\end{lstlisting}
The online documentation covers each function above. In particular, see \href{https://www.amininno.com/mqtools/guides/08_lie_algebras_and_reps/}{Guides~08}--\href{https://www.amininno.com/mqtools/guides/09_branching_rules/}{09} and \href{https://www.amininno.com/mqtools/guides/11_nilpotent_orbits/}{11} for representations and nilpotent orbits, or \href{https://www.amininno.com/mqtools/guides/14_twisted_affine_algebras/}{Guides~14}--\href{https://www.amininno.com/mqtools/guides/15_global_lie_groups/}{15} and \href{https://www.amininno.com/mqtools/guides/17_catalogs_and_star_mergers/}{17} (together with the matching scripts in \texttt{tutorials/}) for Kac diagrams and global groups as well as star catalogs.
\section{Hilbert Series, Gauging, and Quiver Wreathing}\label{sec:hilbert_series}

\subsection{Plethystic Functions and Coulomb and Higgs Branch Hilbert Series}\label{subsec:hs_formulas}

We begin with the Hilbert series of $\mathcal{M}_C(Q)$ and $\mathcal{M}_H(Q)$, which counts $\tfrac{1}{2}$-BPS operators in the chiral ring weighted by their $\SU(2)_{C/H}$ R-charge and global symmetry fugacities. \texttt{MQTools} represents every series as a \texttt{SeriesResult}. From this object, one can extract homogeneous degrees or specialize fugacities with \texttt{.subs()} and \texttt{.unrefine()}, while exporting expressions in ascending powers of $t$ to LaTeX or Mathematica. Two R-charge conventions are available. Operators carry weights $t^{\Delta}$ by default, whereas \texttt{double\_\allowbreak{}charge=True} substitutes $t \mapsto t^2$ to weight them by integer spin $t^{2\Delta}$ without altering the truncation bound $\Delta \le N$ at order $N$.

More precisely, one relates multi-trace series to single-trace generators through the Plethystic Exponential \texttt{.pe()} and Plethystic Logarithm \texttt{.pl()} \cite{Benvenuti:2006qr,Feng:2007ur}, which for formal power series satisfying $f(0, \bm{z}) = 0$ and $g(0, \bm{z}) = 1$ are defined as
\begin{equation}\label{eq:pe_pl}
\PE\big[f(t, \bm{z})\big] = \exp\!\left(\sum_{k=1}^{\infty} \frac{f(t^k, \bm{z}^k)}{k}\right) \coma \qquad
\PL\big[g(t, \bm{z})\big] = \sum_{k=1}^{\infty} \frac{\mu(k)}{k} \log g(t^k, \bm{z}^k) \coma
\end{equation}
where $\bm{z}^k = (z_1^k, \dots, z_r^k)$ and $\mu(k)$ denotes the M\"obius function.\footnote{Their fermionic counterparts generating exterior powers $\bigoplus_{k \ge 0} \Lambda^k(V)$ and the inverse map are implemented by \texttt{pef} and \texttt{plf}; see \href{https://www.amininno.com/mqtools/guides/04_plethystics/}{Guide~04}.} Here, positive coefficients in $\PL[\HS(t, \bm{z})]$ count chiral-ring generators, whereas negative coefficients count first-order relations. The logarithmic expansion terminates as a finite polynomial if and only if the moduli space is a complete intersection; otherwise it forms an alternating series of higher syzygies \cite{Benvenuti:2006qr}. Every unrefined series also admits a rational form. Since 3d $\mathcal{N}=4$ Coulomb and Higgs branches are symplectic singularities \cite{Beauville:1999jhe} and hence Gorenstein cones, any unrefined Hilbert series equals $P(t)/\prod_a (1 - t^{d_a})$ with palindromic numerator $t^{\deg P} P(t^{-1}) = P(t)$ \cite{stanley1978hilbert}, which \texttt{hs.resum()} reconstructs from denominator weights in $\PL[\HS(t)]$ by solving a Pad\'e linear system once the truncation order exceeds both degrees.

Note that \texttt{resum\_\allowbreak{}hilbert\_\allowbreak{}series} applies the same Pad\'e reconstruction to truncated polynomials.

For a \texttt{Good} or \texttt{Ugly} quiver $Q$ with gauge group $G = \prod_{v \in V_{\text{gauge}}} G_v$, \texttt{q.coulomb\_hs} computes the monopole formula \cite{Cremonesi:2013lqa}, which reads
\begin{equation}\label{eq:monopole_formula}
\HS_C(Q; t, \bm{z}) = \sum_{\bm{m} \in \Lambda_m(G) / \mathcal{W}_G} t^{\Delta(\bm{m})} \prod_{v \in V_{\text{gauge}}} P_{G_v}(t; \bm{m}_v) \, z_v^{J_v(\bm{m}_v)} \fstop
\end{equation}
Here, $\Lambda_m(G)$ denotes the Goddard--Nuyts--Olive (GNO) magnetic lattice \cite{Goddard:1976qe} modded out by the Weyl group $\mathcal{W}_G$. Each fugacity $z_v$ refines the topological charge $J_v(\bm{m}_v) = \sum_{a=1}^{N_v} m_{v,a}$ on unitary nodes.\footnote{On unframed components of unitary nodes, \texttt{decoupling\_node} fixes one Cartan flux to zero to factor out the diagonal $\UU(1)$ \cite{Cremonesi:2013lqa,Hanany:2020jzl}. On orthosymplectic quivers with a $\ZZ_2^{\text{diag}}$ quotient, refining the series weights the half-integer coset by a $\ZZ_2$ fugacity $w$ with $w^2 = 1$ (\Cref{sec:symmetry_hwg}).} The option \texttt{half\_\allowbreak{}integer=True} instead modifies the gauge group itself. Whenever the diagonal center $\ZZ_2^{\text{diag}}$ of an $\SO(2r)$ and $\USp(2r)$ quiver acts as the identity on all matter fields, this setting implements the quotient $G/\ZZ_2^{\text{diag}}$ by adding the half-integer coset $(\ZZ + \tfrac{1}{2})^{r_v}$ to $\Lambda_m(G)$ \cite{Bourget:2020xdz}.

The conformal dimension $\Delta(\bm{m})$ \cite{Borokhov:2002ib,Borokhov:2002cg,Gaiotto:2008ak} (\texttt{delta\_\allowbreak{}contribution}) and the Casimir factor $P_{G_v}(t; \bm{m}_v)$ \cite{Cremonesi:2013lqa} (\texttt{prefactor}) are given by
\begin{equation}\label{eq:delta_prefactor}
\Delta(\bm{m}) = -\sum_{\alpha \in \Phi^+(G)} |\alpha(\bm{m})| + \frac{1}{2}\sum_{\rho \in \mathcal{R}_{\text{half}}} |\rho(\bm{m})| \coma \qquad
P_{G_v}(t; \bm{m}_v) = \prod_{k=1}^{r_v} \frac{1}{1 - t^{d_k(\bm{m}_v)}} \fstop
\end{equation}
Here, $\Phi^+(G)$ denotes the positive roots of $G$, while $\mathcal{R}_{\text{half}}$ collects all half-hypermultiplet weights. The exponents $d_k(\bm{m}_v)$ are the Casimir degrees of $G_v(\bm{m}_v) \subseteq G_v$.

On tree-like and star-shaped quivers, \texttt{MQTools} factorizes \eqref{eq:monopole_formula} along gauge junctions (computing only one leg from each set of identical branches) and sums over the remaining fluxes recursively, or in parallel on multiple cores when \texttt{num\_cpus > 1} (\href{https://www.amininno.com/mqtools/guides/03_hilbert_series/}{Guides~03} and~\href{https://www.amininno.com/mqtools/guides/05_monopole_building_blocks/}{05}; see also \href{https://www.amininno.com/mqtools/guides/18_parallel_hilbert_series/}{Guide~18}).

On the Higgs branch $\mathcal{M}_H(Q) = \mu_\CC^{-1}(0) \sslash G_\CC$, \texttt{q.higgs\_hs} (\texttt{hilbert\_\allowbreak{}series\_\allowbreak{}higgs\_\allowbreak{}branch}) computes the Molien--Weyl contour integral over the maximal torus $T_G$ \cite{Benvenuti:2006qr,Feng:2007ur,Benvenuti:2010pq}, which takes the form
\begin{equation}\label{eq:molien_weyl}
\scalebox{0.96}{$\displaystyle
\HS_H(Q; t, \bm{x}) = \oint_{T_G} \prod_{v \in V_{\text{gauge}}} \left(\prod_{i=1}^{r_v} \frac{dw_{v,i}}{2\pi\ii w_{v,i}} \, \Delta_{+, G_v}(\bm{w}_v)\right) \PE\!\Big[\chi_{\mathcal{R}_{\text{half}}}(\bm{w}, \bm{x})\, t^{1/2} - \chi_{\text{adj}(G)}(\bm{w})\, t\Big]$} \fstop
\end{equation}
Here, $\Delta_{+, G_v}(\bm{w}_v) = \prod_{\alpha \in \Phi^+(G_v)} (1 - \bm{w}_v^{\alpha})$ is the positive-root Haar kernel (\texttt{haar\_\allowbreak{}measure}). In the plethystic integrand, $\bm{x}$ collects flavor fugacities and $-\chi_{\text{adj}(G)}(\bm{w})\, t$ subtracts the $F$-term relations.

\texttt{MQTools} performs two consistency checks on every Coulomb- or Higgs-branch computation. Unless \texttt{warn=False} is passed, computing \eqref{eq:monopole_formula} or \eqref{eq:molien_weyl} issues an \texttt{MqtoolsWarning} whenever half-hypermultiplets at zero Chern--Simons level violate the parity condition $\sum_{j \in \text{half}} I_{\text{long}}(G_v, \mathcal{R}_j|_{G_v}) \in 2\ZZ$ required to cancel the 3d $\ZZ_2$ anomaly \cite{Redlich:1983dv,Gaiotto:2008ak}. An odd number of fundamental half-hypermultiplets on $\USp(2r)$ or $\SU(2)$ therefore raises a warning before the series is computed, whereas a single $\mathbf{56}$ half-hypermultiplet of $E_7$ is anomaly-free since $I_{\text{long}} = 12$. \texttt{coulomb\_hs} also warns if a \texttt{Good} quiver has constant term $c_0 > 1$ ($\Delta = 0$ monopoles).

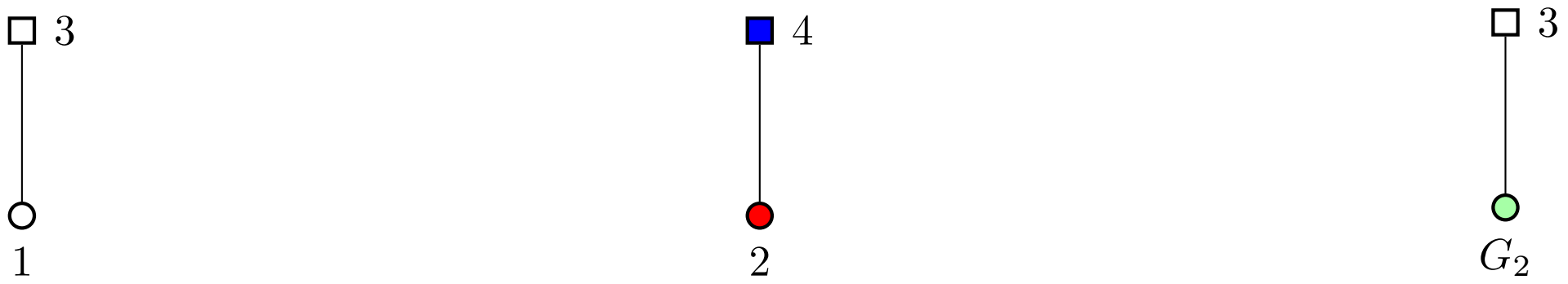
\begin{figure}[t!]
\captionsetup[subfigure]{justification=centering}
\centering
\begin{subfigure}[b]{0.28\textwidth}
\centering
\begin{tikzpicture}[baseline=0,font=\footnotesize]
    \node[node, label=below:{$1$}] (n0) at (0.0, 0.0) {};
    \node[sqnode, label=right:{$3$}] (n1) at (0.0, 1.5) {};
    \draw (n0) -- (n1);
\end{tikzpicture}
\caption{$\UU(1) - [\UU(3)]$.}
\label{fig:sqed3}
\end{subfigure}
\hfill
\begin{subfigure}[b]{0.28\textwidth}
\centering
\begin{tikzpicture}[baseline=0,font=\footnotesize]
    \node[node, label=below:{$2$},fill=red] (n0) at (0.0, 0.0) {};
    \node[sqnode, label=right:{$4$},fill=blue] (n1) at (0.0, 1.5) {};
    \draw (n0) -- (n1);
\end{tikzpicture}
\caption{$\SO(2) - [\USp(4)]$.}
\label{fig:so2_usp4}
\end{subfigure}
\hfill
\begin{subfigure}[b]{0.28\textwidth}
\centering
\begin{tikzpicture}[baseline=0,font=\footnotesize]
    \node[sqnode, label=right:{$3$}] (n0) at (0.0, 1.5) {};
    \node[node, label=below:{$G_{2}$},fill=green!35] (n1) at (0.0, 0.0) {};
    \draw (n0) -- (n1);
\end{tikzpicture}
\caption{$[\UU(3)] - G_2$.}
\label{fig:u3_g2}
\end{subfigure}
\caption{Quiver diagrams generated with \texttt{.to\_tikz()} for (a) $\mathrm{SQED}(3) = \UU(1) - [\UU(3)]$, (b) $\SO(2) - [\USp(4)]$, and (c) $G_2$ coupled to three fundamental hypermultiplets.}
\label{fig:sec4_hs}
\end{figure}

Let us first test the R-charge conventions and rational resummation. Odd magnetic fluxes on $\mathrm{SQED}(3) = \UU(1) - [\UU(3)]$ (\Cref{fig:sqed3}) carry half-integer conformal dimension $\Delta(m) = \tfrac{3}{2}|m|$, so toggling \texttt{double\_\allowbreak{}charge} rescales $t^{\Delta}$ to $t^{2\Delta}$. Notice that \texttt{.pl()} on $T[\SU(3)]$ (\Cref{fig:tsu3}) isolates the $8$ generators of $\sl_3$ together with its quadratic and cubic Casimir relations at $t^2$ and $t^3$. We then apply \texttt{.resum()} at \texttt{order=14} on $G_2 - [\USp(8)]$ (\Cref{fig:g2_usp8}) to reconstruct the rational series on $\mathcal{M}_C$ with palindromic numerator of degree $11$ \cite{Cremonesi:2013lqa}:
\begin{lstlisting}[style=mqpython]
q_sqed3 = mq.Quiver("1-[3]")
print("SQED(3) t^Delta :", q_sqed3.coulomb_hs(order=3, double_charge=False))
print("SQED(3) t^2Delta:", q_sqed3.coulomb_hs(order=3, double_charge=True))
print("PL of T[SU(3)]  :", mq.t_su(3).coulomb_hs(order=6).pl())
hs_g2 = mq.Quiver("G2-[USp(8)]").coulomb_hs(order=14).resum()
print("G2-[USp(8)] CB  :")
print(" ", hs_g2)
\end{lstlisting}
\begin{lstlisting}[style=mqoutput]
SQED(3) t^Delta : 1 + t + 2*t**(3/2) + t**2 + 2*t**(5/2) + 3*t**3
SQED(3) t^2Delta: 1 + t**2 + 2*t**3 + t**4 + 2*t**5 + 3*t**6
PL of T[SU(3)]  : 8*t - t**2 - t**3
G2-[USp(8)] CB  :
  (1 + t**4 + t**5 + t**6 + t**7 + t**11)/((1 - t**2)**2*(1 - t**3)*(1 - t**6))
\end{lstlisting}

We now turn to GNO lattice quotients and mirror checks. Adding the half-integer coset $m \in \ZZ + \tfrac{1}{2}$ on $\SO(2) - [\USp(4)]$ (\Cref{fig:so2_usp4}) realizes the gauge--flavor quotient $(\SO(2) \times \USp(4))/\ZZ_2^{\text{diag}}$, since $-\ID_2 \in \SO(2)$ acts non-trivially on the bifundamental matter unless paired with $-\ID_4 \in \USp(4)$. Just as for $\UU(1)$ with two charge-$2$ hypermultiplets, the number of $\Delta = 1$ currents then increases from $1$ to $3$ \cite[Section~2.4]{Bourget:2020xdz}. We also compare \eqref{eq:monopole_formula} with \eqref{eq:molien_weyl} on the mirror pair $T_{[1^4]}^{[2,2]}[\SU(4)]$ (\Cref{fig:tsu4_1111_22}) and $T_{[2,2]}^{[1^4]}[\SU(4)] = \UU(2) - [\UU(4)]$ (\Cref{fig:sqcd_good}), confirming $\HS_C(T_{[1^4]}^{[2,2]}) = \HS_H(T_{[2,2]}^{[1^4]})$ \cite{Intriligator:1996ex,Hanany:1996ie,Cremonesi:2014uva}. Finally, \texttt{higgs\_hs} computes the Higgs-branch series of $[\UU(3)] - G_2$ (\Cref{fig:u3_g2}):
\begin{lstlisting}[style=mqpython]
q_osp = mq.Quiver("SO(2)-[USp(4)]")
print("SO(2) half=True :", q_osp.coulomb_hs(order=3, half_integer=True))
print("SO(2) half=False:", q_osp.coulomb_hs(order=3, half_integer=False))
hs_cb_m = mq.t_su([1, 1, 1, 1], [2, 2]).coulomb_hs(order=3)
hs_hb_m = mq.t_su([2, 2], [1, 1, 1, 1]).higgs_hs(order=3)
print("3d mirror match :", hs_cb_m == hs_hb_m, "->", hs_cb_m)
print("[U(3)]-G2 HB    :", mq.Quiver("[U(3)]-G2").higgs_hs(order=3))
\end{lstlisting}
\begin{lstlisting}[style=mqoutput]
SO(2) half=True : 1 + 3*t + 5*t**2 + 7*t**3
SO(2) half=False: 1 + t + 3*t**2 + 3*t**3
3d mirror match : True -> 1 + 15*t + 104*t**2 + 475*t**3
[U(3)]-G2 HB    : 1 + 21*t + 20*t**(3/2) + 231*t**2 + 350*t**(5/2) + 1855*t**3
\end{lstlisting}

\subsection{Continuous and Discrete Gauging and Global Gauge Forms}\label{subsec:gauging_global_forms}

We can gauge continuous or finite flavor symmetries on any refined \texttt{SeriesResult} through \texttt{hs.integrate()} (\texttt{integrate\_\allowbreak{}series}). For a compact Lie group $G_F$, setting \texttt{vector\_\allowbreak{}factor=True} inserts the $F$-term factor $\PE[-\chi_{\text{adj}(G_F)}\, t]$ (or $t^2$ when weighted by spin $2\Delta$) and integrates over the maximal torus against the Haar kernel $\Delta_{+, G_F}$.

In particular, integrating a node-refined series over $\UU(N)$ reproduces \texttt{q.unframe()} with that flavor node decoupled, whereas fixing its baryonic $\UU(1)$ fugacity to $1$ first gauges $\SU(N)$.

\texttt{hs.integrate()} also supports cyclic ($\ZZ_n$) and permutation ($S_n$ or $A_n$) groups together with the binary polyhedral subgroups ($\mathrm{BD}_n$, $\mathrm{BT}$, $\mathrm{BO}$, $\mathrm{BI}$) of $\SU(2)$ \cite{McKay:1981aap,Kronheimer:1989zs,Benvenuti:2006qr}. The $\rho$-isotypic Molien projection averaged over conjugacy classes $C \subset \Gamma$ is
\begin{equation}\label{eq:molien_finite}
\HS_{\rho}^{\Gamma}(t) = \frac{1}{|\Gamma|} \sum_{C \subset \Gamma} |C|\, \overline{\chi_{\rho}(C)}\, \HS\!\big(t, g(C)\cdot \bm{z}\big) \coma
\end{equation}
where $g(C)$ is a class representative acting on $\bm{z}$ and $\chi_{\rho}$ is the character of $\rho$ (with $\chi_{\rho} = 1$ when projecting onto $\Gamma$-invariants).

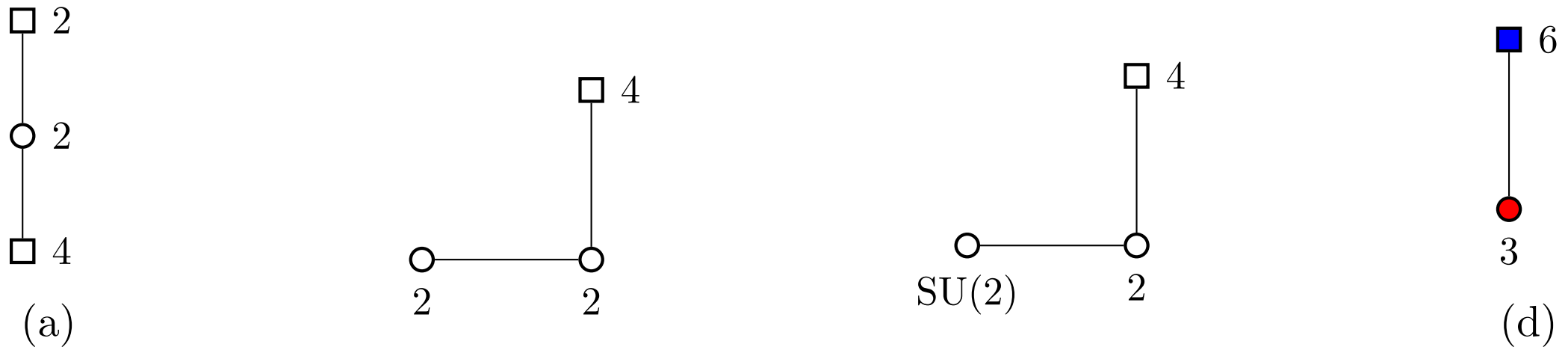
\begin{figure}[t!]
\captionsetup[subfigure]{justification=centering}
\centering
\begin{subfigure}[b]{0.22\textwidth}
\centering
\begin{tikzpicture}[baseline=0,font=\footnotesize,scale=0.68]
    \node[sqnode, label=right:{$2$}] (n0) at (0.0, 1.5) {};
    \node[node, label=right:{$2$}] (n1) at (0.0, 0.0) {};
    \node[sqnode, label=right:{$4$}] (n2) at (0.0, -1.5) {};
    \draw (n0) -- (n1);
    \draw (n1) -- (n2);
\end{tikzpicture}
\caption{$[\UU(2)] - \UU(2) - [\UU(4)]$.}
\label{fig:flav_2_2_4}
\end{subfigure}
\hfill
\begin{subfigure}[b]{0.25\textwidth}
\centering
\begin{tikzpicture}[baseline=0,font=\footnotesize]
    \node[node, label=below:{$2$}] (n0) at (0.0, 0.0) {};
    \node[node, label=below:{$2$}] (n1) at (1.5, 0.0) {};
    \node[sqnode, label=right:{$4$}] (n2) at (1.5, 1.5) {};
    \draw (n0) -- (n1);
    \draw (n1) -- (n2);
\end{tikzpicture}
\caption{$\UU(2) - \UU(2) - [\UU(4)]$.}
\label{fig:gauged_u2_2_4}
\end{subfigure}
\hfill
\begin{subfigure}[b]{0.27\textwidth}
\centering
\begin{tikzpicture}[baseline=0,font=\footnotesize]
    \node[node, label=below:{$\mathrm{SU}(2)$}] (n0) at (0.0, 0.0) {};
    \node[node, label=below:{$2$}] (n1) at (1.5, 0.0) {};
    \node[sqnode, label=right:{$4$}] (n2) at (1.5, 1.5) {};
    \draw (n0) -- (n1);
    \draw (n1) -- (n2);
\end{tikzpicture}
\caption{$\SU(2) - \UU(2) - [\UU(4)]$.}
\label{fig:gauged_su2_2_4}
\end{subfigure}
\hfill
\begin{subfigure}[b]{0.20\textwidth}
\centering
\begin{tikzpicture}[baseline=0,font=\footnotesize]
    \node[node, label=below:{$3$},fill=red] (n0) at (0.0, 0.0) {};
    \node[sqnode, label=right:{$6$},fill=blue] (n1) at (0.0, 1.5) {};
    \draw (n0) -- (n1);
\end{tikzpicture}
\caption{$\SO(3) - [\USp(6)]$.}
\label{fig:sec4_so3_usp6}
\end{subfigure}
\caption{Quiver diagrams generated with \texttt{.to\_tikz()} for (a)--(c) $[\UU(2)] - \UU(2) - [\UU(4)]$ and its $\UU(2)$ and $\SU(2)$ flavor gaugings, and (d) the orthosymplectic quiver $\SO(3) - [\USp(6)]$.}
\label{fig:sec4_gauging}
\end{figure}

Let us illustrate continuous flavor gauging by refining the Higgs-branch series of $[\UU(2)] - \UU(2) - [\UU(4)]$ (\Cref{fig:flav_2_2_4}) at node $0$ and gauging that symmetry by $\UU(2)$ or $\SU(2)$ to match \texttt{higgs\_hs} on \Cref{fig:gauged_u2_2_4,fig:gauged_su2_2_4}. Below we also check the Molien projection \eqref{eq:molien_finite}. Combining \eqref{eq:molien_finite} with \texttt{mq.pe()}, we project $\CC^2 = \PE[(z_1 + z_2)\, t]$ over the binary tetrahedral group $\mathrm{BT}$ ($|\mathrm{BT}| = 24$) to obtain the $E_6$ Kleinian singularity $\CC^2/\mathrm{BT}$, whose generators carry degrees $(6, 8, 12)$:
\begin{lstlisting}[style=mqpython]
hs_fl = mq.Quiver("[2]-2-[4]").higgs_hs(order=3, refined=[0])
yf0, xf0 = hs_fl.node_fugacities[0]
hs_u2 = hs_fl.integrate("U(2)", fugacities=0, vector_factor=True)
hs_su2 = hs_fl.subs({xf0: 1}).integrate(
    "SU(2)", fugacities=[yf0], vector_factor=True)
print("U(2) gauged HB :", hs_u2, "| match:",
      hs_u2 == mq.Quiver("(2)-(2)-[4]").higgs_hs(order=3))
print("SU(2) gauged HB:", hs_su2, "| match:",
      hs_su2 == mq.Quiver("SU(2)-2-[4]").higgs_hs(order=3))
hs_bt = mq.pe("(z_1 + z_2)*t", order=12).integrate(
    "BT", fugacities="z_1, z_2", representation="fundamental")
print("C^2 / BT (E6)  :", hs_bt, "| PL:", hs_bt.pl())
\end{lstlisting}
\begin{lstlisting}[style=mqoutput]
U(2) gauged HB : 1 + 15*t + 119*t**2 + 634*t**3 | match: True
SU(2) gauged HB: 1 + 16*t + 147*t**2 + 909*t**3 | match: True
C^2 / BT (E6)  : 1 + t**6 + t**8 + 2*t**12 | PL: t**6 + t**8 + t**12
\end{lstlisting}

Discrete symmetries can also act inside gauge nodes without permuting vertices. Indeed, \texttt{discrete\_\allowbreak{}gauging} gauges $\ZZ_2^{\mathcal{C}}$ charge conjugation on $\UU(N)$ or $\SO(N)$ nodes and promotes $\UU(N)$ to the principal extension $\UU(N) \rtimes \ZZ_2^{\mathcal{C}}$ on both branches, extending the $\SU(N) \rtimes \ZZ_2^{\mathcal{C}}$ construction of \cite{Bourget:2018ond,Arias-Tamargo:2019jyh,Arias-Tamargo:2021ppf}. For an orthogonal algebra $\so(N)$ with $N = 2r + \epsilon$ ($\epsilon \in \{0, 1\}$), \texttt{MQTools} likewise distinguishes the connected groups $\SO(N)$ and $\mathrm{Spin}(N)$ from the disconnected forms $\mathrm{O}^\pm(N)$ and $\mathrm{Pin}^\pm(N)$ obtained by gauging $\ZZ_2^{\mathcal{C}}$ \cite{Aharony:2013kma,Cremonesi:2014kwa,Cremonesi:2014uva,Cabrera:2017ucb,Bourget:2020xdz,Harding:2025vov}. While $\mathrm{Spin}(N)$ and $\mathrm{Pin}^\pm(N)$ restrict integer fluxes to the coroot sublattice $\sum_{a=1}^r m_a \in 2\ZZ$, gauging $\ZZ_2^{\mathcal{C}}$ projects the Casimir ring of the residual subgroup $\mathrm{O}(2f_0 + \epsilon)$ onto parity $(-1)^{\eta(\bm{m})}$ as follows:
\begin{equation}\label{eq:ortho_parity_prefactor}
P_{\mathrm{O}(2f_0 + \epsilon)}^{(\eta)}(t) = \begin{cases}
\displaystyle \prod_{j=1}^{f_0} \frac{1}{1 - t^{2j}} & \text{for } \eta \equiv 0 \pmod 2 \coma \\[1.6ex]
\displaystyle \frac{t^{f_0}}{\prod_{j=1}^{f_0} (1 - t^{2j})} & \text{for } \eta \equiv 1 \pmod 2 \text{ and } \epsilon = 0 \coma \\[1.6ex]
0 & \text{for } \eta \equiv 1 \pmod 2 \text{ and } \epsilon = 1 \fstop
\end{cases}
\end{equation}
Here, $f_0$ counts vanishing components of $\bm{m}$. On an isolated node, one has $\eta(\bm{m}) = 0$ for $\mathrm{O}^+(N)$ and $\mathrm{Pin}^+(N)$, whereas $\eta(\bm{m}) \equiv \sum_{a=1}^r m_a \pmod 2$ for $\mathrm{O}^-(N)$ and $\mathrm{Pin}^-(N)$.\footnote{When an $\mathrm{O}^\pm(N)$ or $\mathrm{Pin}^\pm(N)$ node couples to gauge neighbors via bifundamental edges of odd multiplicity, $\eta(\bm{m})$ also includes the flux sums of those neighbors modulo $2$ \cite[Section~5]{Harding:2025vov}.} For odd $N = 2r + 1$ ($\epsilon = 1$), the central element $-\ID_N \in \mathrm{O}(N) \setminus \SO(N)$ acts as the identity on $\so(N)$, leaving no $\ZZ_2^{\mathcal{C}}$-odd Casimir invariant. Therefore, $P_{\mathrm{O}(2f_0 + 1)}^{(1)}(t) = 0$ removes all odd-$m$ monopole sectors on $\mathrm{O}^-(3) - [\USp(6)]$ and restricts the sum to $m \in 2\ZZ_{\ge 0}$, matching both $\mathrm{Spin}(3) - [\USp(6)]$ and $\mathrm{Pin}^+(3) - [\USp(6)]$, whereas $\mathrm{O}^+(3) - [\USp(6)]$ agrees with $\SO(3) - [\USp(6)]$ (\Cref{fig:sec4_so3_usp6}). We verify \eqref{eq:ortho_parity_prefactor} for these five global forms below and gauge $\ZZ_2^{\mathcal{C}}$ on $\UU(2) - [\UU(4)]$ (\Cref{fig:sqcd_good}), reducing the Coulomb symmetry from $\su(2)$ to $\uu(1)$ and the Higgs symmetry from $\su(4)$ to $\so(4)$ ($\dim \so(4) = 6$), consistent with the principal-extension mechanism of \cite{Arias-Tamargo:2019jyh}:
\begin{lstlisting}[style=mqpython]
for gf in ["SO(3)", "O+(3)", "Spin(3)", "O-(3)", "Pin+(3)"]:
    hs_gf = mq.Quiver(f"{gf}-[USp(6)]").coulomb_hs(order=6)
    print(f"{gf + '-[USp(6)]':15s}: {hs_gf}")
q_u2 = mq.Quiver("2-[4]")
print("U(2)-[4] Z2^C CB:", q_u2.coulomb_hs(order=4, discrete_gauging=[0]))
print("U(2)-[4] Z2^C HB:", q_u2.higgs_hs(order=4, discrete_gauging=[0]))
\end{lstlisting}
\begin{lstlisting}[style=mqoutput]
SO(3)-[USp(6)] : 1 + 2*t**2 + t**3 + 3*t**4 + 2*t**5 + 4*t**6
O+(3)-[USp(6)] : 1 + 2*t**2 + t**3 + 3*t**4 + 2*t**5 + 4*t**6
Spin(3)-[USp(6)]: 1 + t**2 + 2*t**4 + t**5 + 2*t**6
O-(3)-[USp(6)] : 1 + t**2 + 2*t**4 + t**5 + 2*t**6
Pin+(3)-[USp(6)]: 1 + t**2 + 2*t**4 + t**5 + 2*t**6
U(2)-[4] Z2^C CB: 1 + t + 6*t**2 + 8*t**3 + 20*t**4
U(2)-[4] Z2^C HB: 1 + 6*t + 56*t**2 + 230*t**3 + 843*t**4
\end{lstlisting}

\subsection{Diagram Automorphisms and Quiver Wreathing}\label{subsec:wreathing_discrete_gauging}

\begin{figure}[t!]
\captionsetup[subfigure]{justification=centering}
\centering
\begin{subfigure}[b]{0.46\textwidth}
\centering
\begin{tikzpicture}[baseline=0,font=\footnotesize,scale=0.55]
    \node[node, label=right:{$1$}] (n0) at (3.0, 0.475) {};
    \node[node, label=right:{$1$}] (n1) at (-0.475, 3.0) {};
    \node[node, label=above right:{$2$}] (n2) at (0.0, -0.0) {};
    \node[node, label=left:{$1$}] (n3) at (-3.0, -0.475) {};
    \node[node, label=right:{$1$}] (n4) at (0.475, -3.0) {};
    \draw (n0) -- (n2);
    \draw (n1) -- (n2);
    \draw (n2) -- (n3);
    \draw (n2) -- (n4);
\end{tikzpicture}
\caption{$D_4^{(1)}$ quiver.}
\label{fig:sec4_d4}
\end{subfigure}
\hfill
\begin{subfigure}[b]{0.48\textwidth}
\centering
\begin{tikzpicture}[baseline=0,font=\footnotesize,scale=0.55]
    \node[node, label=right:{$1$}] (n0) at (2.106, 2.248) {};
    \node[node, label=right:{$2$}] (n1) at (1.086, 1.16) {};
    \node[node, label=right:{$3$}] (n2) at (-0.0, 0.0) {};
    \node[node, label=above:{$2$}] (n3) at (-1.547, 0.361) {};
    \node[node, label=left:{$1$}] (n4) at (-3.0, 0.7) {};
    \node[node, label=right:{$2$}] (n5) at (0.461, -1.521) {};
    \node[node, label=right:{$1$}] (n6) at (0.894, -2.948) {};
    \draw (n0) -- (n1);
    \draw (n1) -- (n2);
    \draw (n2) -- (n3);
    \draw (n2) -- (n5);
    \draw (n3) -- (n4);
    \draw (n5) -- (n6);
\end{tikzpicture}
\caption{$E_6^{(1)}$ quiver.}
\label{fig:sec4_e6}
\end{subfigure}
\caption{Quiver diagrams generated with \texttt{.to\_tikz()} for (a) $D_4^{(1)}$ with $\mathrm{Aut}(D_4^{(1)}) \cong S_4$ and (b) $E_6^{(1)}$ with $\mathrm{Aut}(E_6^{(1)}) \cong S_3$.}
\label{fig:sec4_wreathing}
\end{figure}
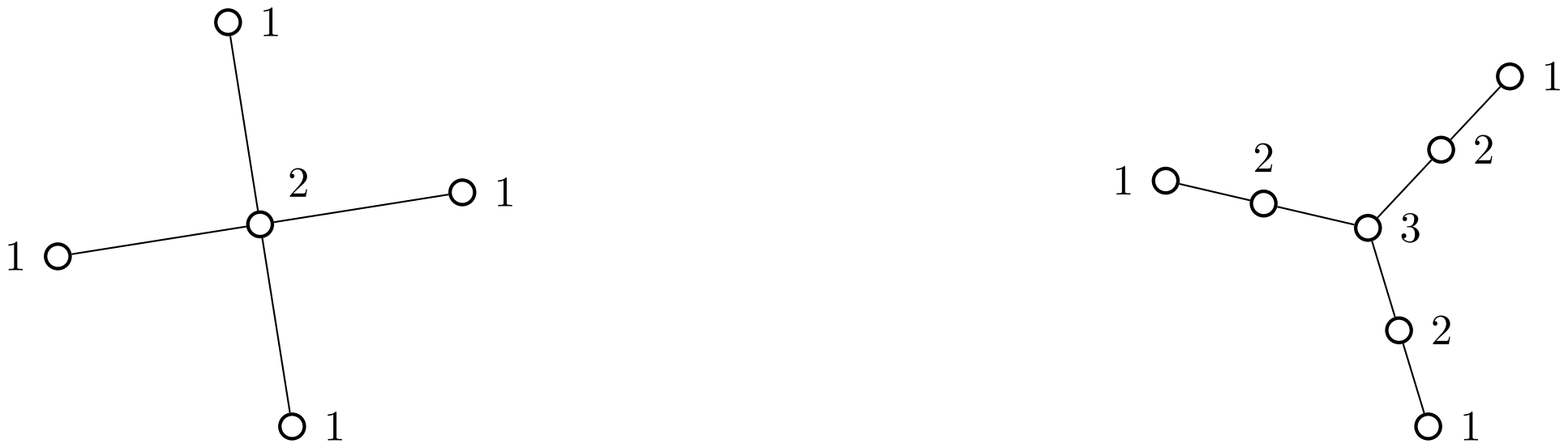

A quiver $Q$ can also admit a finite group of diagram automorphisms $\mathrm{Aut}(Q)$ that permute vertices sharing the same group type, rank, and edge multiplicities. \texttt{q.symmetries} (\texttt{get\_\allowbreak{}symmetries}) computes $\mathrm{Aut}(Q)$ from the labeled graph. \texttt{q.get\_\allowbreak{}subgroups()} (\texttt{find\_\allowbreak{}all\_\allowbreak{}subgroups}) then enumerates all subgroups $\Gamma \subseteq \mathrm{Aut}(Q)$; generalizing permutation quotients of bouquet quivers \cite{Hanany:2018dvd,Hanany:2018cgo}, each $\Gamma$ defines a wreathed quiver $Q \rtimes \Gamma$ with disconnected gauge group $(\prod_v G_v) \rtimes \Gamma$ \cite{Bourget:2020bxh,Hanany:2023uzn,Grimminger:2024mks,Lawrie:2025exx}. Distinct embeddings inside $\mathrm{Aut}(Q)$ need not be equivalent. Note that isomorphic subgroups $\Gamma_1 \cong \Gamma_2 \subseteq \mathrm{Aut}(Q)$ in distinct conjugacy classes act with different cycle structures on $Q$ and therefore define inequivalent theories \cite{Bourget:2020bxh}. On $D_4^{(1)}$ (\Cref{fig:sec4_d4}), for instance, $\mathrm{Aut}(D_4^{(1)}) \cong S_4$ permutes the four $\UU(1)$ legs around the central $\UU(2)$ node. In total, $S_4$ has $30$ subgroups. Its nine $\ZZ_2$ subgroups split into single leg exchanges and double transpositions, whereas its four $\ZZ_2 \times \ZZ_2$ subgroups split into the normal Klein four-group and three non-normal copies.

We denote by $\widetilde{P}_{G_u}(t; \bm{m}_u) = \prod_{k=1}^{r_u} (1 - t^{d_k(\bm{m}_u)})^{-1}$ the Casimir factor \eqref{eq:delta_prefactor} of node $u$ prior to $\UU(1)_{\text{diag}}$ decoupling. When $\Gamma$ fixes the central node $u_0$ where $\UU(1)_{\text{diag}}$ is decoupled on an unframed star quiver and permutes the outer legs, setting $P_{\UU(r_u)}(t; \bm{m}_u) = (1 - t)^{\delta_{u, u_0}} \widetilde{P}_{\UU(r_u)}(t; \bm{m}_u)$ substitutes $t \mapsto t^{|c|}$ along each outer cycle $c$ while keeping $(1 - t)$ at $u_0$ \cite{Hanany:2018cgo,Bourget:2020bxh,Giacomelli:2024sex}. More generally, a connected quiver with gauge group $G = (\prod_{u \in V_{\text{gauge}}} \UU(r_u))/\UU(1)_{\text{diag}}$ has quotient magnetic lattice $\Lambda_m = (\bigoplus_{u \in V_{\text{gauge}}} \ZZ^{r_u})/\ZZ\bm{1}$ modulo shifts $m_{u,a} \mapsto m_{u,a} + 1$, even when $\Gamma$ fixes no node or inverts edges of odd multiplicity. Whenever the obstruction class in the chiral ring vanishes, \texttt{q.wreathed\_\allowbreak{}hs(subgroup,\allowbreak{} branch=\allowbreak{}"coulomb")} computes \cite{Hanany:2023uzn,Grimminger:2024mks,Arias-Tamargo:2026rrf,Lawrie:2026xxx}
\begin{equation}\label{eq:wreathing_formula}
\HS_C(Q \rtimes \Gamma; t, \bm{z}_\Gamma) = \frac{(1 - t)^{\delta_{\text{dec}}}}{|\Gamma|} \sum_{\gamma \in \Gamma} \sum_{[\bm{m}] \in \Lambda_m^\gamma / \mathcal{W}_G^\gamma} \epsilon_\gamma(\bm{m})\, \bm{z}_\Gamma^{\,\bm{J}(\bm{m})}\, t^{\Delta(\bm{m})} \prod_{c \in \mathcal{C}(\gamma)} \widetilde{P}_{G_{u_c}}\!\big(t^{|c|}; \bm{m}_c\big) \fstop
\end{equation}
Here, $\mathcal{C}(\gamma)$ partitions $V_{\text{gauge}}$ into disjoint $\gamma$-cycles $c$ of length $|c|$ with representative $u_c = \min(c)$ and cycle-constant flux $\bm{m}_u = \bm{m}_c$. We set $\delta_{\text{dec}} = 1$ on unframed quivers of unitary nodes (when connected), where the $\gamma$-invariant $\UU(1)_{\text{diag}}$ Casimir contributes $(1 - t)$ outside the cycle product (or $(1 - t^2)$ under \texttt{double\_\allowbreak{}charge=True}), and $\delta_{\text{dec}} = 0$ on framed or non-unitary quivers.\footnote{On a disconnected quiver whose unframed components of unitary nodes are permuted by $\gamma$ into orbits of length $\ell_\beta$, the factor $(1 - t)^{\delta_{\text{dec}}}$ generalizes to $\prod_\beta (1 - t^{\ell_\beta})$.} Topological refinement identifies $z_u \mapsto z_{\mathcal{O}}$ on each $\Gamma$-orbit $\mathcal{O} \in V_{\text{gauge}}/\Gamma$, so $\bm{z}_\Gamma^{\,\bm{J}(\bm{m})} = \prod_{\mathcal{O}} z_{\mathcal{O}}^{J_{\mathcal{O}}(\bm{m})}$ with $J_{\mathcal{O}}(\bm{m}) = \sum_{u \in \mathcal{O}} \sum_{a=1}^{r_u} m_{u,a}$. For $\delta_{\text{dec}} = 1$, shift neutrality imposes $\prod_{\mathcal{O} \in V_{\text{gauge}}/\Gamma} z_{\mathcal{O}}^{|\mathcal{O}| r_{\mathcal{O}}} = 1$ and leaves $|V_{\text{gauge}}/\Gamma| - 1$ independent fugacities. Finally, $\epsilon_\gamma(\bm{m}) = \prod_{c \in \mathcal{C}(\gamma)} (-1)^{w_{\text{eff}}(\gamma, c)\sum_{p=1}^{r_c} m_{c,p}} \in \{\pm 1\}$ is the monopole parity, which reduces to $\epsilon_\gamma(\bm{m}) = 1$ whenever $\Gamma$ fixes $u_0$ and preserves an orientation of all edges of odd multiplicity.

For a $\ZZ_2$ reflection bisecting edges of multiplicity $w_{ab}$ while fixing a decoupling vertex, each $\ZZ_2$-invariant flux acquires a sign $(-1)^{w_{ab} m_a}$ per bisected edge \cite[Section~2.5]{Arias-Tamargo:2026rrf}. General subgroups $\Gamma \subseteq \mathrm{Aut}(Q)$ require more care. To extend quiver wreathing to unitary quivers with cycles or multiple edges, we must track how $\Gamma$ acts on the chiral ring of $\mathcal{M}_C$ and verify that these signs close into a group action \cite{Bullimore:2015lsa,Braverman:2016wma,Bourget:2018ond,Hanany:2023uzn,Grimminger:2024mks,Lawrie:2026xxx}.

Let us consider an unframed quiver $Q$ with nodes $\UU(r_a)$ ($a = 1, \dots, M$) and $w_{ab} \in \ZZ_{\ge 0}$ bifundamental hypermultiplets on each pair $\{a, b\}$, and fix an orientation $(a \to b)$ as specified below. In the abelianized description of the chiral ring on $\mathcal{M}_C$ \cite{Bullimore:2015lsa}, bare monopole operators $v_{\bm{m}}$ labeled by cocharacters $\bm{m} = (m_{a,p})$ multiply according to
\begin{equation}\label{eq:bdg_abelian_product}
\begin{split}
v_{\bm{m}}\, v_{\bm{n}} = v_{\bm{m}+\bm{n}} &\left[\prod_{a=1}^{M} \prod_{1 \le p < p' \le r_a} \big({-}(\varphi_{a,p} - \varphi_{a,p'})^2\big)^{-D(m_{a,p} - m_{a,p'},\, n_{a,p} - n_{a,p'})}\right] \\
&\times \prod_{(a \to b)} \prod_{p=1}^{r_a} \prod_{q=1}^{r_b} (\varphi_{a,p} - \varphi_{b,q})^{w_{ab}\, D(m_{a,p} - m_{b,q},\, n_{a,p} - n_{b,q})} \coma
\end{split}
\end{equation}
where $\varphi_{a,p}$ are the Cartan scalars in the vector multiplet and $D(x, y) = \tfrac{1}{2}(|x| + |y| - |x + y|) = [-x]_+ + [-y]_+ - [-(x + y)]_+$ with $[z]_+ = \max(z, 0)$. This relation descends to $\Lambda_m$ since only differences appear. A permutation $\varphi_{a,p} \mapsto \varphi_{\gamma(a),p}$ under $\gamma \in \Gamma$ leaves the W-boson factors within each node in \eqref{eq:bdg_abelian_product} invariant and multiplies $(\varphi_{a,p} - \varphi_{b,q})^{w_{ab}}$ by $(-1)^{w_{ab}}$ whenever $\gamma$ reverses $(a \to b)$. Edges of even multiplicity ($w_{ab} \in 2\ZZ$) produce no sign. Any $\Gamma$-orbit of edges with odd multiplicity in which no element of $\Gamma$ reverses an edge admits a $\Gamma$-equivariant orientation, which we adopt so those orbits produce no sign either. We orient all remaining edges by $a < b$, leaving only the set $E_{\text{sr}}$ of edges ($a < b$) of odd multiplicity in self-reversing $\Gamma$-orbits, whose phase is
\begin{equation}\label{eq:bdg_s0}
S_0(\gamma, \bm{m}) = \sum_{\substack{(a,b) \in E_{\text{sr}} \\ \gamma(a) > \gamma(b)}} \sum_{p=1}^{r_a} \sum_{q=1}^{r_b} [m_{b,q} - m_{a,p}]_+ \pmod{2} \coma
\end{equation}
so that $\widetilde{\gamma}_0(v_{\bm{m}}) = (-1)^{S_0(\gamma, \bm{m})} v_{\gamma(\bm{m})}$ preserves every multiplication relation in \eqref{eq:bdg_abelian_product} on $\Lambda_m$.

Group composition need not close under $\widetilde{\gamma}_0$ alone. Since $[x]_+ + [-x]_+ = |x| \equiv x \pmod{2}$, the coboundary $(\delta S_0)(\gamma_1, \gamma_2; \bm{m}) \equiv S_0(\gamma_1, \gamma_2\bm{m}) + S_0(\gamma_2, \bm{m}) - S_0(\gamma_1\gamma_2, \bm{m}) \pmod{2}$ receives contributions only from edges $(a, b) \in E_{\text{sr}}$ inverted by $\gamma_2$ and inverted back by $\gamma_1$, collapsing to a linear functional of the topological charges \cite{Lawrie:2026xxx}
\begin{equation}\label{eq:wreathing_coboundary}
(\delta S_0)(\gamma_1, \gamma_2; \bm{m}) \equiv \sum_{\substack{(a,b) \in E_{\text{sr}} \\ \gamma_2(a) > \gamma_2(b),\, \gamma_1\gamma_2(a) < \gamma_1\gamma_2(b)}} \left( r_b \sum_{p=1}^{r_a} m_{a,p} + r_a \sum_{q=1}^{r_b} m_{b,q} \right) \pmod{2} \fstop
\end{equation}
We twist $\widetilde{\gamma}_0$ by $\ZZ_2$ phases $\chi(\gamma) \in \mathrm{Hom}(\Lambda_{\text{top}}, \FF_2)$ and define $\widehat{\gamma}(v_{\bm{m}}) = (-1)^{S_0(\gamma, \bm{m}) + \langle \chi(\gamma),\, \bm{m} \rangle} v_{\gamma(\bm{m})}$ with $\langle \chi(\gamma), \bm{m} \rangle = \sum_{a=1}^M \chi_a(\gamma) \sum_{p=1}^{r_a} m_{a,p} \pmod{2}$.\footnote{More generally, one may twist $\widetilde{\gamma}_0$ by $\UU(1)$ phases in $\mathrm{Hom}(\Lambda_{\text{top}}, \UU(1))$; on $K_N^{(k)}/\UU(1)$, higher-order phases first trivialize the $\FF_2$ class $[\delta s_0] \neq 0$ at $N = 8$ and odd $k$ \cite{Lawrie:2026xxx}.} Shift invariance on $\Lambda_m$ and closure $\widehat{\gamma}_1 \circ \widehat{\gamma}_2 = \widehat{\gamma_1\gamma_2}$ hold if and only if $\chi$ satisfies
\begin{equation}\label{eq:wreathing_cocycle_eq}
\chi_a(\gamma_1\gamma_2) + \chi_{\gamma_2(a)}(\gamma_1) + \chi_a(\gamma_2) \equiv (\delta s_0)_a(\gamma_1, \gamma_2) \, (\text{mod } 2) \coma \sum_{a} r_a \chi_a(\gamma) \equiv 0 \, (\text{mod } 2) \coma
\end{equation}
which defines a cohomology class $[\delta s_0] \in H^2\big(\Gamma, \mathrm{Hom}(\Lambda_{\text{top}}, \FF_2)\big)$ \cite{Lawrie:2026xxx}. When $[\delta s_0] \neq 0$, $\Gamma$ lifts only projectively to an extension by $\ZZ_2$ topological symmetries, obstructing $\Gamma$-wreathing by a discrete anomaly. When $[\delta s_0] = 0$, \texttt{MQTools} solves \eqref{eq:wreathing_cocycle_eq} over $\FF_2$. Shifting $\chi$ by a $1$-coboundary in $B^1$ conjugates $\widehat{\Gamma}$ by a $\ZZ_2$ topological symmetry and leaves all cycle sums $\sum_{u \in c} \chi_u(\gamma) \pmod{2}$ invariant, so inequivalent lifts form a torsor over $H^1\big(\Gamma, \mathrm{Hom}(\Lambda_{\text{top}}, \FF_2)\big)$. We pick a lift compatible with subgroup restriction $\Gamma \subseteq \mathrm{Aut}(Q)$ by ordering $2$-primary elements ($\mathrm{ord}(\gamma) = 2^k$) by increasing cycle length, setting $2^m$-cycle parities from antipodal chords of odd multiplicity, and assigning equal parities to $1$-cycles of $(Q, \gamma)$ related by degree-color refinement (the Weisfeiler--Lehman test \cite{Shervashidze:2011}).\footnote{Any $1$-cycles left undetermined by \eqref{eq:wreathing_cocycle_eq}, such as on framed quivers, are assigned zero parity in the basis of node fluxes.}

Once $\chi$ is fixed, restricting $\widehat{\gamma}$ to a $\gamma$-invariant flux $[\bm{m}] \in \Lambda_m^\gamma$ ($\bm{m}_u = \bm{m}_c \in \ZZ^{r_c}$ along $c \in \mathcal{C}(\gamma)$) simplifies the monopole phase, since every closed orbit between cycles in $E_{\text{sr}}$ flips orientation the same number of times in both directions. Telescoping these flips gives the cycle parity
\begin{equation}\label{eq:weff_trace_parity}
w_{\text{eff}}(\gamma, c) \equiv \sum_{u \in c} \chi_u(\gamma) + N_{\text{intra}}(\gamma, c)\,(r_c + 1) + \sum_{c' \neq c} K_{cc'}(\gamma)\, r_{c'} \pmod{2} \coma
\end{equation}
where $K_{cc'}(\gamma) = |\{(a, b) \in E_{\text{sr}} : a \in c,\, b \in c',\, \gamma(a) > \gamma(b)\}|$ and $N_{\text{intra}}(\gamma, c) = |\{(a, b) \in E_{\text{sr}} : a, b \in c,\, \gamma(a) > \gamma(b)\}|$. Summing $r_c w_{\text{eff}}(\gamma, c)$ over $c \in \mathcal{C}(\gamma)$ cancels symmetric pairs $K_{cc'} r_c r_{c'}$ and $r_c(r_c + 1) \in 2\ZZ$ to leave $\sum_c r_c w_{\text{eff}}(\gamma, c) \equiv \sum_a r_a \chi_a(\gamma) \equiv 0 \pmod{2}$ by \eqref{eq:wreathing_cocycle_eq}. Hence $\epsilon_\gamma(\bm{m})$ is shift-invariant and independent of the cycle gauge-fixing $\UU(1)_{\text{diag}}$.

Let us compare \eqref{eq:weff_trace_parity} with the $\ZZ_2$ prescription for bisected edges of \cite[Section~2.5]{Arias-Tamargo:2026rrf} in three regimes.

\begin{enumerate}
    \item \textit{Compatibility for $\Gamma = \ZZ_2$ and decoupling-node invariance}: On an odd necklace $A_{2k}^{(1)}$ under $\sigma = (1, 2k)\cdots(k, k+1)$ fixing node $0$ and bisecting $(k, k+1)$, \eqref{eq:weff_trace_parity} gives $w_{\text{eff}}(\sigma, (0)) = w_{\text{eff}}(\sigma, (k, k+1)) = 1$, i.e., $(-1)^{m_0 + m_k}$. Setting $m_0 = 0$ recovers $\epsilon_\sigma(m_k) = (-1)^{m_k}$ \cite{Arias-Tamargo:2026rrf}, while keeping $(-1)^{m_0 + m_k}$ preserves shift invariance and allows dihedral groups $D_{2k+1}$ without a $\Gamma$-fixed vertex to decouple a primitive $\gamma$-cycle in each twisted sector.
    \item \textit{Higher-order cycles ($|c| \neq 2$) and symmetric $1$-cycles}: Odd permutations without $2$-cycles carry non-zero parities on graphs of degree at least $3$. On $K_5^{(1)}/\UU(1)$, the $4$-cycle $\gamma = (1\,2\,3\,4) \in \ZZ_4 \subset S_5$ bisects no edge, yet $\sign(\gamma) = -1$ flips $\prod_{a=0}^4 u_a^+ = \prod_{0 \le a < b \le 4}(\varphi_a - \varphi_b)$ on the single-spike monopoles $u_a^+ = v_{[\bm{e}_a]}$ and forces $w_{\text{eff}}(\gamma, (0)) = w_{\text{eff}}(\gamma, (1\,2\,3\,4)) = 1$. This projects $[t^4]\,\HS_C(K_5^{(1)} \rtimes \ZZ_4)$ from $7$ to $5$ under \texttt{double\_\allowbreak{}charge=True}. Equalizing symmetric $1$-cycles under $\langle(3, 4)\rangle$ likewise preserves $z_1 \leftrightarrow z_2$ symmetry ($[t^4]\,\HS_C = 9$), giving integer series with non-negative coefficients for all $19$ subgroup classes of $S_5$.
    \item \textit{Complete-graph obstructions ($[\delta s_0] \neq 0$)}: On $K_N^{(k)}/\UU(1)$ ($N \ge 2$, $k \ge 1$), mirror to $(A_{N-1}, A_{kN-1})$ \cite{Xie:2012hs,DelZotto:2014kka,Giacomelli:2020ryy}, single-spike monopoles satisfy $\prod_{a=1}^N u_a^+ = \prod_{1 \le a < b \le N} (\varphi_a - \varphi_b)^k$. Every subgroup $\Gamma \subseteq S_N$ is unobstructed when $k$ is even or $N$ is odd, whereas for even $N = 2m$ and odd $k$ one has $[\delta s_0] = 0$ if and only if $\Gamma \hookrightarrow S_{2m} \subset \mathrm{O}(2m)$ lifts to $(\{\pm 1\}^{2m} \rtimes S_{2m}) \cap \SO(2m)$, which for $N \in \{2, 4, 6\}$ holds if and only if $\Gamma \subseteq A_{2m}$ or $\Gamma$ has a vertex orbit of odd size (see \cite{Lawrie:2026xxx} for details). On $K_4^{(1)}$, wreathing by $\ZZ_4$, non-normal $\ZZ_2 \times \ZZ_2$, $D_4$, or $S_4$ is therefore obstructed by $[\delta s_0] \neq 0$, while the normal Klein four-group (\texttt{"normal\_\allowbreak{}klein"}) and $A_4$ (together with all $11$ classes of $K_4^{(2)}$ and all $19$ classes of $K_5^{(1)}$) remain unobstructed.
\end{enumerate}

\texttt{q.wreathed\_\allowbreak{}hs(subgroup,\allowbreak{} branch=\allowbreak{}"higgs")} applies the Weyl integration formula for disconnected groups on the Higgs branch \cite{Wendt:2001,Bourget:2017tmt,Bourget:2018ond}, so the series becomes
\begin{equation}\label{eq:wreathed_higgs}
\HS_H(Q \rtimes \Gamma; t, \bm{x}) = \frac{1}{|\Gamma|} \sum_{\gamma \in \Gamma} \oint_{T_{G^\gamma}} d\mu_{G^\gamma}(\bm{w})\, \frac{\det_{\fg_\CC}\!\big(\ID - t\, P(\gamma)\rho_{\text{adj}}(\bm{w})\big)}{\det_{\mathcal{R}_{\text{half}}}\!\big(\ID - t^{1/2}\, P(\gamma)\rho_{\text{half}}(\bm{w}, \bm{x})\big)} \coma
\end{equation}
where $P(\gamma)$ permutes gauge and matter copies along $\gamma$-orbits. Each gauge cycle $c$ enters the $F$-term numerator at $t^{|c|}$. An undirected edge orbit $\mathcal{O}$ of length $\ell_{\text{undir}}$ instead enters the denominator at $t^{\ell_{\mathcal{O}}/2}$, where $\ell_{\mathcal{O}} = \ell_{\text{undir}}$ if $\gamma^{\ell_{\text{undir}}}$ preserves edge orientation whereas $\ell_{\mathcal{O}} = 2\ell_{\text{undir}}$ whenever swapping the endpoints $u \leftrightarrow v$ exchanges the half-hypermultiplets $(Q_{uv}, \widetilde{Q}_{vu})$.

Let us illustrate subgroup enumeration and Coulomb-branch wreathing on $D_4^{(1)}$ (\Cref{fig:sec4_d4}), where non-conjugate subgroups of orders $2$ and $4$ produce distinct series. We also compute $\ZZ_2$ wreathing on the Higgs branch of $E_6^{(1)}$ (\Cref{fig:sec4_e6}), extending $\mathrm{BT}$ to the binary octahedral group $\mathrm{BO} \cong \mathrm{BT} \rtimes \ZZ_2$ ($|\mathrm{BO}| = 48$) and reproducing $\CC^2/\mathrm{BO}$ with coordinates placed at $t^{1/2}$ to match \eqref{eq:wreathed_higgs}:
\begin{lstlisting}[style=mqpython]
q_d4 = mq.affine_dynkin_quiver("D4")
subs = q_d4.get_subgroups()
print(f"Aut(D4^(1)) = {q_d4.symmetries.name} (order {q_d4.symmetries.order}), "
      f"closed subgroups: {len(subs)}")
d4_subs = ["S2", "double_transposition", "Z4",
           "normal_klein", "non_normal_klein"]
for sub in d4_subs:
    hs_w = q_d4.wreathed_hs(sub, branch="coulomb", order=3)
    print(f"D4^(1) / {sub:20s}: {hs_w}")
hs_e6_z2 = mq.affine_dynkin_quiver("E6").wreathed_hs(
    "Z2", branch="higgs", order=8)
hs_bo = mq.pe("(z_1 + z_2)*t**(1/2)", order=8).integrate(
    "BO", fugacities="z_1, z_2", representation="fundamental")
print("E6^(1)/Z2 HB:", hs_e6_z2, "| == C^2/BO:", hs_e6_z2 == hs_bo)
\end{lstlisting}
\begin{lstlisting}[style=mqoutput]
Aut(D4^(1)) = S4 (order 24), closed subgroups: 30
D4^(1) / S2                  : 1 + 21*t + 195*t**2 + 1155*t**3
D4^(1) / double_transposition: 1 + 16*t + 160*t**2 + 985*t**3
D4^(1) / Z4                  : 1 + 9*t + 83*t**2 + 497*t**3
D4^(1) / normal_klein        : 1 + 10*t + 90*t**2 + 515*t**3
D4^(1) / non_normal_klein    : 1 + 15*t + 125*t**2 + 685*t**3
E6^(1)/Z2 HB: 1 + t**4 + t**6 + t**8 | == C^2/BO: True
\end{lstlisting}

We next test wreathing by subgroups that invert edges, together with discrete anomalies (\texttt{double\_\allowbreak{}charge=True}). While gauging $S_3$ on $A_2^{(1)}$ projects out all $\su(3)$ currents of spin $1$ to reproduce \cite[Section~3.5.8]{Arias-Tamargo:2026rrf} and \texttt{"normal\_\allowbreak{}klein"} ($V_4$) remains anomaly-free on $K_4^{(1)}$, the cyclic subgroup $\ZZ_4 \subset \mathrm{Aut}(K_4^{(1)})$ has $[\delta s_0] \neq 0$, so \texttt{wreathed\_hs} rejects it with a \texttt{ValueError} signaling the discrete anomaly. No such obstruction arises on $K_5^{(1)}$. In that case, both $\ZZ_4 = \langle(1\,2\,3\,4)\rangle$ (constructed with \texttt{generate\_\allowbreak{}subgroup}) and the symmetric group $S_5$ give series with non-negative coefficients:
\begin{lstlisting}[style=mqpython]
q_a2 = mq.affine_dynkin_quiver("A2")
hs_a2 = q_a2.wreathed_hs("S3", order=4, double_charge=True)
print("A2^(1)/S3 CB  :", hs_a2, "| PL:", hs_a2.pl())
q_k4 = mq.Quiver([1] * 4,
                 [(i, j, 1) for i in range(4) for j in range(i + 1, 4)])
print("K4^(1) / V4 CB:",
      q_k4.wreathed_hs("normal_klein", order=3, double_charge=True))
try:
    q_k4.wreathed_hs("Z4", order=2, double_charge=True)
except ValueError as exc:
    print("K4^(1) / Z4   :", type(exc).__name__, "->",
          str(exc).split(":")[0])
q_k5 = mq.Quiver([1] * 5,
                 [(i, j, 1) for i in range(5) for j in range(i + 1, 5)])
sg_z4 = mq.generate_subgroup([[(1, 2, 3, 4)]], nodes=list(range(5)))
print("K5^(1) / Z4 CB:",
      q_k5.wreathed_hs(sg_z4, order=4, double_charge=True))
print("K5^(1) / S5 CB:",
      q_k5.wreathed_hs(q_k5.symmetries, order=4, double_charge=True))
\end{lstlisting}
\begin{lstlisting}[style=mqoutput]
A2^(1)/S3 CB  : 1 + 6*t**4 + 9*t**6 + 23*t**8 | PL: 6*t**4 + 9*t**6 + 2*t**8
K4^(1) / V4 CB: 1 + 2*t**3 + 3*t**4 + 6*t**5 + 12*t**6
K4^(1) / Z4   : ValueError -> Discrete wreathing anomaly
K5^(1) / Z4 CB: 1 + t**2 + 5*t**4 + 19*t**6 + 65*t**8
K5^(1) / S5 CB: 1 + t**4 + t**6 + 7*t**8
\end{lstlisting}

In practice, linear constraints can also restrict magnetic sums. We refer to \href{https://www.amininno.com/mqtools/guides/02_topology_and_symmetries/}{Guides~02}--\href{https://www.amininno.com/mqtools/guides/07_wreathing/}{07} (together with \href{https://www.amininno.com/mqtools/guides/16_exotic_gauge_groups/}{Guides~16} and~\href{https://www.amininno.com/mqtools/guides/18_parallel_hilbert_series/}{18}) and to \texttt{tutorials/02}--\texttt{07} and \texttt{tutorials/16}--\texttt{18} for partial unrefinement and character weights on $\Gamma \subseteq \mathrm{Aut}(Q)$.

\section{Flavor Symmetry Recognition and Highest Weight Generating Functions}\label{sec:symmetry_hwg}

On the Coulomb branch $\mathcal{M}_C(Q)$ of a 3d $\mathcal{N}=4$ unitary quiver (\Cref{sec:hilbert_series}), the $\UV$ Lagrangian makes only the topological torus $\UU(1)^r$ generated by the $r$ gauge nodes manifest. Quiver wreathing folds this torus onto orbit fugacities (\Cref{subsec:wreathing_discrete_gauging}), whereas orthosymplectic quivers without unitary nodes preserve at most a $\ZZ_2$ fugacity $w$ subject to $w^2 = 1$ \cite{Bourget:2020xdz,Lawrie:2025exx,Harding:2025vov}. The symmetry, however, often enhances to a non-abelian algebra $\fg_F$. Its root currents arise from monopole operators of conformal dimension $\Delta = 1$, which combine with the Cartan currents into an adjoint multiplet at strong coupling \cite{Borokhov:2002ib,Borokhov:2002cg,Gaiotto:2008ak,Cremonesi:2013lqa}. Let us see what this requires. Once the refined Hilbert series $\HS(t, \bm{x})$ has been computed from the monopole formula, determining $\fg_F$ requires finding an invertible monomial map from $\bm{x}$ to the fundamental-weight fugacities $\bm{y}$ of $\fg_F$ so that Weyl characters can be subtracted order by order in $t$.

\texttt{MQTools} automates both steps in \texttt{identify\_\allowbreak{}algebra}, avoiding manual changes of variables or exports to external packages \cite{Feger:2019tvk,Fonseca:2020vke}.

\subsection{Identifying Flavor Symmetries}\label{subsec:reps_hwg}

In a 3d $\mathcal{N}=4$ SCFT without free fields, the $\Delta = 1$ moment-map operators appear at exponent $p_1 = 1$ of $\HS(t, \bm{x})$ (or $p_1 = 2$ under the $2\Delta$ grading) and transform in the adjoint representation of $\fg_F$ \cite{Gaiotto:2008ak,Cremonesi:2013lqa}. For a \texttt{SeriesResult} in $k$ fugacities $\bm{x} = (x_1, \dots, x_k)$, \texttt{hs.identify\_\allowbreak{}algebra()} solves
\begin{equation}\label{eq:spin1_matching}
[t^{p_1}]\,\HS(t, \bm{x}) = \chi_{\adj}^{\fg_F}\!\big(\bm{y}(\bm{x})\big) \coma \qquad x_a = \prod_{j=1}^{k} y_j^{M_{aj}} \coma
\end{equation}
where $\chi_{\adj}^{\fg_F}(\bm{y})$ denotes the adjoint character in fundamental-weight fugacities $\bm{y}$ (restricted to $\mathfrak{h}_{\text{manifest}} \subseteq \fg_F$ when $k < \rank(\fg_F)$) and $M \in \GL(k, \mathbb{Q})$ maps the topological lattice onto the root lattice. The \texttt{AlgebraMatch} records $\fg_F$ and $\mathfrak{h}_{\text{manifest}}$ together with the maps $\bm{x}(\bm{y})$ and $\bm{y}(\bm{x})$. The search proceeds through four levels selected by \texttt{depth} ($3$ unless specified otherwise):
\begin{enumerate}
    \item \textit{Depths 1 and 2 (Full-rank matching)}: When $k = \rank(\fg_F)$, Depth 1 tests simple Lie algebras matching $k$ and $d_1 = [t^{p_1}]\,\HS(t, \bm{1})$, whereas Depth 2 scans semisimple and reductive sums $\bigoplus_a \fg_a \oplus \uu(1)^{r_0}$ (bounded in rank by \texttt{nodes=q} when given). Both levels first solve \eqref{eq:spin1_matching} for $M$. We then orthogonalize any $\uu(1)$ fugacities against charged operators at higher order and verify that every coefficient $[t^m]\,\HS(t, \bm{x})$ with $m > p_1$ decomposes into $\fg_F$ characters with non-negative multiplicities.
    \item \textit{Depth 3 (Subalgebra branching for $k < \rank(\fg_F)$)}: An unframed quiver or fugacity folding can leave $k < \rank(\fg_F)$ fugacities spanning the Cartan torus of a subalgebra $\mathfrak{h}_{\text{manifest}} \subset \fg_F$. Here, Depth 3 uses the branching rules of \Cref{sec:lie_algebras}. For each regular or special embedding, \texttt{identify\_\allowbreak{}algebra} solves \eqref{eq:spin1_matching} on the restricted character and verifies that higher-order coefficients again decompose with non-negative multiplicities.
    \item \textit{Depth 4 (Unrefined search)}: When $k = 0$ or the fugacities are specialized below $\rank(\mathfrak{h}_{\text{manifest}})$, Depth 4 checks candidate specializations and reductive algebras of dimension $d_1$ at spin $1$.\footnote{Whenever a reduction of the Cartan rank at Depth 4 prevents checking character multiplicities above spin $1$, \texttt{identify\_\allowbreak{}algebra} issues a warning, and no HWG expansion can be formed because $\bm{y} \mapsto \bm{x}$ is not invertible.}
\end{enumerate}

Two physical effects can obscure the spin-$1$ character. Both arise when \eqref{eq:spin1_matching} is applied to the full Hilbert series before we isolate the interacting sector.

First, on an \texttt{Ugly} quiver (\Cref{subsec:balance_automorphisms}), monopole operators of conformal dimension $\Delta = 1/2$ decouple as $N_{\text{free}}/2$ free hypermultiplets \cite{Gaiotto:2008ak,Cremonesi:2013lqa}, and their symmetric bilinears enter at $t^{p_1}$. These bilinears contaminate the spin-$1$ character. At $p_{1/2} = p_1 / 2$, we therefore factor the free sector out of the series as
\begin{equation}\label{eq:ugly_stripping}
\HS(t, \bm{x}) = \PE\!\left[\chi_{\text{free}}(\bm{x})\, t^{p_{1/2}}\right] \HS_{\text{int}}(t, \bm{x}) \coma
\end{equation}
where $N_{\text{free}} = \chi_{\text{free}}(\bm{1})$ is recorded in \texttt{match["free\_\allowbreak{}hyper\_\allowbreak{}count"]} while $\HS_{\text{int}}(t, \bm{x})$ enters \eqref{eq:spin1_matching}. In the HWG, \texttt{match.to\_hwg()} restores $\PE[N_{\text{free}}\, t^{p_{1/2}}]$.

Second, on orthosymplectic quivers without continuous fugacities, gauging the one-form symmetry $\ZZ_2^{\text{diag}}$ introduces a $\ZZ_2$ fugacity $w$ with $w^2 = 1$ \cite{Bourget:2020xdz,Lawrie:2025exx,Harding:2025vov}. This induces an involution $\theta \in \mathrm{Aut}(\fg_F)$ \cite{Kac_1990,Reeder:2012}. The flavor algebra then splits into $\ZZ_2$-even and $\ZZ_2$-odd subspaces, so that the spin-$1$ coefficient reads
\begin{equation}\label{eq:osp_z2_grading}
[t^{p_1}]\,\HS(t, w) = d_+ + d_-\, w \coma \qquad \fg_F = \fg_+ \oplus \fg_- \coma
\end{equation}
with $d_\pm = \dim(\fg_\pm)$. Passing \texttt{orthosymplectic=True} (or giving an orthosymplectic quiver through \texttt{nodes}) matches the dimension pair $(d_+, d_-)$ against all inner and outer involutions of reductive Lie algebras, storing $\fg_F = \fg_+ \oplus \fg_-$ in \texttt{.algebra} and its fixed subalgebra $\mathfrak{h}_{\text{manifest}} = \fg_+$ in \texttt{.manifest\_\allowbreak{}algebra}.

\begin{figure}[t!]
\captionsetup[subfigure]{justification=centering}
\centering
\begin{subfigure}[b]{0.26\textwidth}
\centering
\begin{tikzpicture}[baseline=0,font=\footnotesize]
    \node[node, label=below:{$1$}] (n0) at (0.0, 0.0) {};
    \node[node, label=below:{$2$}] (n1) at (1.5, 0.0) {};
    \node[sqnode, label=right:{$2$}] (n2) at (1.5, 1.5) {};
    \draw (n0) -- (n1);
    \draw (n1) -- (n2);
\end{tikzpicture}
\vspace{0.85cm}
\caption{\texttt{Ugly} $\UU(1) - \UU(2) - [\UU(2)]$.}
\label{fig:ugly_122}
\end{subfigure}
\hfill
\begin{subfigure}[b]{0.35\textwidth}
\centering
\begin{tikzpicture}[baseline=0,font=\footnotesize,scale=0.58]
    \node[node, label=right:{$1$}] (n0) at (1.808, 3.0) {};
    \node[node, label=right:{$2$}] (n1) at (1.302, 1.917) {};
    \node[node, label=right:{$3$}] (n2) at (0.829, 0.797) {};
    \node[node, label=right:{$4$}] (n3) at (0.423, -0.423) {};
    \node[node, label=above:{$3$}] (n4) at (-0.797, -0.829) {};
    \node[node, label=above:{$2$}] (n5) at (-1.917, -1.302) {};
    \node[node, label=left:{$1$}] (n6) at (-3.0, -1.808) {};
    \node[node, label=right:{$2$}] (n7) at (1.353, -1.353) {};
    \draw (n0) -- (n1);
    \draw (n1) -- (n2);
    \draw (n2) -- (n3);
    \draw (n3) -- (n4);
    \draw (n3) -- (n7);
    \draw (n4) -- (n5);
    \draw (n5) -- (n6);
\end{tikzpicture}
\caption{Unitary $E_7^{(1)}$ quiver.}
\label{fig:unitary_e7}
\end{subfigure}
\hfill
\begin{subfigure}[b]{0.35\textwidth}
\centering
\begin{tikzpicture}[baseline=0,font=\footnotesize,scale=0.56]
    \node[node, label=left:{$6$},fill=red] (n0) at (0.412, -0.088) {};
    \node[node, label=right:{$4$},fill=blue] (n1) at (0.173, 0.722) {};
    \node[node, label=right:{$4$},fill=red] (n2) at (-0.014, 1.491) {};
    \node[node, label=right:{$2$},fill=blue] (n3) at (-0.174, 2.249) {};
    \node[node, label=right:{$2$},fill=red] (n4) at (-0.319, 3.0) {};
    \node[node, label=right:{$4$},fill=blue] (n5) at (-0.137, -0.729) {};
    \node[node, label=right:{$4$},fill=red] (n6) at (-0.622, -1.355) {};
    \node[node, label=right:{$2$},fill=blue] (n7) at (-1.078, -1.981) {};
    \node[node, label=right:{$2$},fill=red] (n8) at (-1.518, -2.607) {};
    \node[node, label=above:{$2$},fill=blue] (n9) at (1.249, -0.267) {};
    \node[node, label=right:{$2$},fill=red] (n10) at (2.028, -0.434) {};
    \draw (n0) -- (n1);
    \draw (n0) -- (n5);
    \draw (n0) -- (n9);
    \draw (n1) -- (n2);
    \draw (n2) -- (n3);
    \draw (n3) -- (n4);
    \draw (n5) -- (n6);
    \draw (n6) -- (n7);
    \draw (n7) -- (n8);
    \draw (n9) -- (n10);
\end{tikzpicture}
\caption{Orthosymplectic $E_7$ star (\texttt{E7\_OS}).}
\label{fig:e7_os_star}
\end{subfigure}
\caption{Quiver diagrams generated with \texttt{.to\_tikz()} for (a) the \texttt{Ugly} quiver $\UU(1) - \UU(2) - [\UU(2)]$, (b) the unitary $E_7^{(1)}$ quiver, and (c) the orthosymplectic star quiver for $\overline{\mathcal{O}}_{\text{min}}(E_7)$, where red and blue nodes denote $\SO(N)$ and $\USp(2n)$ gauge groups.}
\label{fig:sec5_quivers}
\end{figure}

Let us test these two cases on unitary chains first. On the chain $\UU(1) - \UU(2) - \UU(3) - [\UU(6)]$, the balanced subchain $\UU(1) - \UU(2)$ couples to an overbalanced $\UU(3)$ node with excess $e_2 = 2$, leaving an abelian factor beside the $\su(3)$ symmetry. \texttt{identify\_\allowbreak{}algebra(nodes=q\_red)} finds $\mathfrak{a}_2 \oplus \uu(1)$ at Depth 2 and orthogonalizes the $\uu(1)$ fugacity $q$ against the charged states $m_1/q + m_2 q$ at $t^2$. On the chain $\UU(1) - \UU(2) - [\UU(2)]$ (\Cref{fig:ugly_122}), the underbalanced node $e_1 = -1$ instead produces $N_{\text{free}} = 4$ free half-hypermultiplets (two hypermultiplets). Matching the spin-$1$ term of dimension $13 = 10 + 3$ on its own therefore fails (\texttt{mq.identify\_\allowbreak{}algebra(hs\_ug[1])} gives \texttt{None}). By contrast, \texttt{hs\_ug.identify\_\allowbreak{}algebra()} strips out the free hypermultiplets through \eqref{eq:ugly_stripping} and matches \eqref{eq:spin1_matching} on $\HS_{\text{int}}$ to isolate the $\su(2)$ symmetry of the $\CC^2/\ZZ_2$ Coulomb branch before restoring the free contribution $4 t^{1/2}$ in $\PL[\mathrm{HWG}]$:
\begin{lstlisting}[style=mqpython]
q_red = mq.Quiver("1-2-3([6])")
m_red = q_red.coulomb_hs(order=2, refined=True).identify_algebra(nodes=q_red)
hwg_red = m_red.to_hwg(hw_fugacities=["m1", "m2", "q"])
print(f"1-2-3([6]): {m_red.algebra} (depth={m_red.depth}) | {m_red.forward_map}")
print("1-2-3([6]) PL[HWG]       :", hwg_red.pl())

q_ug = mq.Quiver("1-2-[2]")
hs_ug = q_ug.coulomb_hs(order=2, refined=True, warn=False)
m_ug = hs_ug.identify_algebra()
print("1-2-[2] status & raw t^1 :", q_ug.status, "|",
      mq.identify_algebra(hs_ug[1]))
print("Stripped free half-hypers:", m_ug["free_hyper_count"],
      "| IR algebra:", m_ug.algebra, "| map:", m_ug.forward_map)
print("1-2-[2] PL[HWG]          :", m_ug.to_hwg().pl())
\end{lstlisting}
\begin{lstlisting}[style=mqoutput]
1-2-3([6]): A2 + U1 (depth=2) | {z0: 1/(y1*y2), z1: y2**2/y1, z2: y1*y3/y2}
1-2-3([6]) PL[HWG]       : (m1*m2 + 1)*t + (m1*m2 + m1/q + m2*q + 1)*t**2
1-2-[2] status & raw t^1 : Ugly | None
Stripped free half-hypers: 4 | IR algebra: A1 | map: {z0: y1**2}
1-2-[2] PL[HWG]          : 4*t**(1/2) + m1_1**2*t
\end{lstlisting}

We next test Depth-3 identification on the unitary $E_7^{(1)}$ quiver (\Cref{fig:unitary_e7}), whose Coulomb branch is $\overline{\mathcal{O}}_{\text{min}}(E_7)$ \cite{Intriligator:1996ex,Cremonesi:2014xha}. At full refinement ($k = 7$), \texttt{identify\_\allowbreak{}algebra()} recovers $\fg_F = \mathfrak{e}_7$ at Depth 1. We can then project \texttt{m\_e7.rewrite()} onto lower-rank tori with \texttt{projection\_\allowbreak{}matrix("E7", sub)} for the special subalgebras $\mathfrak{a}_1 \oplus \mathfrak{f}_4$ and $\mathfrak{c}_3 \oplus \fg_2$ (both maximal, of rank $k = 5$), together with $\mathfrak{a}_2$ ($k = 2$) \cite{Dynkin:1957um}. Each slice sets \texttt{.manifest\_\allowbreak{}algebra}. Even when the rank drops to $k = 2$ on the $\mathfrak{a}_2$ slice, \texttt{identify\_\allowbreak{}algebra(depth=3)} reconstructs $\fg_F = \mathfrak{e}_7$ from the restricted character and higher-order multiplicities. Let us now wreathe $E_7^{(1)}$ by $\ZZ_2$. The two symmetric legs of the diagram collapse onto $k = 4$ orbit fugacities spanning $\mathfrak{h}_{\text{manifest}} = \mathfrak{c}_4$, from which Depth 3 identifies the unbroken symmetry $\mathfrak{e}_6 \oplus \uu(1)$ \cite{Bourget:2020bxh,Hanany:2023uzn} (see \cite[Section~3.9.2]{Arias-Tamargo:2026rrf}):
\begin{lstlisting}[style=mqpython]
q_e7 = mq.affine_dynkin_quiver("E7")
m_e7 = q_e7.coulomb_hs(order=1, refined=True).identify_algebra()
hs_rw = m_e7.rewrite()
print(f"E7^(1) full        (k=7): {m_e7.algebra} "
      f"(manifest={m_e7.manifest_algebra:7s}, depth={m_e7.depth})")
for sub in ("A1 + F4", "C3 + G2", "A2"):
    P = mq.projection_matrix("E7", sub)
    u = mq.symbols([f"u{i+1}" for i in range(P.shape[0])])
    sub_map = dict(zip(m_e7.target_fugacities, mq.star_product(P.T, u)))
    ms = hs_rw.subs(sub_map).identify_algebra(depth=3)
    print(f"E7^(1) -> {sub:7s}  (k={len(u)}): {ms.algebra} "
          f"(manifest={ms.manifest_algebra:7s}, depth={ms.depth})")
hs_z2 = q_e7.wreathed_hs("Z2", order=1, refined=True)
m_z2 = hs_z2.identify_algebra(depth=3)
print(f"E7^(1) / Z2        (k={len(hs_z2.fugacities)}): {m_z2.algebra} "
      f"(manifest={m_z2.manifest_algebra:7s}, depth={m_z2.depth})")
\end{lstlisting}
\begin{lstlisting}[style=mqoutput]
E7^(1) full        (k=7): E7 (manifest=E7     , depth=1)
E7^(1) -> A1 + F4  (k=5): E7 (manifest=A1 + F4, depth=3)
E7^(1) -> C3 + G2  (k=5): E7 (manifest=C3 + G2, depth=3)
E7^(1) -> A2       (k=2): E7 (manifest=A2     , depth=3)
E7^(1) / Z2        (k=4): E6 + U1 (manifest=C4     , depth=3)
\end{lstlisting}

The same symmetries arise without continuous fugacities on the orthosymplectic star quiver of \Cref{fig:e7_os_star}.

Its central $\SO(6)/\ZZ_2^{\text{diag}}$ node couples to two $T_{[1^6]}[\SO(6)]$ legs and one $T_{[3,1^3]}[\SO(6)]$ leg, realizing the 3d mirror of the Class~$\mathcal{S}$ $D_3$ fixture for $\overline{\mathcal{O}}_{\text{min}}(E_7)$ \cite{Benini:2010uu,Chacaltana:2011ze,Cremonesi:2014vla,Bourget:2020xdz}. By \eqref{eq:osp_z2_grading}, the spin-$1$ coefficient $69 + 64 w$ of the unwreathed quiver (\texttt{"1"}) identifies $\mathfrak{e}_7$ from its $\ZZ_2$-even subalgebra $\fg_+ = \mathfrak{a}_1 \oplus \mathfrak{d}_6$. Wreathing the two identical legs by \texttt{"Z2"} \cite{Bourget:2020bxh,Lawrie:2025exx} instead shifts the spin-$1$ coefficient to $39 + 40 w$ \cite[Section~3.9.3]{Arias-Tamargo:2026rrf} and identifies $\mathfrak{e}_6 \oplus \uu(1)$ through $\fg_+ = \mathfrak{a}_1 \oplus \mathfrak{a}_5 \oplus \uu(1)$, matching $E_7^{(1)}/\ZZ_2$ even though $\mathfrak{h}_{\text{manifest}}$ differs:
\begin{lstlisting}[style=mqpython]
legs = [["USp(4)", "SO(4)", "USp(2)", "SO(2)"]] * 2 + [["USp(2)", "SO(2)"]]
q_os = mq.Quiver.star("SO(6)", legs)
for grp in ("1", "Z2"):
    hs_os = q_os.wreathed_hs(grp, order=2, refined=True, double_charge=True)
    m_os = hs_os.identify_algebra(orthosymplectic=True)
    print(f"E7_OS / {grp:2s}: [t^2]={str(hs_os[2]):9s} -> {m_os.algebra:7s} "
          f"(Z2-even: {m_os.manifest_algebra})")
\end{lstlisting}
\begin{lstlisting}[style=mqoutput]
E7_OS / 1 : [t^2]=64*w + 69 -> E7      (Z2-even: A1 + D6)
E7_OS / Z2: [t^2]=40*w + 39 -> E6 + U1 (Z2-even: A1 + A5 + U1)
\end{lstlisting}

\subsection{Weyl Character Expansions and Highest Weight Generating Functions}\label{subsec:hwg}

Once \texttt{identify\_\allowbreak{}algebra} determines an invertible map $\bm{x} \mapsto \bm{y}$, \texttt{match.rewrite()} substitutes $\bm{x}(\bm{y})$ into the series and \texttt{hs.decompose(match)} expands each $t^n$ coefficient into Weyl characters $\chi_{\bm{\lambda}}^{\fg_F}(\bm{y})$ of highest weights $\bm{\lambda} = (\lambda_1, \dots, \lambda_r)$ (or into characters of $\mathfrak{h}_{\text{manifest}}$ when $k < \rank(\fg_F)$). We introduce Dynkin-label fugacities $\bm{m} = (m_1, \dots, m_r)$ \cite{Hanany:2014dia} so that \texttt{hs.to\_hwg(match)} collects the multiplicities $c_{n,\bm{\lambda}}$ into a highest weight generating function (HWG), related to the character expansion by
\begin{align}
\HS(t, \bm{y}) &= \sum_{n \ge 0} \left( \sum_{\bm{\lambda}} c_{n,\bm{\lambda}}\, \chi_{\bm{\lambda}}^{\fg_F}(\bm{y}) \right) t^n \coma \label{eq:char_expansion} \\
\mathrm{HWG}(t, \bm{m}) &= \sum_{n \ge 0} \left( \sum_{\bm{\lambda}} c_{n,\bm{\lambda}} \prod_{i=1}^{r} m_i^{\lambda_i} \right) t^n \fstop \label{eq:hwg_def}
\end{align}
Here, $r = \rank(\fg_F)$ is the rank. \texttt{hwg.to\_hs(...)} recovers \eqref{eq:char_expansion} from \eqref{eq:hwg_def} by replacing each monomial $\prod_i m_i^{\lambda_i}$ with $\chi_{\bm{\lambda}}^{\fg_F}(\bm{y})$ order by order in $t$.

Let us start with the Coulomb branch of $T[\SU(3)]$ (\Cref{fig:tsu3}). Extending the $t^2$ calculation of \Cref{sec:intro} up to order $t^6$, \texttt{hs.identify\_\allowbreak{}algebra()} finds $\fg_F = \mathfrak{a}_2$ at Depth 1 together with the rational map $(z_0, z_1) \leftrightarrow (y_1, y_2)$. While \texttt{hs.truncate(2).\allowbreak{}decompose(m)} displays the $\su(3)$ character expansion up to $t^2$, \texttt{hwg.pl()} extracts $m_1 m_2 t + m_1 m_2 t^2 + (m_1^3 + m_2^3) t^3 - m_1^3 m_2^3 t^6$ for the nilpotent orbit closure $\overline{\mathcal{O}}_{[3]}(\sl_3)$ \cite{Hanany:2014dia,Hanany:2016gbz} and \texttt{hwg.to\_hs(...)} recovers \texttt{hs\_rw}:
\begin{lstlisting}[style=mqpython]
q = mq.t_su(3)
hs = q.coulomb_hs(order=6, refined=True)
m = hs.identify_algebra()
hs_rw = m.rewrite()
hwg = hs.to_hwg(m, hw_fugacities=["m1", "m2"])
print("Algebra & map   :", m.algebra, "|", m.forward_map)
print("Inverse map     :", m.inverse_map)
print("Characters (t^2):", hs.truncate(2).decompose(m))
print("PL[HWG]         :", hwg.pl())
print("Round-trip match:",
      hwg.to_hs("A2", ["m1", "m2"], m.target_fugacities, order=6) == hs_rw)
\end{lstlisting}
\begin{lstlisting}[style=mqoutput]
Algebra & map   : A2 | {z0: 1/(y1*y2), z1: y2**2/y1}
Inverse map     : {y1: 1/(z0**(2/3)*z1**(1/3)), y2: z1**(1/3)/z0**(1/3)}
Characters (t^2): 1 + chi(A2,[1,1])*t + (chi(A2,[1,1]) + chi(A2,[2,2]))*t**2
PL[HWG]         : m1*m2*t + m1*m2*t**2 + (m1**3 + m2**3)*t**3 - m1**3*m2**3*t**6
Round-trip match: True
\end{lstlisting}

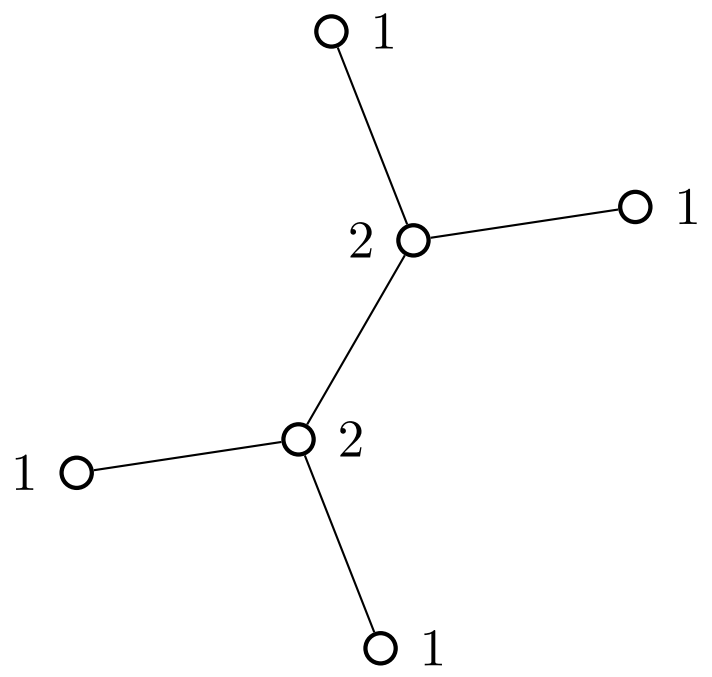
\begin{figure}[t!]
\centering
\begin{tikzpicture}[baseline=0,font=\footnotesize,scale=0.68]
    \node[node, label=right:{$1$}] (n0) at (2.717, 1.293) {};
    \node[node, label=right:{$1$}] (n1) at (-0.239, 3.0) {};
    \node[node, label=left:{$2$}] (n2) at (0.559, 0.968) {};
    \node[node, label=right:{$2$}] (n3) at (-0.559, -0.968) {};
    \node[node, label=left:{$1$}] (n4) at (-2.717, -1.293) {};
    \node[node, label=right:{$1$}] (n5) at (0.239, -3.0) {};
    \draw (n0) -- (n2);
    \draw (n1) -- (n2);
    \draw (n2) -- (n3);
    \draw (n3) -- (n4);
    \draw (n3) -- (n5);
\end{tikzpicture}
\caption{The quiver $D_5^{(1)}$ for $\overline{\mathcal{O}}_{\text{min}}(D_5)$ with $\mathrm{Aut}(D_5^{(1)}) \cong D_4$, generated with \texttt{mq.affine\_\allowbreak{}dynkin\_\allowbreak{}quiver("D5").\allowbreak{}to\_tikz()}.}
\label{fig:affine_d5}
\end{figure}

We can also combine Depth-3 identification with quiver wreathing \eqref{eq:wreathing_formula} to check the Chevalley lift \eqref{eq:carter_lift_reynolds} of \Cref{subsec:kac_groups} \cite{Carter:2005,Reeder:2012,Bourget:2020bxh,Hanany:2023uzn,Arias-Tamargo:2026rrf}.

On $\fg^{(1)}$, whose Coulomb branch before wreathing is $\overline{\mathcal{O}}_{\text{min}}(\fg)$ \cite{Intriligator:1996ex,Cremonesi:2014xha}, wreathing by $\Gamma \subseteq \mathrm{Aut}(\fg^{(1)})$ folds the gauge nodes into $k \le \rank(\fg^{\widehat{\rho}(\Gamma)})$ orbits and projects the symmetry onto $\fg^{\widehat{\rho}(\Gamma)}$. Let us check $E_6^{(1)}$ (\Cref{fig:sec4_e6}) with $\mathrm{Aut}(E_6^{(1)}) \cong S_3$. The four conjugacy classes of subgroups $\Gamma \in \{1, \ZZ_2, \ZZ_3, S_3\}$ leave $k = 6, 4, 2, 2$ fugacities spanning $\mathfrak{h}_{\text{manifest}} = \mathfrak{e}_6, \mathfrak{f}_4, \mathfrak{a}_2, \mathfrak{a}_2$, from which \texttt{identify\_\allowbreak{}algebra(depth=3)} recovers $\mathfrak{e}_6$ and $\mathfrak{f}_4$ for $\Gamma \in \{1, \ZZ_2\}$ together with $\mathfrak{d}_4 \oplus \uu(1)^2$ and $\mathfrak{d}_4$ for $\Gamma \in \{\ZZ_3, S_3\}$, agreeing with \texttt{canonical\_\allowbreak{}automorphism\_\allowbreak{}lift("E6").\allowbreak{}fixed\_\allowbreak{}point\_\allowbreak{}subalgebra}:
\begin{lstlisting}[style=mqpython]
q_e6 = mq.affine_dynkin_quiver("E6")
sgs_e6 = q_e6.get_subgroups()
lift_e6 = mq.canonical_automorphism_lift("E6")
for grp in ("1", "Z2", "Z3", "S3"):
    hs_u = q_e6.wreathed_hs(grp, order=3)
    hs_r = q_e6.wreathed_hs(grp, order=1, refined=True)
    m_w = hs_r.identify_algebra(depth=3)
    g_fix = lift_e6.fixed_point_subalgebra(sgs_e6[grp], quiver=q_e6)
    print(f"E6/{grp:2s}: {m_w.algebra:12s} ({m_w.manifest_algebra:2s}, "
          f"ok={g_fix == m_w.algebra}) | {hs_u}")
\end{lstlisting}
\begin{lstlisting}[style=mqoutput]
E6/1 : E6           (E6, ok=True) | 1 + 78*t + 2430*t**2 + 43758*t**3
E6/Z2: F4           (F4, ok=True) | 1 + 52*t + 1377*t**2 + 23205*t**3
E6/Z3: D4 + U1 + U1 (A2, ok=True) | 1 + 30*t + 828*t**2 + 14652*t**3
E6/S3: D4           (A2, ok=True) | 1 + 28*t + 576*t**2 + 8652*t**3
\end{lstlisting}

Let us next consider $D_5^{(1)}$ (\Cref{fig:affine_d5}), whose automorphism group is the dihedral group $D_4$ of order $8$.

In \Cref{fig:affine_d5}, two central $\UU(2)$ nodes ($2, 3$) attach to four $\UU(1)$ nodes ($0, 1$ and $4, 5$), and \texttt{lift\_d5.\allowbreak{}conjugacy\_\allowbreak{}classes\_\allowbreak{}of\_\allowbreak{}subgroups()} partitions the subgroups of $D_4$ into $8$ conjugacy classes. Beyond the trivial group ($\mathfrak{d}_5$), three classes fix nodes $2$ and $3$ while permuting the $\UU(1)$ ends. The swap $(0\,1)$ gives $\mathfrak{b}_4$ at full rank $k = 4$, whereas $(0\,1)(4\,5)$ gives $\mathfrak{d}_4 \oplus \uu(1)$ on $\mathfrak{h}_{\text{manifest}} = \mathfrak{a}_1 \oplus \mathfrak{c}_2$ ($k = 3$) and the Klein four-group $\langle(0\,1), (4\,5)\rangle$ removes the $\uu(1)$ factor to leave $\mathfrak{d}_4$. The remaining four classes swap the two ends of $D_5^{(1)}$ and bisect the edge $\UU(2)_2 - \UU(2)_3$ through \eqref{eq:weff_trace_parity}. Each such reflection lowers the manifest rank further. In particular, $(0\,4)(1\,5)(2\,3)$ folds $\so(10)$ to $\mathfrak{b}_2 \oplus \mathfrak{b}_2$ ($\mathfrak{h}_{\text{manifest}} = \mathfrak{b}_2$, $k = 2$), while the Klein subgroup $\langle(0\,1)(4\,5),$ $(0\,4)(1\,5)(2\,3)\rangle$ gives $\mathfrak{a}_1^{\oplus 4}$ ($k = 1$). The cyclic group $\ZZ_4 = \langle(0\,4\,1\,5)(2\,3)\rangle$ and $D_4$ give $\mathfrak{a}_1^{\oplus 4} \oplus \uu(1)$ and $\mathfrak{a}_1^{\oplus 4}$ at $k = 1$, reproducing \cite[Section~3.7]{Arias-Tamargo:2026rrf} and matching \texttt{canonical\_\allowbreak{}automorphism\_\allowbreak{}lift("D5")} on all $8$ classes:
\begin{lstlisting}[style=mqpython]
q_d5 = mq.affine_dynkin_quiver("D5")
lift_d5 = mq.canonical_automorphism_lift("D5")
for sg in lift_d5.conjugacy_classes_of_subgroups():
    hs_u = q_d5.wreathed_hs(sg, order=3)
    hs_r = q_d5.wreathed_hs(sg, order=1, refined=True)
    m_w = hs_r.identify_algebra(depth=3)
    ok = lift_d5.fixed_point_subalgebra(sg, quiver=q_d5) == m_w.algebra
    alg_s = m_w.algebra.replace("A1 + A1 + A1 + A1", "4*A1")
    print(f"D5/{sg.name:7s}: {alg_s:9s} ({m_w.manifest_algebra:7s}, "
          f"ok={ok}) | {hs_u}")
\end{lstlisting}
\begin{lstlisting}[style=mqoutput]
D5/1      : D5        (D5     , ok=True) | 1 + 45*t + 770*t**2 + 7644*t**3
D5/Z2     : B4        (B4     , ok=True) | 1 + 36*t + 539*t**2 + 4914*t**3
D5/Z2     : D4 + U1   (A1 + C2, ok=True) | 1 + 29*t + 434*t**2 + 4060*t**3
D5/Z2     : B2 + B2   (B2     , ok=True) | 1 + 20*t + 395*t**2 + 3794*t**3
D5/Z2 x Z2: D4        (A1 + C2, ok=True) | 1 + 28*t + 371*t**2 + 3122*t**3
D5/Z2 x Z2: 4*A1      (A1     , ok=True) | 1 + 12*t + 227*t**2 + 2002*t**3
D5/Z4     : 4*A1 + U1 (A1     , ok=True) | 1 + 13*t + 220*t**2 + 2024*t**3
D5/D4     : 4*A1      (A1     , ok=True) | 1 + 12*t + 192*t**2 + 1544*t**3
\end{lstlisting}

\begin{figure}[t!]
\captionsetup[subfigure]{justification=centering}
\centering
\begin{subfigure}[b]{0.47\textwidth}
\centering
\begin{tikzpicture}[baseline=0,font=\footnotesize,scale=0.55]
    \node[node, label=left:{$1$}] (n0) at (-2.971, -0.418) {};
    \node[node, label=below:{$1$}] (n1) at (-1.525, -2.583) {};
    \node[node, label=below:{$1$}] (n2) at (1.069, -2.803) {};
    \node[node, label=right:{$1$}] (n3) at (2.858, -0.912) {};
    \node[node, label=right:{$1$}] (n4) at (2.495, 1.666) {};
    \node[node, label=above:{$1$}] (n5) at (0.253, 2.989) {};
    \node[node, label=left:{$1$}] (n6) at (-2.179, 2.062) {};
    \draw (n0) -- (n1);
    \draw (n0) -- (n6);
    \draw (n1) -- (n2);
    \draw (n2) -- (n3);
    \draw (n3) -- (n4);
    \draw (n4) -- (n5);
    \draw (n5) -- (n6);
\end{tikzpicture}
\caption{$A_6^{(1)}$ necklace.}
\label{fig:affine_a6}
\end{subfigure}
\hfill
\begin{subfigure}[b]{0.47\textwidth}
\centering
\begin{tikzpicture}[baseline=0,font=\footnotesize,scale=0.55]
    \node[node, label=below:{$1$}] (n0) at (0.545, -2.989) {};
    \node[node, label=right:{$1$}] (n1) at (2.498, -1.728) {};
    \node[node, label=right:{$1$}] (n2) at (2.989, 0.545) {};
    \node[node, label=right:{$1$}] (n3) at (1.728, 2.498) {};
    \node[node, label=above:{$1$}] (n4) at (-0.545, 2.989) {};
    \node[node, label=left:{$1$}] (n5) at (-2.498, 1.728) {};
    \node[node, label=left:{$1$}] (n6) at (-2.989, -0.545) {};
    \node[node, label=below:{$1$}] (n7) at (-1.728, -2.498) {};
    \draw (n0) -- (n1);
    \draw (n0) -- (n7);
    \draw (n1) -- (n2);
    \draw (n2) -- (n3);
    \draw (n3) -- (n4);
    \draw (n4) -- (n5);
    \draw (n5) -- (n6);
    \draw (n6) -- (n7);
\end{tikzpicture}
\caption{$A_7^{(1)}$ necklace.}
\label{fig:affine_a7}
\end{subfigure}
\caption{Necklace quivers generated with \texttt{.to\_tikz()} for (a) $A_6^{(1)}$ ($7$ $\UU(1)$ nodes $0$--$6$) with $\mathrm{Aut}(A_6^{(1)}) \cong D_7$ and (b) $A_7^{(1)}$ ($8$ $\UU(1)$ nodes $0$--$7$) with $\mathrm{Aut}(A_7^{(1)}) \cong D_8$.}
\label{fig:affine_a6_a7}
\end{figure}
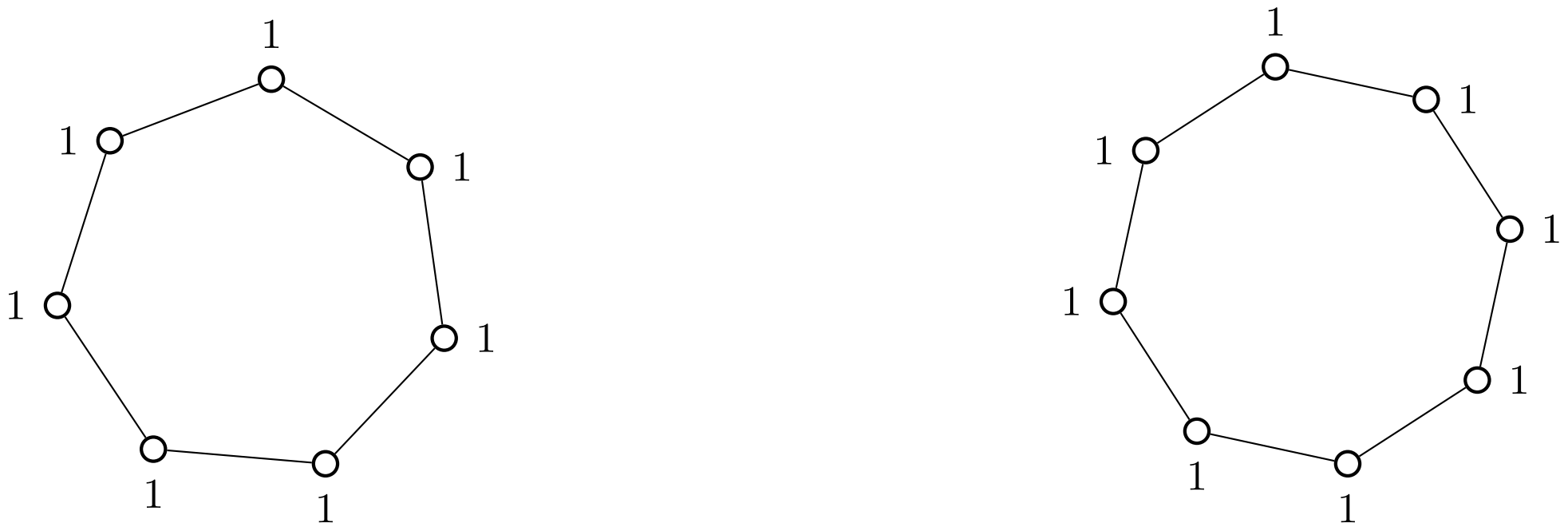

\begin{table}[t!]
\centering
\renewcommand{\arraystretch}{1.14}
\scriptsize
\setlength{\tabcolsep}{3.5pt}
\begin{adjustbox}{max width=\textwidth}
\begin{tabular}{@{}llccclll@{}}
\toprule
\textbf{Quiver} & \textbf{$\Gamma$ \& Action} & $|\Gamma|$ & $k$ & $\fg^{\widehat{\rho}(\Gamma)}$ & $\mathfrak{h}_{\text{manifest}}$ & \textbf{Unrefined $\HS_C(t)$ ($\le t^3$)} & \textbf{$\PL[\HS_C(t)]$ ($\le t^3$)} \\
\midrule
$A_6^{(1)}$ & $1$ & $1$ & $6$ & $\mathfrak{a}_6$ & $\mathfrak{a}_6$ & $1 + 48t + 735t^2 + 6272t^3$ & $48t - 441t^2 + 7840t^3$ \\
$A_6^{(1)}$ & $\ZZ_2 = \langle(0\,1)(2\,6)(3\,5)\rangle$ & $2$ & $3$ & $\mathfrak{b}_3$ & $\mathfrak{b}_3$ & $1 + 21t + 378t^2 + 3108t^3$ & $21t + 147t^2 - 1750t^3$ \\
$A_6^{(1)}$ & $\ZZ_7 = \langle(0\,1\,2\,3\,4\,5\,6)\rangle$ & $7$ & $0$ & $\uu(1)^6$ & $-$ & $1 + 6t + 105t^2 + 896t^3$ & $6t + 84t^2 + 336t^3$ \\
$A_6^{(1)}$ & $D_7 = \mathrm{Aut}(A_6^{(1)})$ & $14$ & $0$ & $0$ & $-$ & $1 + 63t^2 + 420t^3$ & $63t^2 + 420t^3$ \\
\midrule
$A_7^{(1)}$ & $1$ & $1$ & $7$ & $\mathfrak{a}_7$ & $\mathfrak{a}_7$ & $1 + 63t + 1232t^2 + 13104t^3$ & $63t - 784t^2 + 18816t^3$ \\
$A_7^{(1)}$ & $\ZZ_2^{\text{edge}} = \langle(0\,1)(2\,7)(3\,6)(4\,5)\rangle$ & $2$ & $3$ & $\mathfrak{d}_4$ & $\mathfrak{a}_1 \oplus \mathfrak{c}_2$ & $1 + 28t + 630t^2 + 6510t^3$ & $28t + 224t^2 - 3822t^3$ \\
$A_7^{(1)}$ & $\ZZ_2^{\text{node}} = \langle(0\,2)(3\,7)(4\,6)\rangle$ & $2$ & $4$ & $\mathfrak{c}_4$ & $\mathfrak{c}_4$ & $1 + 36t + 638t^2 + 6630t^3$ & $36t - 28t^2 - 798t^3$ \\
$A_7^{(1)}$ & $\ZZ_2^{\text{rot}} = \langle(0\,4)(1\,5)(2\,6)(3\,7)\rangle$ & $2$ & $3$ & $\mathfrak{a}_3 \oplus \mathfrak{a}_3 \oplus \uu(1)$ & $\mathfrak{a}_3$ & $1 + 31t + 624t^2 + 6544t^3$ & $31t + 128t^2 - 2880t^3$ \\
$A_7^{(1)}$ & $(\ZZ_2 \times \ZZ_2)^{\text{edge}} = \langle \ZZ_2^{\text{edge}}, \ZZ_2^{\text{rot}} \rangle$ & $4$ & $1$ & $\mathfrak{a}_1^{\oplus 4}$ & $\mathfrak{a}_1$ & $1 + 12t + 326t^2 + 3230t^3$ & $12t + 248t^2 - 110t^3$ \\
$A_7^{(1)}$ & $(\ZZ_2 \times \ZZ_2)^{\text{node}} = \langle \ZZ_2^{\text{node}}, \ZZ_2^{\text{rot}} \rangle$ & $4$ & $2$ & $\mathfrak{b}_2 \oplus \mathfrak{b}_2$ & $\mathfrak{b}_2$ & $1 + 20t + 334t^2 + 3350t^3$ & $20t + 124t^2 - 670t^3$ \\
$A_7^{(1)}$ & $\ZZ_4 = \langle(0\,2\,4\,6)(1\,3\,5\,7)\rangle$ & $4$ & $1$ & $\mathfrak{a}_1^{\oplus 4} \oplus \uu(1)^3$ & $\mathfrak{a}_1$ & $1 + 15t + 312t^2 + 3272t^3$ & $15t + 192t^2 - 288t^3$ \\
$A_7^{(1)}$ & $\ZZ_8 = \langle(0\,1\,2\,3\,4\,5\,6\,7)\rangle$ & $8$ & $0$ & $\uu(1)^7$ & $-$ & $1 + 7t + 156t^2 + 1636t^3$ & $7t + 128t^2 + 656t^3$ \\
$A_7^{(1)}$ & $D_4^{\text{edge}} = \langle \ZZ_4, \ZZ_2^{\text{edge}} \rangle$ & $8$ & $0$ & $\uu(1)^4$ & $-$ & $1 + 4t + 170t^2 + 1594t^3$ & $4t + 160t^2 + 934t^3$ \\
$A_7^{(1)}$ & $D_4^{\text{node}} = \langle \ZZ_4, \ZZ_2^{\text{node}} \rangle$ & $8$ & $1$ & $\mathfrak{a}_1^{\oplus 4}$ & $\mathfrak{a}_1$ & $1 + 12t + 178t^2 + 1714t^3$ & $12t + 100t^2 + 150t^3$ \\
$A_7^{(1)}$ & $D_8 = \mathrm{Aut}(A_7^{(1)})$ & $16$ & $0$ & $\uu(1)^4$ & $-$ & $1 + 4t + 96t^2 + 836t^3$ & $4t + 86t^2 + 472t^3$ \\
\bottomrule
\end{tabular}
\end{adjustbox}
\caption{Coulomb-branch data under wreathing for all $4$ conjugacy classes of subgroups in $A_6^{(1)}$ and all $11$ conjugacy classes of subgroups in $A_7^{(1)}$ (\Cref{fig:affine_a6_a7}), listing the number $k$ of orbit fugacities, the fixed-point subalgebra $\fg^{\widehat{\rho}(\Gamma)}$, the manifest subalgebra $\mathfrak{h}_{\text{manifest}}$, and the unrefined series $\HS_C(t)$ and $\PL[\HS_C(t)]$ truncated at $t^3$.}
\label{tab:affine_a6_a7_wreathing}
\end{table}

On necklaces $A_n^{(1)}$ of $n + 1$ $\UU(1)$ nodes, every subgroup $\Gamma \subseteq D_{n+1}$ satisfies $[\delta s_0] = 0$, as summarized for $A_6^{(1)}$ and $A_7^{(1)}$ in \Cref{fig:affine_a6_a7,tab:affine_a6_a7_wreathing}.

For $A_6^{(1)}$ ($7$ vertices), all reflections in $D_7$ belong to the single class of $(0\,1)(2\,6)(3\,5)$, which fixes vertex $4$ and cuts edge $(0, 1)$ to fold $\mathfrak{a}_6 \to \mathfrak{b}_3$ ($k = 3$). The involutions of $D_8$ on $A_7^{(1)}$ form three classes. The edge reflection $\ZZ_2^{\text{edge}}$ cuts $(0, 1)$ and $(4, 5)$ to give $\mathfrak{d}_4$ on $\mathfrak{h}_{\text{manifest}} = \mathfrak{a}_1 \oplus \mathfrak{c}_2$ ($k = 3$) and the vertex reflection $\ZZ_2^{\text{node}}$ fixes vertices $1$ and $5$ to give $\mathfrak{c}_4$ ($k = 4$) \cite[Appendix~A]{Arias-Tamargo:2026rrf}, whereas the half-turn $\ZZ_2^{\text{rot}}$ gives the Levi folding $\mathfrak{a}_3 \oplus \mathfrak{a}_3 \oplus \uu(1)$ on $\mathfrak{h}_{\text{manifest}} = \mathfrak{a}_3$ ($k = 3$).

\texttt{identify\_\allowbreak{}algebra(depth=3)} recovers every non-abelian $\fg^{\widehat{\rho}(\Gamma)}$ with $k \ge 1$ in \Cref{tab:affine_a6_a7_wreathing}, except on the cyclic quotient $A_7^{(1)} / \ZZ_4$. Here, only one orbit fugacity ($k = 1$) remains. The spin-$1$ coefficient $[t^1]\,\HS_C(t, z_1) = 4 z_1 + 7 + 4 z_1^{-1}$ has dimension $15$ and matches the $\mathfrak{a}_1$ character $4\,\mathbf{3} \oplus 3\,\mathbf{1}$ of both $\mathfrak{a}_1^{\oplus 4} \oplus \uu(1)^3$ and the diagonal specialization of $\mathbf{15}_{\mathfrak{a}_3}$ to $\mathfrak{a}_1$. Since Depth 3 favors simple candidates of minimal rank at $k = 1$, spin $1$ alone returns \texttt{"A3"}. We resolve this ambiguity at order $t^2$. Whereas $\overline{\mathcal{O}}_{\text{min}}(\mathfrak{a}_3)$ satisfies the Joseph-ideal relations $\PL = 15t - 36t^2 + 160t^3 + \mathcal{O}(t^4)$ \cite{Joseph:1976,Benvenuti:2010pq}, the quotient $A_7^{(1)} / \ZZ_4$ has $\PL[\HS_C(t)] = 15t + 192t^2 - 288t^3 + \mathcal{O}(t^4)$, and \texttt{canonical\_\allowbreak{}automorphism\_\allowbreak{}lift("A7")} confirms $\fg^{\widehat{\rho}(\ZZ_4)} = \mathfrak{a}_1^{\oplus 4} \oplus \uu(1)^3$. On the five $k = 0$ quotients in \Cref{tab:affine_a6_a7_wreathing}, no orbit fugacity survives the dihedral projection, so the spin-$1$ coefficient $[t^1]\,\HS_C(t)$ counts the remaining $\uu(1)^r$ currents:
\begin{lstlisting}[style=mqpython]
for alg in ("A6", "A7"):
    q = mq.affine_dynkin_quiver(alg)
    lift = mq.canonical_automorphism_lift(alg)
    print(f"=== {alg}^(1) [Aut={q.symmetries.name}, "
          f"order={q.symmetries.order}] ===")
    for sg in lift.conjugacy_classes_of_subgroups():
        hs_u = q.wreathed_hs(sg, order=3)
        hs_r = q.wreathed_hs(sg, order=1, refined=True)
        m_r = hs_r.identify_algebra(depth=3, warn=False)
        g_fix = lift.fixed_point_subalgebra(sg, quiver=q)
        id_raw = m_r.algebra if m_r is not None else "-"
        id_s = id_raw.replace("A1 + A1 + A1 + A1", "4*A1")
        print(f"{sg.name:7s} (k={len(hs_r.fugacities)}): id={id_s:12s} "
              f"ok={str(id_raw == g_fix):5s} | {hs_u}")
\end{lstlisting}
\begin{lstlisting}[style=mqoutput]
=== A6^(1) [Aut=D7, order=14] ===
1       (k=6): id=A6           ok=True  | 1 + 48*t + 735*t**2 + 6272*t**3
Z2      (k=3): id=B3           ok=True  | 1 + 21*t + 378*t**2 + 3108*t**3
Z7      (k=0): id=-            ok=False | 1 + 6*t + 105*t**2 + 896*t**3
D7      (k=0): id=-            ok=False | 1 + 63*t**2 + 420*t**3
=== A7^(1) [Aut=D8, order=16] ===
1       (k=7): id=A7           ok=True  | 1 + 63*t + 1232*t**2 + 13104*t**3
Z2      (k=3): id=D4           ok=True  | 1 + 28*t + 630*t**2 + 6510*t**3
Z2      (k=4): id=C4           ok=True  | 1 + 36*t + 638*t**2 + 6630*t**3
Z2      (k=3): id=A3 + A3 + U1 ok=True  | 1 + 31*t + 624*t**2 + 6544*t**3
Z2 x Z2 (k=1): id=4*A1         ok=True  | 1 + 12*t + 326*t**2 + 3230*t**3
Z2 x Z2 (k=2): id=B2 + B2      ok=True  | 1 + 20*t + 334*t**2 + 3350*t**3
Z4      (k=1): id=A3           ok=False | 1 + 15*t + 312*t**2 + 3272*t**3
Z8      (k=0): id=-            ok=False | 1 + 7*t + 156*t**2 + 1636*t**3
D4      (k=0): id=-            ok=False | 1 + 4*t + 170*t**2 + 1594*t**3
D4      (k=1): id=4*A1         ok=True  | 1 + 12*t + 178*t**2 + 1714*t**3
D8      (k=0): id=-            ok=False | 1 + 4*t + 96*t**2 + 836*t**3
\end{lstlisting}

Beyond bifundamental edges, \texttt{q.add\_\allowbreak{}hyperedge(...)} extends both \eqref{eq:monopole_formula} and \eqref{eq:molien_weyl} to trifundamental and multilinear hypermultiplets (full or half), decoupling any central $\UU(1)^k$ kernel while summing over the $2^m$ half-integer cosets of a $\ZZ_2^m$ kernel. We check these routines against the classification of \cite{Zhong:2026voe}. In particular, \texttt{MQTools} reproduces all Coulomb-branch Hilbert series and trivial Higgs branches ($\HS_H(t) = 1$) of the bifundamental, trifundamental, and quadrifundamental quivers in \cite{Zhong:2026voe}, as documented together with Pad\'e resummations and disconnected $\mathrm{O}^\pm$ or $\mathrm{Pin}^\pm$ groups (as well as wreathings) in \href{https://www.amininno.com/mqtools/guides/16_exotic_gauge_groups/}{Guide~16} and \texttt{tutorials/16}.

\begin{figure}[t!]
\centering
\begin{tikzpicture}[baseline=0,font=\footnotesize,scale=0.62]
    \node[node, label=right:{$2$}] (n0) at (2.598, -1.5) {};
    \node[node, label=right:{$3$}] (n1) at (-0.0, 3.0) {};
    \node[node, label=left:{$3$}] (n2) at (-2.598, -1.5) {};
    \node[sqnode, label=right:{$1$}] (n3) at (0.0, 4.5) {};
    \draw (n1) -- (n3);
    \node[circle, fill=black, inner sep=1.2pt] (he0) at (0.0, 0.0) {};
    \draw (he0) -- (n0);
    \draw (he0) -- (n1);
    \draw (he0) -- (n2);
\end{tikzpicture}
\caption{The trifundamental quiver $\UU(2) \times (\UU(3) - [\UU(1)]) \times \UU(3)$ of \cite[Section~4.2]{Zhong:2026voe}, where the filled vertex denotes a $(\mathbf{2}, \mathbf{3}, \mathbf{3})$ hypermultiplet attached with \texttt{.add\_\allowbreak{}hyperedge([0, 1, 2])} and exported by \texttt{.to\_tikz()}.}
\label{fig:tri233}
\end{figure}

Let us consider the trifundamental quiver $\UU(2) \times (\UU(3) - [\UU(1)]) \times \UU(3)$ of \cite[Section~4.2]{Zhong:2026voe} (\Cref{fig:tri233}), coupled by a $(\mathbf{2}, \mathbf{3}, \mathbf{3})$ hypermultiplet. Framing node $1$ does not lift every central $\UU(1)$. Since opposite central phases $(e^{\ii\theta}\ID_2, \ID_3, e^{-\ii\theta}\ID_3)$ leave the trifundamental hypermultiplet invariant, \eqref{eq:moduli_dims} has $n_{\text{decouple}} = 1$, giving $\dim_{\mathbb{H}}\mathcal{M}_C = 7$ together with a pointlike Higgs branch ($\dim_{\mathbb{H}}\mathcal{M}_H = 0$ and $\HS_H(t) = 1$). Whereas \cite[(4.5)]{Zhong:2026voe} computed only the unrefined series $(1 - t)^2 \HS_C(t)$ under the $2\Delta$ grading (\texttt{double\_\allowbreak{}charge=True}) and left the six-dimensional cone of the interacting sector unidentified, refining \texttt{q\_tri.coulomb\_hs} in \texttt{MQTools} allows \texttt{identify\_\allowbreak{}algebra()} to strip one free hypermultiplet ($N_{\text{free}} = 2$ in \eqref{eq:ugly_stripping}) and find $\fg_F = \mathfrak{b}_2 \cong \so(5) \cong \usp(4)$. Multiplying \texttt{m\_tri.to\_hwg(...)} by $(1 - t)^2$ removes the free factor and gives the $\mathfrak{b}_2$ HWG of the interacting sector
\begin{equation}\label{eq:tri233_hwg}
\begin{split}
\mathrm{HWG}\!\left(t, m_1, m_2\right) &= 1 + m_2^2 t^2 + m_2^3 t^3 + \left(1 + m_1 + m_1^2 + m_1^3 + m_2^4\right) t^4 \\
&\quad + \left(m_2^3 + m_1 m_2^3 + m_1^2 m_2 + m_2^5\right) t^5 \\
&\quad + \left(2 m_2^2 + m_1 m_2^2 + 2 m_1^2 m_2^2 + m_1^3 + m_1^3 m_2^2 + 2 m_2^6\right) t^6 + \mathcal{O}(t^7) \coma
\end{split}
\end{equation}
where $m_1$ and $m_2$ denote the Dynkin fugacities of $\mathfrak{b}_2$ for the vector and spinor weights. Here, $10 t^2$ is the $\mathfrak{b}_2$ adjoint $[0, 2]$ and $20 t^3$ is $[0, 3]$. Specializing \eqref{eq:tri233_hwg} to Weyl dimensions then reproduces $1 + 10 t^2 + 20 t^3 + 85 t^4 + 180 t^5 + 569 t^6$:
\begin{lstlisting}[style=mqpython]
q_tri = mq.Quiver([2, 3, 3, "[1]"], [(1, 3)]).add_hyperedge([0, 1, 2])
hs_tri = q_tri.coulomb_hs(order=3, refined=True, double_charge=True)
m_tri = hs_tri.identify_algebra()
t = hs_tri.grading_var
hwg_int = ((1 - t)**2 * m_tri.to_hwg(hw_fugacities=["m1", "m2"])).expand(6)
hs_int = hwg_int.to_hs("B2", ["m1", "m2"], order=6).unrefine()
print("CB/HB dims & HB HS:", (q_tri.dim_cb, q_tri.dim_hb), "|",
      q_tri.higgs_hs(order=2, double_charge=True))
print(f"IR algebra & free: {m_tri.algebra} "
      f"(N_free={m_tri['free_hyper_count']}) | {m_tri.forward_map}")
for deg in (2, 3, 4, 5, 6):
    print(f"HWG_int t^{deg}: {hwg_int[deg]}")
print("(1-t)^2 HS_C(t):", hs_int, "| match:",
      hs_int == ((1 - t)**2 * hs_tri.unrefine()).expand(6))
\end{lstlisting}
\begin{lstlisting}[style=mqoutput]
CB/HB dims & HB HS: (7, 0) | 1
IR algebra & free: B2 (N_free=2) | {z1: y1*y2, z2: y2**2}
HWG_int t^2: m2**2
HWG_int t^3: m2**3
HWG_int t^4: m1**3 + m1**2 + m1 + m2**4 + 1
HWG_int t^5: m1**2*m2 + m1*m2**3 + m2**5 + m2**3
HWG_int t^6: m1**3*m2**2 + m1**3 + 2*m1**2*m2**2 + m1*m2**2 + 2*m2**6 + 2*m2**2
(1-t)^2 HS_C(t): 1 + 10*t**2 + 20*t**3 + 85*t**4 + 180*t**5 + 569*t**6 | match: True
\end{lstlisting}

We provide further examples of multi-$\uu(1)$ Coulomb branches and Higgs-branch HWGs, using both Slansky and Bourbaki conventions, in \href{https://www.amininno.com/mqtools/guides/10_global_symmetries_and_hwg/}{Guide~10} and \texttt{tutorials/10}.
\section{Quiver Subtractions, Quotients, and Deformations}\label{sec:subtractions_hasse}

We study rank-decreasing operations on a 3d $\mathcal{N}=4$ quiver $Q$, which split into two classes depending on whether the couplings remain fixed or vary. Suppose first that all mass and Fayet--Iliopoulos (FI) couplings vanish. In this regime, $Q$ defines a Coulomb branch $\mathcal{M}_C(Q)$ whose geometry we probe with two operations. Kraft--Procesi quiver subtraction (\Cref{subsec:subtractions}) \cite{Kraft:1980bdx,Kraft1982,Cabrera:2018ann,Bourget:2019aer} isolates the symplectic leaves $\mathcal{L} \subset \mathcal{M}_C(Q)$ associated with partial Higgsing on the Higgs branch of the 3d mirror, subtracting \texttt{Good} slices and rebalancing the remaining nodes with a $\uu(1)$ or $\usp(2)$ node without self-loops. Hyperk\"ahler quotient subtraction (\Cref{subsec:quotients}) \cite{Hitchin:1986ea,Hanany:2023tvn,Bennett:2024llh,Bennett:2025edk,Bennett:2026gtm} instead gauges a flavor subgroup $G_F$ on $\mathcal{M}_C(Q)$ along legs to form $\mathcal{M}_C(Q) \sslash G_F$, lowering $\dim_{\mathbb{H}}\mathcal{M}_C(Q)$ by $\dim G_F$. The Coulomb-branch Hasse diagram (\Cref{subsec:hasse_diagrams}) combines solid arrows for leaf subtractions with dashed arrows for quotients, and $\dim_{\mathbb{H}}\mathcal{M}_H(Q)$ is not conserved along its transitions in general.

On the other hand, activating FI parameters \cite{Fayet:1974jb} on unitary gauge nodes of $Q$ describes a different process (\Cref{subsec:fi_deformations}). Under 3d mirror symmetry, FI couplings on $Q$ map to mass or Coulomb-branch deformations of the electric dual \cite{vanBeest:2021xyt,Bourget:2023uhe,Giacomelli:2024ycb,Giacomelli:2025zqn}. A non-zero FI vector shifts the complex moment-map equations on $\mathcal{M}_H(Q)$ and breaks part of the gauge group through bifundamental expectation values, driving a renormalization-group (RG) flow $Q \to Q_{\IR}$ between 3d $\mathcal{N}=4$ SCFTs. Along this RG flow, the Higgs-branch dimension $\dim_{\mathbb{H}}\mathcal{M}_H(Q)$ remains unchanged at every step. Each step subtracts a rescaled quiver $m \cdot T$ supported on a connected subquiver (often a finite Dynkin quiver whose endpoints are not \texttt{Good}) and rebalances the remaining nodes with $\uu(m)$, accompanied by adjoint loops or free hypermultiplets.

We summarize these three operations and their \texttt{MQTools} functions in \Cref{tab:subtraction_taxonomy}.

\begin{table}[t!]
\centering
\renewcommand{\arraystretch}{1.18}
\scriptsize
\setlength{\tabcolsep}{4pt}
\begin{tabular}{@{}>{\raggedright\arraybackslash}p{0.21\textwidth}>{\raggedright\arraybackslash}p{0.31\textwidth}>{\raggedright\arraybackslash}p{0.22\textwidth}>{\raggedright\arraybackslash}p{0.20\textwidth}@{}}
\toprule
\textbf{Operation \& Regime} & \textbf{Subtracted Quiver \& Rebalancing} & \textbf{Moduli-Space Effect} & \textbf{Main Functions} \\
\midrule
\textbf{Kraft--Procesi subtraction} (\Cref{subsec:subtractions,subsec:hasse_diagrams}): fixed couplings, solid edges in \texttt{HasseDiagram} & \texttt{Good} slice $\fg^{(1)}$ ($e_i = 0$) or Kleinian $\uu(1)\stackrel{k}{=}\uu(1)$ ($k \ge 3$); $\uu(1)$ or $\usp(2)$ node without self-loops & Stratifies symplectic leaves $\mathcal{L} \subset \mathcal{M}_C(Q)$, $\Delta\dim_{\mathbb{H}}\mathcal{M}_C = -(h^\vee(\fg)-1)$ (or $-1$) & \texttt{subtract\_\allowbreak{}quiver}, \texttt{available\_\allowbreak{}subtractions}, \texttt{hasse\_\allowbreak{}diagram} \\
\textbf{Hyperk\"ahler quotient} (\Cref{subsec:quotients,subsec:hasse_diagrams}): gauges $G_F \subset G_{\text{global}}$, dashed edges in \texttt{HasseDiagram} & Leg quiver $T_{G_F}$ (External Leg, Junction, and Union rules); $\uu(1)$, $\usp(2)$, node split ($\USp$), or bond folding ($\SO$) & Forms $\mathcal{M}_C(Q) \sslash G_F$, $\Delta\dim_{\mathbb{H}}\mathcal{M}_C = -\dim G_F$ & \texttt{quotient\_\allowbreak{}subtract}, \texttt{available\_\allowbreak{}quotients} \\
\textbf{FI deformation} (\Cref{subsec:fi_deformations}): $\sum_{i \in \mathcal{A}}\zeta_i N_i = 0$, triggers RG flow $Q \to Q_{\IR}$ & Rescaled quiver $m \cdot T$ on a connected subquiver (not required to be \texttt{Good}); $\uu(m)$ with $\ell_c(\bm{t})$ adjoint loops ($m \ge 2$) or \texttt{free\_hypers} ($m = 1$) & Conserves $\Delta\dim_{\mathbb{H}}\mathcal{M}_H = 0$, $\Delta\dim_{\mathbb{H}}\mathcal{M}_C \le 0$ & \texttt{deform\_\allowbreak{}quiver}, \texttt{available\_\allowbreak{}deformations}, \texttt{deformation\_\allowbreak{}diagram} \\
\bottomrule
\end{tabular}
\caption{Comparison of the three subtraction and deformation operations in \texttt{MQTools}, with $\Delta X \equiv X_{\text{after}} - X_{\text{before}}$.}
\label{tab:subtraction_taxonomy}
\end{table}

\subsection{Kraft--Procesi Quiver Subtraction}\label{subsec:subtractions}

Every conical symplectic singularity decomposes into a finite partially ordered set of symplectic leaves ordered by Zariski closure \cite{Beauville:1999jhe,Kaledin:2006}, i.e.,
\begin{equation}\label{eq:bk_stratification}
\mathcal{M}_C(Q) = \bigsqcup_{\mathcal{L} \in \mathcal{P}(\mathcal{M}_C(Q))} \mathcal{L} \coma \mathcal{L}_1 \le \mathcal{L}_2 \iff \mathcal{L}_1 \subset \overline{\mathcal{L}}_2 \fstop
\end{equation}
Each covering relation $\mathcal{L}_1 \lessdot \mathcal{L}_2$ in $\mathcal{P}(\mathcal{M}_C(Q))$ is characterized by a transverse slice, given in most cases either by a Kleinian singularity $\CC^2/\Gamma_{\fg}$ or by the closure of the minimal nilpotent orbit $\overline{\mathcal{O}}_{\min}(\fg)$ of a simple Lie algebra $\fg$ \cite{Kraft:1980bdx,Kraft1982,Fu:2016vwp,Cabrera:2016vvv,Cabrera:2017njm,Hanany:2018uhm,Bourget:2019aer}. We implement Kraft--Procesi quiver subtraction \cite{Cabrera:2018ann,Bourget:2019aer} on induced subquivers through \texttt{subtract\_\allowbreak{}quiver} and \texttt{available\_\allowbreak{}subtractions}. Given a subquiver $\fg^{(1)} \subseteq Q$ whose Kac comarks $a_i^\vee$ satisfy $N_i \ge a_i^\vee$ (with $N_i - a_i^\vee \in 2\ZZ_{\ge 0}$ on orthosymplectic nodes), subtracting $\fg^{(1)}$ updates the defining dimensions and attaches a rebalancing node $\fg_{\text{reb}}$ without self-loops according to
\begin{equation}\label{eq:kp_subtraction}
N_i' = N_i - a_i^\vee \coma w_{i,\text{reb}} = e_i(Q) - e_i(Q \setminus \fg^{(1)}) \ge 0 \coma \Delta\dim_{\mathbb{H}}\mathcal{M}_C = -\bigl(h^\vee(\fg) - 1\bigr) \coma
\end{equation}
where $\fg_{\text{reb}} = \uu(1)$ on unitary quivers \cite{Cabrera:2018ann,Bourget:2019aer} and $\fg_{\text{reb}} = \usp(2)$ on orthosymplectic quivers with alternating $\so(N)$ and $\usp(2r)$ nodes (\texttt{rebalancing\_\allowbreak{}mode=\allowbreak{}"orthosymplectic"}) \cite{Bourget:2021xex,Bennett:2024llh}. This restores the excess \eqref{eq:node_excess} on every remaining gauge node.\footnote{Unitary quivers with flavor framing are converted to unframed form by Crawley--Boevey unframing \cite{Crawley-Boevey2001} (\Cref{subsec:quiver_construction}) before identifying subquivers, whereas $[\SO(N)]$ and $[\USp(2r)]$ flavor boxes remain unabsorbed. An isolated rebalancing node is omitted whenever all deficits $w_{i,\text{reb}}$ vanish. Non-simply-laced slices ($B_n^{(1)}$, $C_n^{(1)}$, $F_4^{(1)}$, $G_2^{(1)}$) subtract $a_i^\vee$ along oriented bonds \cite{Bourget:2019aer,Hanany:2020jzl,Bourget:2020mez}. The current version implements single-node rebalancing without decorations; decorated quiver subtraction \cite{Bourget:2020mez,Bourget:2022ehw,Bourget:2022tmw} and the decay and fission algorithm \cite{Bourget:2023dkj,Bourget:2024mgn,Lawrie:2024wan} are left for future releases (\Cref{sec:future}).}

Beyond slices $\fg^{(1)}$ ($e_i = 0$), unframing a quiver or forming multi-edges often produces Kleinian slices $A_{k-1} = \uu(1)\stackrel{k}{=}\uu(1)$ ($k \ge 3$, $e_i = k - 2 > 0$, $\Delta\dim_{\mathbb{H}}\mathcal{M}_C = -1$). Here, $A_{k-1}$ represents $\CC^2/\ZZ_k$ rather than the finite Dynkin diagram. These slices are enabled by setting \texttt{include\_\allowbreak{}kleinian=True} on unframed quivers with multiple edges. Each entry returned by \texttt{available\_\allowbreak{}subtractions} is a \texttt{SubtractionMatch}, which exports TikZ diagrams through \texttt{.to\_\allowbreak{}tikz()}, while \texttt{.color\_\allowbreak{}maps()} colors slice vertices red and rebalancing nodes orange (and neighbors with $w_{i,\text{reb}} > 0$ green).

\begin{figure}[t!]
\captionsetup[subfigure]{justification=centering}
\centering
\begin{subfigure}[b]{0.96\textwidth}
\centering
\begin{tikzpicture}[baseline=-0.35cm,font=\footnotesize]
    \node[node, label=below:{$1$}] (p0) at (0.0, 0.0) {};
    \node[node, label=below:{$2$}, fill=green!50] (p1) at (1.0, 0.0) {};
    \node[node, label=below:{$3$}, fill=red!65] (p2) at (2.0, 0.0) {};
    \node[node, label=below:{$1$}, fill=red!65] (p3) at (3.2, 0.0) {};
    \draw (p0) -- (p1) -- (p2);
    \draw (p2) -- node[midway, above] {$4$} (p3);
    \node at (1.45, -1.05) {$-$};
    \node[node, label=below:{$1$}] (t0) at (2.0, -1.05) {};
    \node[node, label=below:{$1$}] (t1) at (3.2, -1.05) {};
    \draw (t0) -- node[midway, above] {$4$} (t1);
\end{tikzpicture}
$\quad\longrightarrow\quad$
\begin{tikzpicture}[baseline=-0.05cm,font=\footnotesize]
    \node[node, label=below:{$1$}] (d0) at (0.0, 0.0) {};
    \node[node, label=below:{$2$}, fill=green!50] (d1) at (1.0, 0.0) {};
    \node[node, label=above:{$2$}] (d2) at (2.15, 0.55) {};
    \node[node, label=below:{$1$}, fill=orange!65] (d3) at (2.15, -0.55) {};
    \draw (d0) -- (d1);
    \draw (d1) -- (d2);
    \draw (d1) -- (d3);
    \draw (d2) -- node[midway, right] {$2$} (d3);
\end{tikzpicture}
\caption{Kleinian $A_3 = \uu(1)\stackrel{4}{=}\uu(1)$ subtraction on unframed $T[\SU(4)]$ ($\dim_{\mathbb{H}}\mathcal{M}_C : 6 \to 5$).}
\label{fig:kp_tsu4_a3}
\end{subfigure}

\vspace{0.35cm}

\begin{subfigure}[b]{0.96\textwidth}
\centering
\begin{tikzpicture}[baseline=-0.15cm,font=\footnotesize]
    \node[node, label=below:{$1$}, fill=red!65] (a0) at (0.0, 0.0) {};
    \node[node, label=below:{$2$}, fill=red!65] (a1) at (0.8, 0.0) {};
    \node[node, label=below:{$3$}, fill=red!65] (a2) at (1.6, 0.0) {};
    \node[node, label=below:{$4$}, fill=red!65] (a3) at (2.4, 0.0) {};
    \node[node, label=below:{$3$}, fill=red!65] (a4) at (3.2, 0.0) {};
    \node[node, label=below:{$2$}, fill=red!65] (a5) at (4.0, 0.0) {};
    \node[node, label=below:{$1$}, fill=red!65] (a6) at (4.8, 0.0) {};
    \node[node, label=right:{$2$}, fill=red!65] (a7) at (2.4, 0.68) {};
    \node[node, label=right:{$1$}, fill=green!50] (a8) at (2.4, 1.36) {};
    \draw (a0) -- (a1) -- (a2) -- (a3) -- (a4) -- (a5) -- (a6);
    \draw (a3) -- (a7) -- (a8);
    \node at (-0.55, -1.70) {$-$};
    \node[node, label=below:{$1$}] (b0) at (0.0, -1.70) {};
    \node[node, label=below:{$2$}] (b1) at (0.8, -1.70) {};
    \node[node, label=below:{$3$}] (b2) at (1.6, -1.70) {};
    \node[node, label=below:{$4$}] (b3) at (2.4, -1.70) {};
    \node[node, label=below:{$3$}] (b4) at (3.2, -1.70) {};
    \node[node, label=below:{$2$}] (b5) at (4.0, -1.70) {};
    \node[node, label=below:{$1$}] (b6) at (4.8, -1.70) {};
    \node[node, label=right:{$2$}] (b7) at (2.4, -1.07) {};
    \draw (b0) -- (b1) -- (b2) -- (b3) -- (b4) -- (b5) -- (b6);
    \draw (b3) -- (b7);
\end{tikzpicture}
$\quad\longrightarrow\quad$
\begin{tikzpicture}[baseline=-0.05cm,font=\footnotesize]
    \node[node, label=above:{$1$}, fill=green!50] (r0) at (0.0, 0.45) {};
    \node[node, label=below:{$1$}, fill=orange!65] (r1) at (0.0, -0.45) {};
    \draw (r0) -- node[midway, right] {$2$} (r1);
\end{tikzpicture}
\caption{$E_7^{(1)}$ subtraction on the $\SU(8)\times\SU(2)$ star quiver leaving $A_1^{(1)}$ ($\dim_{\mathbb{H}}\mathcal{M}_C : 18 \to 1$).}
\label{fig:kp_su8su2_e7}
\end{subfigure}

\vspace{0.35cm}

\begin{subfigure}[b]{0.96\textwidth}
\centering
\begin{tikzpicture}[baseline=-0.35cm,font=\footnotesize]
    \node[node, label=above:{$4$}, fill=blue] (c0) at (1.3, 0.0) {};
    \node[node, label=left:{$2$}, fill=red] (l1) at (0.2, 0.65) {};
    \node[node, label=left:{$2$}, fill=red] (l2) at (0.2, 0.22) {};
    \node[node, label=left:{$2$}, fill=red] (l3) at (0.2, -0.22) {};
    \node[node, label=left:{$2$}, fill=red] (l4) at (0.2, -0.65) {};
    \node[node, label=right:{$2$}, fill=red] (r1) at (2.4, 0.65) {};
    \node[node, label=right:{$2$}, fill=red] (r2) at (2.4, 0.22) {};
    \node[node, label=right:{$2$}, fill=red] (r3) at (2.4, -0.22) {};
    \node[node, label=right:{$2$}, fill=red] (r4) at (2.4, -0.65) {};
    \draw (c0) -- (l1);
    \draw (c0) -- (l2);
    \draw (c0) -- (l3);
    \draw (c0) -- (l4);
    \draw (c0) -- (r1);
    \draw (c0) -- (r2);
    \draw (c0) -- (r3);
    \draw (c0) -- (r4);
    \node at (-0.65, -1.85) {$-$};
    \node[node, label=below:{$2$}, fill=blue] (tc) at (1.3, -1.85) {};
    \node[node, label=left:{$2$}, fill=red] (tl1) at (0.2, -1.35) {};
    \node[node, label=left:{$2$}, fill=red] (tl2) at (0.2, -1.68) {};
    \node[node, label=left:{$2$}, fill=red] (tl3) at (0.2, -2.02) {};
    \node[node, label=left:{$2$}, fill=red] (tl4) at (0.2, -2.35) {};
    \draw (tc) -- (tl1);
    \draw (tc) -- (tl2);
    \draw (tc) -- (tl3);
    \draw (tc) -- (tl4);
\end{tikzpicture}
$\quad\longrightarrow\quad$
\begin{tikzpicture}[baseline=-0.05cm,font=\footnotesize]
    \node[node, label=left:{$2$}, fill=blue] (u0) at (0.0, 0.0) {};
    \node[node, label=right:{$2$}, fill=orange!65] (u1) at (2.8, 0.0) {};
    \node[node, label=above:{$2$}, fill=red] (s1) at (1.4, 1.35) {};
    \node[node, label=above:{$2$}, fill=red] (s2) at (1.4, 0.50) {};
    \node[node, label=below:{$2$}, fill=red] (s3) at (1.4, -0.50) {};
    \node[node, label=below:{$2$}, fill=red] (s4) at (1.4, -1.35) {};
    \draw (u0) -- (s1) -- (u1);
    \draw (u0) -- (s2) -- (u1);
    \draw (u0) -- (s3) -- (u1);
    \draw (u0) -- (s4) -- (u1);
    \draw (u0) -- (u1) node[pos=0.26, above] {$2$};
\end{tikzpicture}
\caption{Minimal-$D_4$ subtraction on $\USp(4)-\SO(2)^8$ with $\usp(2)$ rebalancing ($\dim_{\mathbb{H}}\mathcal{M}_C : 10 \to 6$).}
\label{fig:kp_os_d4}
\end{subfigure}
\caption{Kraft--Procesi subtractions \eqref{eq:kp_subtraction} showing subtracted vertices (red), nodes with positive deficit (green), and rebalancing nodes (orange), while $\SO(N)$ and $\USp(2r)$ nodes follow the red and blue conventions of \Cref{sec:quivers}.}
\label{fig:sec6_kp}
\end{figure}

Let us illustrate these three regimes in \Cref{fig:sec6_kp}. On unframed $T[\SU(4)]$ (\Cref{fig:tsu4_unframed}), subtracting the Kleinian slice $A_3 = \uu(1)\stackrel{4}{=}\uu(1)$ on the quadruple bond reduces $\uu(3)$ to $\uu(2)$ with deficit $w_{2,\text{reb}} = 2$ and leaves the adjacent $\uu(2)$ node with deficit $w_{1,\text{reb}} = 1$. The $\uu(1)$ rebalancing node therefore attaches by a double bond and a single bond (\Cref{fig:kp_tsu4_a3}). The star quiver $Q_{\SU(8)\times\SU(2)}$ with partitions $([1^4], [1^4], [2, 1^2])$ instead starts at $\dim_{\mathbb{H}}\mathcal{M}_C = 18$, where subtracting $E_7^{(1)}$ removes eight gauge nodes and leaves only the top $\uu(1)$ leaf (\texttt{leaf\_a1}) paired with the $\uu(1)$ rebalancing node by a double bond (\Cref{fig:kp_su8su2_e7}). We confirm its $\CC^2/\ZZ_2$ chiral ring by computing \texttt{leaf\_a1.coulomb\_hs(order=4)} and resumming the series (\Cref{sec:hilbert_series}), namely
\begin{equation}\label{eq:kp_leaf_hs}
\HS_{\mathcal{M}_C}\bigl(\texttt{leaf\_a1};\,t\bigr) = \HS_{\mathcal{M}_C}\bigl(A_1^{(1)};\,t\bigr) = \frac{1 + t}{(1 - t)^2} = 1 + 3t + 5t^2 + 7t^3 + 9t^4 + \mathcal{O}(t^5) \fstop
\end{equation}

On the star quiver $\USp(4)-\SO(2)^8$ ($\dim_{\mathbb{H}}\mathcal{M}_C = 10$), subtracting the minimal-$D_4$ slice $\USp(2)-\SO(2)^4$ \cite{Bourget:2020xdz} leaves $\USp(2)-\SO(2)^4$ coupled to a $\usp(2)$ rebalancing node on all five remaining vertices (\Cref{fig:kp_os_d4}):
\begin{lstlisting}[style=mqpython]
tsu4 = mq.t_su(4)
kp_tsu4 = mq.available_subtractions(tsu4, include_kleinian=True)
q_after_a3 = mq.subtract_quiver(tsu4, "A3", include_kleinian=True)
q_su8_su2 = mq.star_quiver([[1, 1, 1, 1], [1, 1, 1, 1], [2, 1, 1]])
leaf_a1 = mq.subtract_quiver(q_su8_su2, "E7^(1)")
hs_rem = leaf_a1.coulomb_hs(order=4)
a1_aff = mq.affine_dynkin_quiver("A1")
os_d4 = mq.Quiver(
    ["USp(2)", *["SO(2)"] * 4], [(0, i, 1) for i in range(1, 5)], "OS"
)
q_usp4 = mq.Quiver(
    ["USp(4)", *["SO(2)"] * 8], [(0, i, 1) for i in range(1, 9)], "OS"
)
q_os_after = mq.subtract_quiver(q_usp4, template=os_d4)
print("T[SU(4)] KP :", kp_tsu4.transitions, "| after -A3 CB =",
      q_after_a3.dim_cb, "| status =", q_after_a3.status)
print("After -E7^(1): CB =", leaf_a1.dim_cb,
      "| HS == A1^(1):", hs_rem == a1_aff.coulomb_hs(order=4),
      "| rational:", hs_rem.resum())
print("OS -d4_OS   : CB", q_usp4.dim_cb, "->", q_os_after.dim_cb,
      "| reb node =", q_os_after.nodes[-1])
\end{lstlisting}
\begin{lstlisting}[style=mqoutput]
T[SU(4)] KP : ['A3'] | after -A3 CB = 5 | status = Good
After -E7^(1): CB = 1 | HS == A1^(1): True | rational: (1 + t)/(1 - t)**2
OS -d4_OS   : CB 10 -> 6 | reb node = USp(2)
\end{lstlisting}

\subsection{Hyperk\"ahler Quotient Subtraction}\label{subsec:quotients}

The hyperk\"ahler quotient $\mathcal{M}_C(Q) \sslash G_F$ is obtained by gauging a subgroup $G_F$ of the global symmetry acting on $\mathcal{M}_C(Q)$ \cite{Hitchin:1986ea}. At the graph level, \texttt{quotient\_\allowbreak{}subtract} and \texttt{available\_\allowbreak{}quotients} construct $\mathcal{M}_C(Q) \sslash G_F$ by subtracting leg quivers $T_{G_F}$ subject to the External Leg and Junction rules (together with the Union rule) \cite{Hanany:2023tvn,Bennett:2024llh,Bennett:2025edk,Bennett:2026gtm}, which read
\begin{equation}\label{eq:hk_quotient_rules}
\begin{aligned}
\deg_{\text{gauge}}(v_{\text{leaf}}) = 1 \coma \deg_{\text{gauge}}(v) > 2 \implies r(t_v) \le 2 \coma \\
\mathcal{M}_C(Q) \sslash G_F = \bigcup_\alpha \mathcal{M}_C(Q_\alpha) \coma \Delta\dim_{\mathbb{H}}\mathcal{M}_C = -\dim G_F \coma
\end{aligned}
\end{equation}
where $v_{\text{leaf}}$ is the degree-$1$ gauge leaf anchoring the leg and $r(t_v)$ is the Lie rank of the vertex of $T_{G_F}$ aligned with any multivalent junction $v$. Here, $\{Q_\alpha\}$ labels inequivalent continuations past $v$. Multi-branch quotients are collected into a disconnected quiver unless \texttt{return\_\allowbreak{}all=True} is passed to return a list of component quivers, while \texttt{keep\_\allowbreak{}connected=True} keeps only single-cone quotients.

\begin{figure}[t!]
\captionsetup[subfigure]{justification=centering}
\centering
\begin{subfigure}[b]{0.48\textwidth}
\centering
\begin{tikzpicture}[baseline=-0.15cm,font=\footnotesize]
    \node[node, label=below:{$1$}, fill=red!65] (a0) at (0.0, 0.0) {};
    \node[node, label=below:{$2$}, fill=red!65] (a1) at (0.68, 0.0) {};
    \node[node, label=below:{$3$}, fill=red!65] (a2) at (1.36, 0.0) {};
    \node[node, label=below:{$2$}, fill=green!50] (a3) at (2.04, 0.0) {};
    \node[node, label=below:{$1$}] (a4) at (2.72, 0.0) {};
    \node[node, label=right:{$2$}, fill=green!50] (a5) at (1.36, 0.65) {};
    \node[node, label=right:{$1$}] (a6) at (1.36, 1.3) {};
    \draw (a0) -- (a1) -- (a2) -- (a3) -- (a4);
    \draw (a2) -- (a5) -- (a6);
    \node at (-0.48, -0.95) {$-$};
    \node[node, label=below:{$1$}] (t0) at (0.0, -0.95) {};
    \node[node, label=below:{$2$}] (t1) at (0.68, -0.95) {};
    \node[node, label=below:{$1$}] (t2) at (1.36, -0.95) {};
    \draw (t0) -- (t1) -- (t2);
\end{tikzpicture}
$\;\to\;$
\begin{tikzpicture}[baseline=-0.05cm,font=\footnotesize]
    \node[node, label=left:{$2$}] (d0) at (0.0, 0.0) {};
    \node[node, label=left:{$2$}, fill=green!50] (d1) at (0.72, 0.55) {};
    \node[node, label=left:{$2$}, fill=green!50] (d2) at (0.72, -0.55) {};
    \node[node, label=right:{$1$}, fill=orange!65] (d3) at (1.44, 0.0) {};
    \node[node, label=right:{$1$}] (d4) at (0.72, 1.2) {};
    \node[node, label=right:{$1$}] (d5) at (0.72, -1.2) {};
    \draw (d0) -- (d1) -- (d3) -- (d2) -- (d0);
    \draw (d1) -- (d4);
    \draw (d2) -- (d5);
\end{tikzpicture}
\caption{Unitary $E_6^{(1)} \sslash \SU(2)$ ($\dim_{\mathbb{H}}\mathcal{M}_C : 11 \to 8$).}
\label{fig:quot_e6_su2}
\end{subfigure}
\hfill
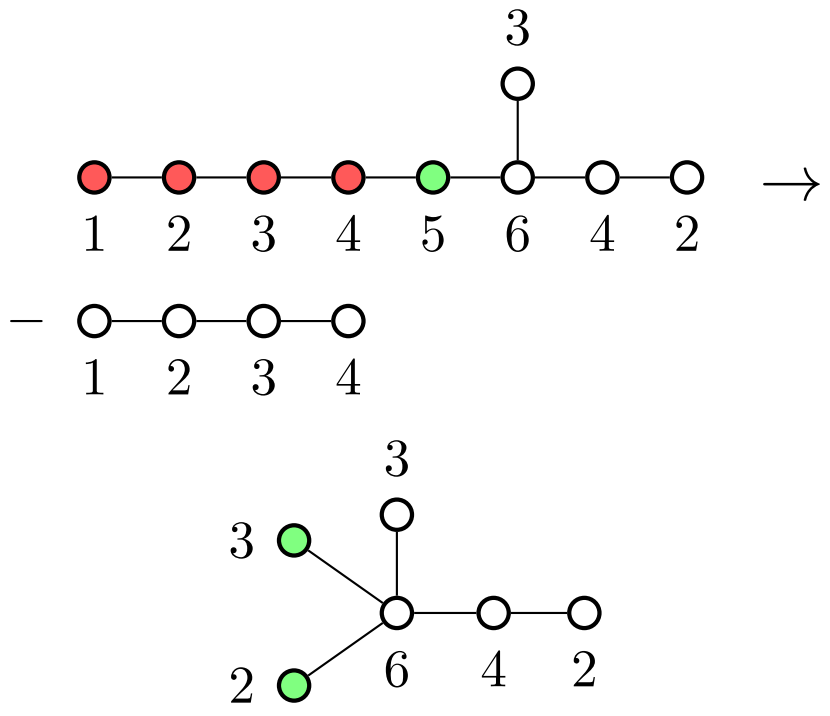
\begin{subfigure}[b]{0.50\textwidth}
\centering
\begin{tikzpicture}[baseline=-0.15cm,font=\footnotesize]
    \node[node, label=below:{$1$}, fill=red!65] (b0) at (0.0, 0.0) {};
    \node[node, label=below:{$2$}, fill=red!65] (b1) at (0.56, 0.0) {};
    \node[node, label=below:{$3$}, fill=red!65] (b2) at (1.12, 0.0) {};
    \node[node, label=below:{$4$}, fill=red!65] (b3) at (1.68, 0.0) {};
    \node[node, label=below:{$5$}, fill=green!50] (b4) at (2.24, 0.0) {};
    \node[node, label=below:{$6$}] (b5) at (2.80, 0.0) {};
    \node[node, label=below:{$4$}] (b6) at (3.36, 0.0) {};
    \node[node, label=below:{$2$}] (b7) at (3.92, 0.0) {};
    \node[node, label=above:{$3$}] (b8) at (2.80, 0.62) {};
    \draw (b0) -- (b1) -- (b2) -- (b3) -- (b4) -- (b5) -- (b6) -- (b7);
    \draw (b5) -- (b8);
    \node at (-0.45, -0.95) {$-$};
    \node[node, label=below:{$1$}] (u0) at (0.0, -0.95) {};
    \node[node, label=below:{$2$}] (u1) at (0.56, -0.95) {};
    \node[node, label=below:{$3$}] (u2) at (1.12, -0.95) {};
    \node[node, label=below:{$4$}] (u3) at (1.68, -0.95) {};
    \draw (u0) -- (u1) -- (u2) -- (u3);
\end{tikzpicture}
$\;\to\;$
\begin{tikzpicture}[baseline=-0.05cm,font=\footnotesize]
    \node[node, label=left:{$3$}, fill=green!50] (r0) at (0.0, 0.48) {};
    \node[node, label=left:{$2$}, fill=green!50] (r1) at (0.0, -0.48) {};
    \node[node, label=below:{$6$}] (r2) at (0.68, 0.0) {};
    \node[node, label=above:{$3$}] (r3) at (0.68, 0.65) {};
    \node[node, label=below:{$4$}] (r4) at (1.32, 0.0) {};
    \node[node, label=below:{$2$}] (r5) at (1.92, 0.0) {};
    \draw (r0) -- (r2) -- (r1);
    \draw (r2) -- (r3);
    \draw (r2) -- (r4) -- (r5);
\end{tikzpicture}
\caption{Classical $E_8^{(1)} \sslash \USp(4)$ splitting $\uu(5) \to \uu(3)\oplus\uu(2)$.}
\label{fig:quot_e8_usp4}
\end{subfigure}

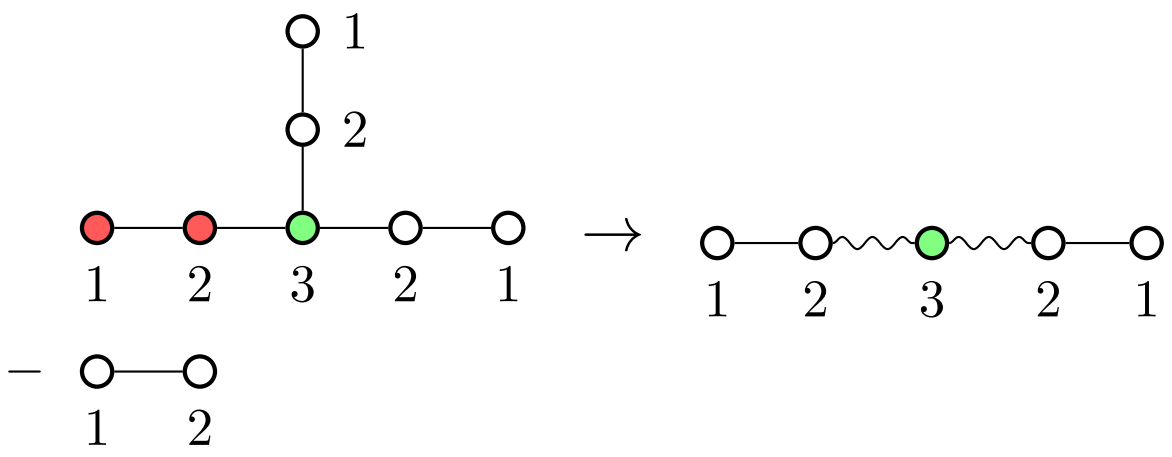
\vspace{0.35cm}

\begin{subfigure}[b]{0.48\textwidth}
\centering
\begin{tikzpicture}[baseline=-0.15cm,font=\footnotesize]
    \node[node, label=below:{$1$}, fill=red!65] (c0) at (0.0, 0.0) {};
    \node[node, label=below:{$2$}, fill=red!65] (c1) at (0.68, 0.0) {};
    \node[node, label=below:{$3$}, fill=green!50] (c2) at (1.36, 0.0) {};
    \node[node, label=below:{$2$}] (c3) at (2.04, 0.0) {};
    \node[node, label=below:{$1$}] (c4) at (2.72, 0.0) {};
    \node[node, label=right:{$2$}] (c5) at (1.36, 0.65) {};
    \node[node, label=right:{$1$}] (c6) at (1.36, 1.3) {};
    \draw (c0) -- (c1) -- (c2) -- (c3) -- (c4);
    \draw (c2) -- (c5) -- (c6);
    \node at (-0.48, -0.95) {$-$};
    \node[node, label=below:{$1$}] (s0) at (0.0, -0.95) {};
    \node[node, label=below:{$2$}] (s1) at (0.68, -0.95) {};
    \draw (s0) -- (s1);
\end{tikzpicture}
$\;\to\;$
\begin{tikzpicture}[baseline=-0.05cm,font=\footnotesize]
    \node[node, label=below:{$1$}] (f0) at (0.0, 0.0) {};
    \node[node, label=below:{$2$}] (f1) at (0.65, 0.0) {};
    \node[node, label=below:{$3$}, fill=green!50] (f2) at (1.42, 0.0) {};
    \node[node, label=below:{$2$}] (f3) at (2.19, 0.0) {};
    \node[node, label=below:{$1$}] (f4) at (2.84, 0.0) {};
    \draw (f0) -- (f1);
    \draw[snake it] (f1) -- (f2);
    \draw[snake it] (f2) -- (f3);
    \draw (f3) -- (f4);
\end{tikzpicture}
\caption{Classical $E_6^{(1)} \sslash \SO(3)$ bond folding ($\dim_{\mathbb{H}}\mathcal{M}_C : 11 \to 8$).}
\label{fig:quot_e6_so3}
\end{subfigure}
\hfill
\begin{subfigure}[b]{0.50\textwidth}
\centering
\begin{tikzpicture}[baseline=-0.25cm,font=\footnotesize]
    \node[node, label=below:{$2$}, fill=red] (o0) at (0.0, 0.0) {};
    \node[node, label=below:{$2$}, fill=blue] (o1) at (0.58, 0.0) {};
    \node[node, label=below:{$4$}, fill=red] (o2) at (1.16, 0.0) {};
    \node[node, label=below:{$4$}, fill=blue] (o3) at (1.74, 0.0) {};
    \node[node, label=below:{$6$}, fill=red] (o4) at (2.32, 0.0) {};
    \node[node, label=below:{$6$}, fill=blue] (o5) at (2.90, 0.0) {};
    \node[sqnode, label=above:{$8$}, fill=red] (o6) at (2.90, 0.68) {};
    \draw (o0) -- (o1) -- (o2) -- (o3) -- (o4) -- (o5) -- (o6);
    \node at (-0.45, -0.95) {$-$};
    \node[node, label=below:{$2$}, fill=red] (q0) at (0.0, -0.95) {};
    \node[node, label=below:{$2$}, fill=blue] (q1) at (0.58, -0.95) {};
    \node[node, label=below:{$2$}, fill=red] (q2) at (1.16, -0.95) {};
    \node[node, label=below:{$2$}, fill=blue] (q3) at (1.74, -0.95) {};
    \draw (q0) -- (q1) -- (q2) -- (q3);
\end{tikzpicture}
$\;\to\;$
\begin{tikzpicture}[baseline=-0.1cm,font=\footnotesize]
    \node[node, label=below:{$2$}, fill=red] (p0) at (0.0, 0.0) {};
    \node[node, label=below:{$2$}, fill=blue] (p1) at (0.58, 0.0) {};
    \node[node, label=above:{$6$}, fill=red] (p2) at (1.16, 0.0) {};
    \node[node, label=below:{$6$}, fill=blue] (p3) at (1.74, 0.0) {};
    \node[sqnode, label=above:{$8$}, fill=red] (p4) at (1.74, 0.68) {};
    \node[node, label=below:{$2$}, fill=orange!65] (p5) at (1.16, -0.68) {};
    \draw (p0) -- (p1) -- (p2) -- (p3) -- (p4);
    \draw (p2) -- (p5);
\end{tikzpicture}
\caption{Orthosymplectic $T[\SO(8)] \sslash \SU(2)$ ($\dim_{\mathbb{H}}\mathcal{M}_C : 12 \to 9$).}
\label{fig:quot_tso8_su2}
\end{subfigure}
\caption{Hyperk\"ahler quotients \eqref{eq:hk_quotient_rules} from all four families in \texttt{MQTools}: (a) unitary $\SU(2)$ quotient with $\uu(1)$ rebalancing, (b) classical $\USp(4)$ junction splitting, (c) classical $\SO(3)$ folding into wavy bonds, and (d) orthosymplectic $\SU(2)$ quotient on $T[\SO(8)]$ with $\usp(2)$ rebalancing.}
\label{fig:sec6_quotients}
\end{figure}

We implement four quotient families, each with its own rebalancing rule (\Cref{fig:sec6_quotients}):
\begin{enumerate}
    \item \textit{Unitary $\SU(n)$ leg quotients and unions of cones} (\texttt{Unitary\allowbreak{}Quotient\allowbreak{}Subtraction}) \cite{Hanany:2023tvn}: subtracting the $(2n - 1)$-node chain $(1)-(2)-\dots-(n)-\dots-(2)-(1)$ from a leg rebalances the remaining nodes with a $\uu(1)$ node. The quotient $E_6^{(1)} \sslash \SU(2)$ subtracts $(1)-(2)-(1)$ from one leg and the central $\uu(3)$ hub of $E_6^{(1)}$ ($\dim_{\mathbb{H}}\mathcal{M}_C = 11$), attaching a $\uu(1)$ node to both adjacent $\uu(2)$ vertices at $\dim_{\mathbb{H}}\mathcal{M}_C = 8$ (\Cref{fig:quot_e6_su2}). On $E_8^{(1)}$ ($\dim_{\mathbb{H}}\mathcal{M}_C = 29$), the $\SU(4)$ chain of seven nodes starts along the $(1)-(2)-(3)-(4)-(5)$ tail and crosses the trivalent $\uu(6)$ hub at $r(t_v) = 2$. Its two continuations onto the $(4)-(2)$ arm or the $(3)$ arm give non-isomorphic cones of $\dim_{\mathbb{H}}\mathcal{M}_C = 14$.
    \item \textit{Classical $\USp(2n)$ node splitting} (\texttt{Classical\allowbreak{}Quotient\allowbreak{}Subtraction}) \cite{Bennett:2026gtm}: removing the $2n$-node leg $(1)-(2)-\dots-(2n)$ splits the adjacent junction $\uu(j) \mapsto \uu(\lceil j/2 \rceil) \oplus \uu(\lfloor j/2 \rfloor)$ (\texttt{graph\_type == "D"}) without adding a $\uu(1)$ node. In particular, $E_8^{(1)} \sslash \USp(4)$ ($\dim \USp(4) = 10$) removes $(1)-(2)-(3)-(4)$ from $E_8^{(1)}$ and splits $\uu(5) \to \uu(3) \oplus \uu(2)$, lowering $\dim_{\mathbb{H}}\mathcal{M}_C$ from $29$ to $19$ (\Cref{fig:quot_e8_usp4}).
    \item \textit{Classical $\SO(m)$ bond folding} (\texttt{Classical\allowbreak{}Quotient\allowbreak{}Subtraction}) \cite{Bennett:2026gtm}: removing a leg doubles the lace factors on the edges incident to the junction (\texttt{graph\_type == "C"}). The quotient $E_6^{(1)} \sslash \SO(3)$ removes one $(1)-(2)$ arm and folds the two remaining arms at the $\uu(3)$ hub into $(1)-(2)\stackrel{(1,2)}{=}(3)\stackrel{(2,1)}{=}(2)-(1)$ at $\dim_{\mathbb{H}}\mathcal{M}_C = 8$ (\Cref{fig:quot_e6_so3}, distinct from the wavy bond of $F_4^{(1)}$ in \Cref{fig:f4_affine}).\footnote{The same Coulomb branch of dimension $8$ arises from $\SU(3)$ chain polymerization (gauging a diagonal subgroup on matching legs \cite{Hanany:2024fqf}) of two $F_4^{(1)}$ quivers, $\overline{\mathcal{O}}_{\min}(E_6) \sslash \SO(3) = \bigl(\overline{\mathcal{O}}_{\min}(F_4) \times \overline{\mathcal{O}}_{\min}(F_4)\bigr) \sslash \SU(3)$ \cite{Hanany:2024fqf,Bennett:2024llh,Bennett:2026gtm}.} Since each leg of $E_6^{(1)}$ has length $2$, $E_6^{(1)}$ admits $\SO(2)$ and $\SO(3)$ quotients. Quotients by larger orthogonal groups such as $\SO(6)$ ($\Delta\dim_{\mathbb{H}}\mathcal{M}_C = -15$) instead require a longer tail, as in $E_8^{(1)} \sslash \SO(6) \to (2)-(4)\stackrel{(1,2)}{=}(6)\stackrel{(2,1)}{=}(3)$ at $\dim_{\mathbb{H}}\mathcal{M}_C = 14$.
    \item \textit{Orthosymplectic leg quotients with $\usp(2)$ rebalancing} (\texttt{Orthosymplectic\allowbreak{}Quotient\allowbreak{}Subtraction}) \cite{Bennett:2024llh}: subtracting alternating $\so$--$\usp$ legs for $G_F \in \{\SU(2),\allowbreak \SU(3),\allowbreak G_2,\allowbreak \SO(7)\}$ matches the algebra parity at each node and rebalances the remaining nodes with a $\usp(2)$ node. On framed tails, \texttt{MQTools} preserves the flavor boxes and subtracts the same leg quivers from the gauge subquiver. By contrast, the prescription of \cite{Bennett:2025edk} subtracts framed chains of total rank $\dim G_F$ and rebalances with flavor nodes. Thus $T[\SO(8)] \sslash \SU(2)$ subtracts $\SO(2)-\allowbreak\USp(2)-\allowbreak\SO(2)-\allowbreak\USp(2)$ from the gauge tail of $T[\SO(8)]$ ($\dim_{\mathbb{H}}\mathcal{M}_C = 12$) and attaches a $\usp(2)$ node to $\SO(6)$ at $\dim_{\mathbb{H}}\mathcal{M}_C = 9$ (\Cref{fig:quot_tso8_su2}). On the orthosymplectic star quiver \texttt{E8\_OS} ($\dim_{\mathbb{H}}\mathcal{M}_C = 29$), quotienting by $G_2$ ($\dim G_2 = 14$) splits at the central junction into two cones of $\dim_{\mathbb{H}}\mathcal{M}_C = 15$.
\end{enumerate}

Let us compute examples from all four quotient families using \texttt{quotient\_\allowbreak{}subtract}:
\begin{lstlisting}[style=mqpython]
e6, e8 = mq.affine_dynkin_quiver("E6"), mq.affine_dynkin_quiver("E8")
q_e6_su2 = mq.quotient_subtract(e6, "SU(2)")
cones_su4 = mq.quotient_subtract(e8, "SU(4)", return_all=True)
q_e8_usp4 = mq.quotient_subtract(e8, "USp(4)")
q_e6_so3 = mq.quotient_subtract(e6, "SO(3)")
q_tso8_su2 = mq.quotient_subtract(mq.t_so_even(8), "SU(2)")
e8_os = mq.star_quiver([[1] * 8, [1] * 8, [5, 3]], "SO_even")
cones_g2 = mq.quotient_subtract(e8_os, "G2", return_all=True)
print("E6^(1) /// SU(2)  : CB =", q_e6_su2.dim_cb,
      "| E8^(1) /// SU(4):", len(cones_su4), "cones,",
      [c.dim_cb for c in cones_su4])
print("E8^(1) /// USp(4) : type =", q_e8_usp4.graph_type,
      "| CB =", q_e8_usp4.dim_cb, "| status =", q_e8_usp4.status)
print("E6^(1) /// SO(3)  :", str(q_e6_so3).splitlines()[0],
      "| CB =", q_e6_so3.dim_cb)
print("T[SO(8)] /// SU(2): CB =", q_tso8_su2.dim_cb,
      "| E8_OS /// G2:", len(cones_g2), "cones,",
      [c.dim_cb for c in cones_g2])
\end{lstlisting}
\begin{lstlisting}[style=mqoutput]
E6^(1) /// SU(2)  : CB = 8 | E8^(1) /// SU(4): 2 cones, [14, 14]
E8^(1) /// USp(4) : type = D | CB = 19 | status = Good
E6^(1) /// SO(3)  : (1) - (2) =(1,2)= (3) =(2,1)= (2) - (1) | CB = 8
T[SO(8)] /// SU(2): CB = 9 | E8_OS /// G2: 2 cones, [15, 15]
\end{lstlisting}

\subsection{Coulomb-Branch and Quotient-Enriched Hasse Diagrams}\label{subsec:hasse_diagrams}

\texttt{hasse\_\allowbreak{}diagram} iterates Kraft--Procesi subtraction \eqref{eq:kp_subtraction} along solid arrows and merges isomorphic quivers at each Coulomb-branch dimension $d = \dim_{\mathbb{H}}\mathcal{M}_C$ into a \texttt{HasseDiagram} \cite{Cabrera:2018ann,Bourget:2019aer,Grimminger:2020dmg}. Maximal chains from the top leaf to minimal leaves are returned by \texttt{.get\_\allowbreak{}spines()}, while \texttt{.plot()} and \texttt{.to\_\allowbreak{}tikz()} draw the Hasse diagram together with its leaf quivers.

Setting \texttt{quotients=True} (or passing a list of target groups, up to chosen jump and depth bounds) adds dashed quotient arrows \eqref{eq:hk_quotient_rules} to the solid arrows from Kraft--Procesi subtraction. Both transitions can also link the same pair of leaves. Whenever $(Q_u, Q_v)$ admits both a Kraft--Procesi slice and a quotient jump, as in $\UU(1)-[\UU(2)]$ where $Q_0 \to Q_1$ carries both $A_1^{(1)}$ and $\SO(2)$, the edge takes \texttt{style=\allowbreak{}"both"} and appears with both a solid and a dashed arc.

\begin{figure}[t!]
\captionsetup[subfigure]{justification=centering}
\centering
\begin{subfigure}[b]{0.56\textwidth}
\centering
\begin{tikzpicture}[baseline=0,font=\footnotesize]
    \node[draw=black, thick, rounded corners=3pt, fill=cyan!10, inner sep=3pt] (Q0) at (0.0, 6.0) {$Q_{0}\; (d=6)$};
    \node[draw=black, thick, rounded corners=3pt, fill=cyan!10, inner sep=3pt] (Q1) at (0.0, 4.5) {$Q_{1}\; (d=5)$};
    \node[draw=black, thick, rounded corners=3pt, fill=cyan!10, inner sep=3pt] (Q2) at (0.0, 3.0) {$Q_{2}\; (d=4)$};
    \node[draw=black, thick, rounded corners=3pt, fill=cyan!10, inner sep=3pt] (Q3) at (0.0, 1.5) {$Q_{3}\; (d=3)$};
    \node[draw=black, thick, rounded corners=3pt, fill=cyan!10, inner sep=3pt] (Q4) at (0.0, 0.0) {$Q_{4}\; (d=0)$};
    \draw[->, >=stealth, thick] (Q0) -- node[midway, left] {$\scriptstyle A_{3}$} (Q1);
    \draw[->, >=stealth, thick] (Q1) -- node[midway, left] {$\scriptstyle A_{1}^{(1)}$} (Q2);
    \draw[->, >=stealth, thick] (Q2) -- node[midway, left] {$\scriptstyle A_{1}^{(1)}$} (Q3);
    \draw[->, >=stealth, thick] (Q3) -- node[midway, left] {$\scriptstyle A_{3}^{(1)}$} (Q4);
    \node[node, label=below:{$\scriptstyle 1$}] (q0a) at (1.75, 6.0) {};
    \node[node, label=below:{$\scriptstyle 2$}] (q0b) at (2.45, 6.0) {};
    \node[node, label=below:{$\scriptstyle 3$}] (q0c) at (3.15, 6.0) {};
    \node[node, label=below:{$\scriptstyle 1$}] (q0d) at (4.05, 6.0) {};
    \draw (q0a) -- (q0b) -- (q0c);
    \draw (q0c) -- node[midway, above] {$\scriptstyle 4$} (q0d);
    \node[node, label=below:{$\scriptstyle 1$}] (q1a) at (1.75, 4.5) {};
    \node[node, label=below:{$\scriptstyle 2$}] (q1b) at (2.45, 4.5) {};
    \node[node, label=above:{$\scriptstyle 2$}] (q1c) at (3.35, 4.82) {};
    \node[node, label=below:{$\scriptstyle 1$}, fill=orange!65] (q1d) at (3.35, 4.18) {};
    \draw (q1a) -- (q1b);
    \draw (q1b) -- (q1c);
    \draw (q1b) -- (q1d);
    \draw (q1c) -- node[midway, right] {$\scriptstyle 2$} (q1d);
    \node[node, label=below:{$\scriptstyle 1$}] (q2a) at (1.75, 3.0) {};
    \node[node, label=below:{$\scriptstyle 2$}] (q2b) at (2.55, 3.0) {};
    \node[node, label=above:{$\scriptstyle 1$}] (q2c) at (3.45, 3.32) {};
    \node[node, label=below:{$\scriptstyle 1$}, fill=orange!65] (q2d) at (3.45, 2.68) {};
    \draw (q2a) -- (q2b) -- (q2c);
    \draw (q2b) -- node[midway, below] {$\scriptstyle 2$} (q2d);
    \node[node, label=left:{$\scriptstyle 1$}] (q3a) at (2.15, 1.78) {};
    \node[node, label=right:{$\scriptstyle 1$}] (q3b) at (3.05, 1.78) {};
    \node[node, label=right:{$\scriptstyle 1$}, fill=orange!65] (q3c) at (3.05, 1.22) {};
    \node[node, label=left:{$\scriptstyle 1$}] (q3d) at (2.15, 1.22) {};
    \draw (q3a) -- (q3b) -- (q3c) -- (q3d) -- (q3a);
    \node at (2.6, 0.0) {$\varnothing$};
\end{tikzpicture}
\caption{Hasse diagram of $T[\SU(4)]$ with leaf quivers $Q_0, \dots, Q_4$.}
\label{fig:hasse_tsu4}
\end{subfigure}
\hfill
\begin{subfigure}[b]{0.40\textwidth}
\centering
\begin{tikzpicture}[baseline=0,font=\footnotesize]
    \node[draw=black, thick, rounded corners=3pt, fill=cyan!10, inner sep=3pt] (Q0) at (0.0, 4.5) {$Q_{0}\; (d=11)$};
    \node[draw=black, thick, rounded corners=3pt, fill=cyan!10, inner sep=3pt] (Q1) at (0.0, 0.0) {$Q_{1}\; (d=0)$};
    \node[draw=black, thick, rounded corners=3pt, fill=cyan!10, inner sep=3pt] (Q2) at (0.0, 3.0) {$Q_{2}\; (d=8)$};
    \node[draw=black, thick, rounded corners=3pt, fill=cyan!10, inner sep=3pt] (Q3) at (0.0, 1.5) {$Q_{3}\; (d=5)$};
    \draw[->, >=stealth, thick, out=-135, in=135] (Q0.west) to node[midway, left] {$\scriptstyle E_{6}^{(1)}$} (Q1.west);
    \draw[->, >=stealth, thick, dashed] (Q0) -- node[midway, right] {$\scriptstyle \mathrm{SU}(2)$} (Q2);
    \draw[->, >=stealth, thick] (Q2) -- node[midway, right] {$\scriptstyle A_{3}^{(1)}$} (Q3);
    \draw[->, >=stealth, thick] (Q3) -- node[midway, right] {$\scriptstyle A_{5}^{(1)}$} (Q1);
\end{tikzpicture}
\vspace{0.75cm}
\caption{Quotient-enriched Hasse diagram of $E_6^{(1)}$.}
\label{fig:hasse_e6_quot}
\end{subfigure}
\caption{Coulomb-branch Hasse diagrams generated with \texttt{.to\_tikz()} for (a) $T[\SU(4)]$ together with the unframed quiver at each leaf ($\uu(1)$ rebalancing nodes in orange) and (b) $E_6^{(1)}$ with a dashed $\SU(2)$ quotient arrow.}
\label{fig:sec6_hasse}
\end{figure}
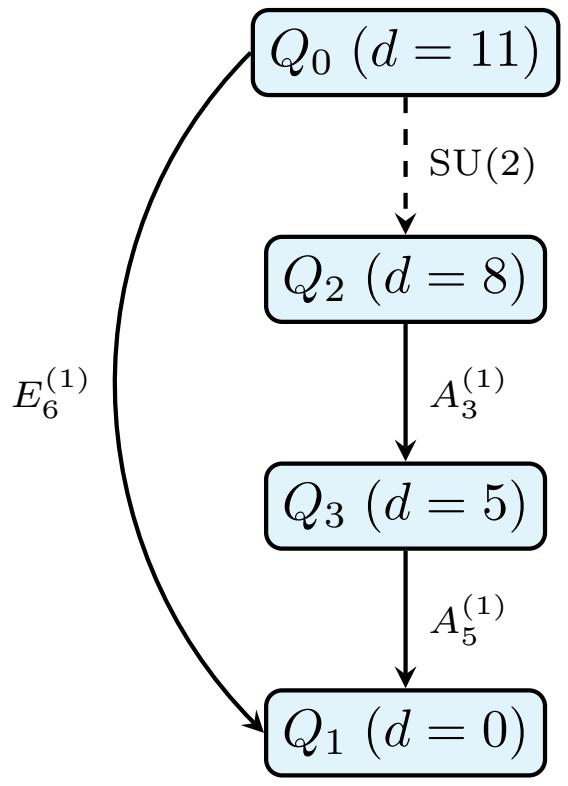

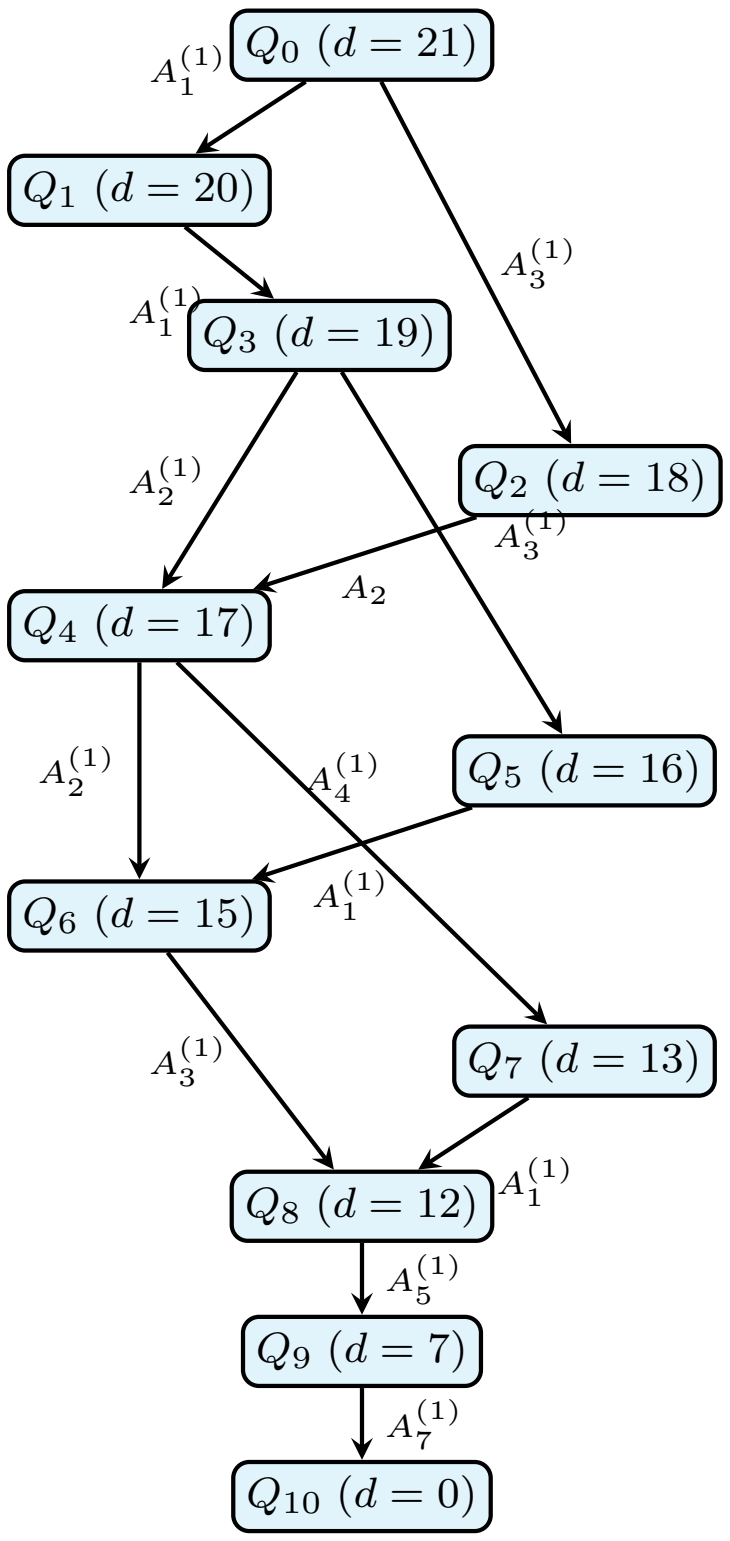
\begin{figure}[t!]
\captionsetup[subfigure]{justification=centering}
\centering
\begin{subfigure}[b]{0.48\textwidth}
\centering
\begin{tikzpicture}[baseline=0,font=\scriptsize,yscale=0.64,xscale=1.28]
    \node[draw=black, thick, rounded corners=3pt, fill=cyan!10, inner sep=2.5pt] (Q0) at (0.0, 15.0) {$Q_{0}\; (d=21)$};
    \node[draw=black, thick, rounded corners=3pt, fill=cyan!10, inner sep=2.5pt] (Q1) at (-1.15, 13.5) {$Q_{1}\; (d=20)$};
    \node[draw=black, thick, rounded corners=3pt, fill=cyan!10, inner sep=2.5pt] (Q2) at (1.18, 10.5) {$Q_{2}\; (d=18)$};
    \node[draw=black, thick, rounded corners=3pt, fill=cyan!10, inner sep=2.5pt] (Q3) at (-0.22, 12.0) {$Q_{3}\; (d=19)$};
    \node[draw=black, thick, rounded corners=3pt, fill=cyan!10, inner sep=2.5pt] (Q4) at (-1.15, 9.0) {$Q_{4}\; (d=17)$};
    \node[draw=black, thick, rounded corners=3pt, fill=cyan!10, inner sep=2.5pt] (Q5) at (1.15, 7.5) {$Q_{5}\; (d=16)$};
    \node[draw=black, thick, rounded corners=3pt, fill=cyan!10, inner sep=2.5pt] (Q6) at (-1.15, 6.0) {$Q_{6}\; (d=15)$};
    \node[draw=black, thick, rounded corners=3pt, fill=cyan!10, inner sep=2.5pt] (Q7) at (1.15, 4.5) {$Q_{7}\; (d=13)$};
    \node[draw=black, thick, rounded corners=3pt, fill=cyan!10, inner sep=2.5pt] (Q8) at (0.0, 3.0) {$Q_{8}\; (d=12)$};
    \node[draw=black, thick, rounded corners=3pt, fill=cyan!10, inner sep=2.5pt] (Q9) at (0.0, 1.5) {$Q_{9}\; (d=7)$};
    \node[draw=black, thick, rounded corners=3pt, fill=cyan!10, inner sep=2.5pt] (Q10) at (0.0, 0.0) {$Q_{10}\; (d=0)$};
    \draw[->, >=stealth, thick] (Q0) -- node[midway, above left] {$\scriptstyle A_{1}^{(1)}$} (Q1);
    \draw[->, >=stealth, thick] (Q0) -- node[midway, right] {$\scriptstyle A_{3}^{(1)}$} (Q2);
    \draw[->, >=stealth, thick] (Q1) -- node[midway, below left] {$\scriptstyle A_{1}^{(1)}$} (Q3);
    \draw[->, >=stealth, thick] (Q2) -- node[midway, below] {$\scriptstyle A_{2}$} (Q4);
    \draw[->, >=stealth, thick] (Q3) -- node[midway, left] {$\scriptstyle A_{2}^{(1)}$} (Q4);
    \draw[->, >=stealth, thick] (Q3) -- node[pos=0.58, above right] {$\scriptstyle A_{3}^{(1)}$} (Q5);
    \draw[->, >=stealth, thick] (Q4) -- node[midway, left] {$\scriptstyle A_{2}^{(1)}$} (Q6);
    \draw[->, >=stealth, thick] (Q4) -- node[pos=0.45, above] {$\scriptstyle A_{4}^{(1)}$} (Q7);
    \draw[->, >=stealth, thick] (Q5) -- node[pos=0.55, below] {$\scriptstyle A_{1}^{(1)}$} (Q6);
    \draw[->, >=stealth, thick] (Q6) -- node[midway, left] {$\scriptstyle A_{3}^{(1)}$} (Q8);
    \draw[->, >=stealth, thick] (Q7) -- node[midway, below right] {$\scriptstyle A_{1}^{(1)}$} (Q8);
    \draw[->, >=stealth, thick] (Q8) -- node[midway, right] {$\scriptstyle A_{5}^{(1)}$} (Q9);
    \draw[->, >=stealth, thick] (Q9) -- node[midway, right] {$\scriptstyle A_{7}^{(1)}$} (Q10);
\end{tikzpicture}
\caption{$\overline{\mathcal{O}}_{[4,2,1,1]} \subset \sl_8$ ($\dim_{\CC}=42$, $11$ leaves).}
\label{fig:hasse_sl8_4211}
\end{subfigure}
\hfill
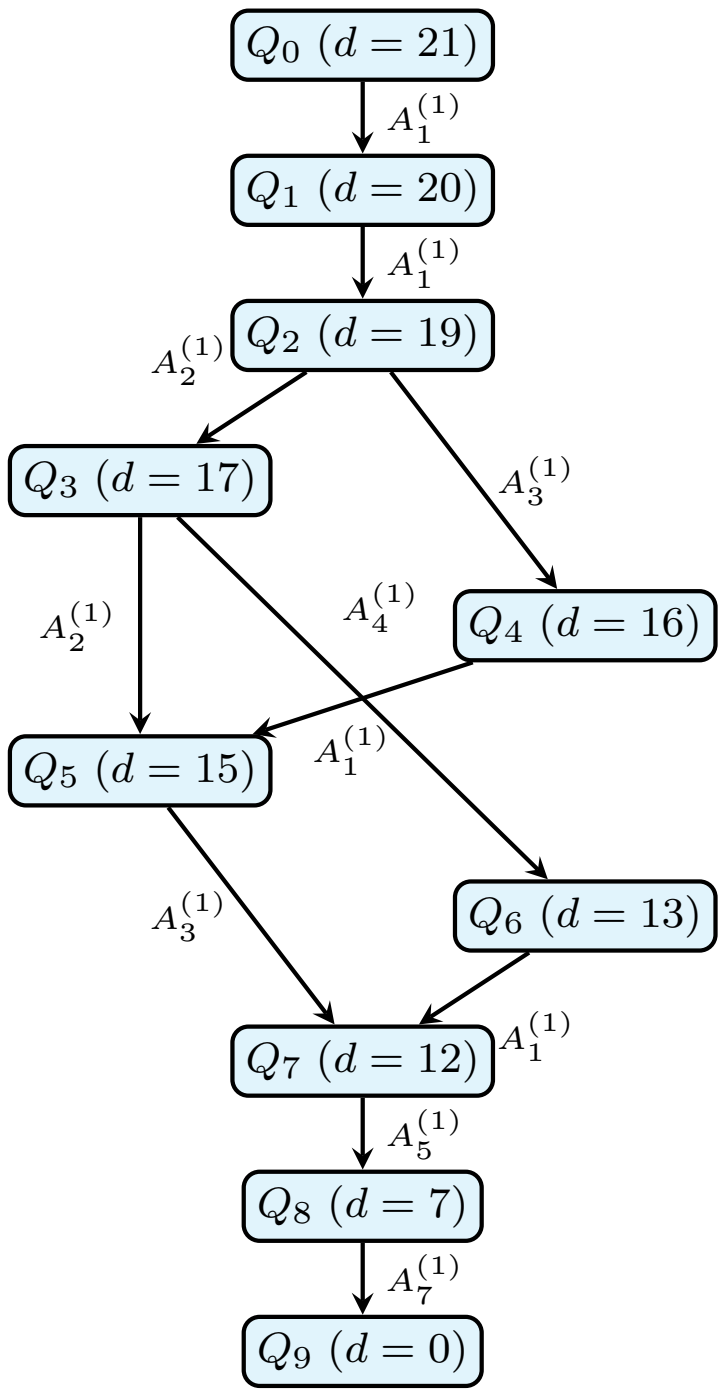
\begin{subfigure}[b]{0.48\textwidth}
\centering
\begin{tikzpicture}[baseline=0,font=\scriptsize,yscale=0.64,xscale=1.28]
    \node[draw=black, thick, rounded corners=3pt, fill=cyan!10, inner sep=2.5pt] (Q0) at (0.0, 13.5) {$Q_{0}\; (d=21)$};
    \node[draw=black, thick, rounded corners=3pt, fill=cyan!10, inner sep=2.5pt] (Q1) at (0.0, 12.0) {$Q_{1}\; (d=20)$};
    \node[draw=black, thick, rounded corners=3pt, fill=cyan!10, inner sep=2.5pt] (Q2) at (0.0, 10.5) {$Q_{2}\; (d=19)$};
    \node[draw=black, thick, rounded corners=3pt, fill=cyan!10, inner sep=2.5pt] (Q3) at (-1.15, 9.0) {$Q_{3}\; (d=17)$};
    \node[draw=black, thick, rounded corners=3pt, fill=cyan!10, inner sep=2.5pt] (Q4) at (1.15, 7.5) {$Q_{4}\; (d=16)$};
    \node[draw=black, thick, rounded corners=3pt, fill=cyan!10, inner sep=2.5pt] (Q5) at (-1.15, 6.0) {$Q_{5}\; (d=15)$};
    \node[draw=black, thick, rounded corners=3pt, fill=cyan!10, inner sep=2.5pt] (Q6) at (1.15, 4.5) {$Q_{6}\; (d=13)$};
    \node[draw=black, thick, rounded corners=3pt, fill=cyan!10, inner sep=2.5pt] (Q7) at (0.0, 3.0) {$Q_{7}\; (d=12)$};
    \node[draw=black, thick, rounded corners=3pt, fill=cyan!10, inner sep=2.5pt] (Q8) at (0.0, 1.5) {$Q_{8}\; (d=7)$};
    \node[draw=black, thick, rounded corners=3pt, fill=cyan!10, inner sep=2.5pt] (Q9) at (0.0, 0.0) {$Q_{9}\; (d=0)$};
    \draw[->, >=stealth, thick] (Q0) -- node[midway, right] {$\scriptstyle A_{1}^{(1)}$} (Q1);
    \draw[->, >=stealth, thick] (Q1) -- node[midway, right] {$\scriptstyle A_{1}^{(1)}$} (Q2);
    \draw[->, >=stealth, thick] (Q2) -- node[midway, above left] {$\scriptstyle A_{2}^{(1)}$} (Q3);
    \draw[->, >=stealth, thick] (Q2) -- node[midway, right] {$\scriptstyle A_{3}^{(1)}$} (Q4);
    \draw[->, >=stealth, thick] (Q3) -- node[midway, left] {$\scriptstyle A_{2}^{(1)}$} (Q5);
    \draw[->, >=stealth, thick] (Q3) -- node[pos=0.38, above right] {$\scriptstyle A_{4}^{(1)}$} (Q6);
    \draw[->, >=stealth, thick] (Q4) -- node[pos=0.55, below] {$\scriptstyle A_{1}^{(1)}$} (Q5);
    \draw[->, >=stealth, thick] (Q5) -- node[midway, left] {$\scriptstyle A_{3}^{(1)}$} (Q7);
    \draw[->, >=stealth, thick] (Q6) -- node[midway, below right] {$\scriptstyle A_{1}^{(1)}$} (Q7);
    \draw[->, >=stealth, thick] (Q7) -- node[midway, right] {$\scriptstyle A_{5}^{(1)}$} (Q8);
    \draw[->, >=stealth, thick] (Q8) -- node[midway, right] {$\scriptstyle A_{7}^{(1)}$} (Q9);
\end{tikzpicture}
\vspace{0.96cm}
\caption{$\overline{\mathcal{O}}_{[3,3,2]} \subset \sl_8$ ($\dim_{\CC}=42$, $10$ leaves).}
\label{fig:hasse_sl8_332}
\end{subfigure}
\caption{Hasse diagrams generated with \texttt{hd.to\_tikz(layout="dimension")} for the nilpotent orbit closures $T_{[1^8]}^{\lambda^T}[\SU(8)]$ in $\sl_8$ of complex dimension $42$ ($d = 21$), distinguishing $\lambda = [4, 2, 1, 1]$ from $\lambda = [3, 3, 2]$ by their leaf stratifications and transverse slices.}
\label{fig:sec6_sl8_posets}
\end{figure}

We show in \Cref{fig:hasse_tsu4} the five-leaf stratification of $\mathcal{M}_C(T[\SU(4)]) = \mathcal{N}_{\sl_4} = \overline{\mathcal{O}}_{[4]}$ together with the unframed quiver at each stratum. By contrast, \Cref{fig:hasse_e6_quot} overlays the dashed $E_6^{(1)} \sslash \SU(2)$ jump of \Cref{fig:quot_e6_su2} onto the $E_6^{(1)}$ trunk. \texttt{hd.identify\_\allowbreak{}nilpotent\_\allowbreak{}orbit(algebra)} matches $2\dim_{\mathbb{H}}\mathcal{M}_C(Q_0)$ against \texttt{NilpotentOrbitCatalog} (\Cref{subsec:nilpotent_orbits}) and compares the orbit-closure Hasse diagrams in \texttt{closure\_\allowbreak{}hasse\_\allowbreak{}diagram} for both classical and exceptional Lie algebras (together with $A_r$ slice labels) whenever equidimensional candidates appear \cite{Kraft:1980bdx,Kraft1982,Spaltenstein:1982,Fu:2016vwp}. Starting at $\sl_8$, the nilpotent orbits $\mathcal{O}_{[4,2,1,1]}$ and $\mathcal{O}_{[3,3,2]}$ share complex dimension $\dim_{\CC} = 42$ ($d = 21$). Dimension-only lookup with \texttt{mq.identify\_\allowbreak{}nilpotent\_\allowbreak{}orbit("A7", 42)} therefore returns both partitions. We resolve this degeneracy by constructing $T_{[1^8]}^{\lambda^T}[\SU(8)]$ for each $\lambda$ \cite{Gaiotto:2008ak,Cremonesi:2014uva} (\Cref{fig:sec6_sl8_posets}). In particular, $\overline{\mathcal{O}}_{[4,2,1,1]}$ stratifies into $11$ leaves, branching at $Q_0\;(d=21)$ into $d = 20$ and $d = 18$ with a Kleinian $A_2$ slice (\Cref{fig:hasse_sl8_4211}). On the other hand, $\overline{\mathcal{O}}_{[3,3,2]}$ has $10$ leaves with no $d = 18$ stratum and descends through $d = 21 \to 20 \to 19$ before branching (\Cref{fig:hasse_sl8_332}).

Let us verify how the Hasse diagram resolves this degeneracy and inspect the quotient-enriched edges in \texttt{MQTools}:
\begin{lstlisting}[style=mqpython]
hd_su4 = mq.hasse_diagram(mq.t_su(4))
print("T[SU(4)] spine   :", " -> ".join(hd_su4.get_spines()["Main KP Branch"]),
      "| orbit:", hd_su4.identify_nilpotent_orbit("A3").labels)
print("A7 dim_C=42 raw  :", mq.identify_nilpotent_orbit("A7", 42).labels)
for lam in ([4, 2, 1, 1], [3, 3, 2]):
    hd_lam = mq.hasse_diagram(mq.t_su([1] * 8, mq.dual_partition(lam)))
    print(f"Poset {str(lam):12s}: {len(hd_lam):2d} leaves ->",
          hd_lam.identify_nilpotent_orbit("A7").labels)
hd_e6_q = mq.hasse_diagram(e6, quotients="SU(2)")
for u, v, d in hd_e6_q.edges:
    print(f"  E6+SU(2) Q{u} -> Q{v}: {d['types'][0]:6s} ({d['style']})")
d_both = mq.Quiver("[2]-(1)").hasse_diagram(quotients=True).edges[0][2]
print("Dual [2]-(1) edge:", d_both["types"], "| style =", d_both["style"])
\end{lstlisting}
\begin{lstlisting}[style=mqoutput]
T[SU(4)] spine   : A3 -> A1^(1) -> A1^(1) -> A3^(1) | orbit: ['[4]']
A7 dim_C=42 raw  : ['[4, 2, 1, 1]', '[3, 3, 2]']
Poset [4, 2, 1, 1]: 11 leaves -> ['[4, 2, 1, 1]']
Poset [3, 3, 2]   : 10 leaves -> ['[3, 3, 2]']
  E6+SU(2) Q0 -> Q1: E6^(1) (solid)
  E6+SU(2) Q0 -> Q2: SU(2)  (dashed)
  E6+SU(2) Q2 -> Q3: A3^(1) (solid)
  E6+SU(2) Q3 -> Q1: A5^(1) (solid)
Dual [2]-(1) edge: ['A1^(1)', 'SO(2)'] | style = both
\end{lstlisting}

\subsection{Fayet--Iliopoulos Deformations and RG Flow Diagrams}\label{subsec:fi_deformations}

Let us now turn to complex FI parameters $\zeta_i$ activated on a subset $\mathcal{A} \subset V_{\text{gauge}}$ of unitary gauge nodes $\UU(N_i)$. Turning on $\zeta_i$ adds $\sum_{i \in \mathcal{A}} \zeta_i \Tr\Phi_i$ to the superpotential (where $\Phi_i$ is the adjoint chiral multiplet inside the $\UU(N_i)$ vector multiplet) and shifts the complex moment-map equations on $\mathcal{M}_H(Q)$ to $\mu_i = \zeta_i \ID_{N_i}$ \cite{vanBeest:2021xyt,Bourget:2023uhe,Giacomelli:2024ycb,Giacomelli:2025zqn}. On an unframed quiver of $\UU(N_i)$ nodes with bifundamental and adjoint matter, summing $\Tr\mu_i$ over all gauge vertices shows that supersymmetric vacua require
\begin{equation}\label{eq:fi_vacuum}
\sum_{i \in \mathcal{A}} \zeta_i N_i = 0 \coma \Delta\dim_{\mathbb{H}}\mathcal{M}_H(Q) = 0 \coma
\end{equation}
so that at least two gauge nodes must carry non-zero FI couplings. The resulting Higgsing drives an RG flow $Q \to Q_{\IR}$ preserving \eqref{eq:moduli_dims}. Each step of \texttt{deform\_\allowbreak{}quiver} subtracts a connected subquiver $T$ of ranks $\bm{t} = (t_i)_{i \in V_T}$ rescaled by an integer multiplicity $m \ge 1$, while the unbroken $\UU(m)$ subgroup rebalances the remaining nodes via
\begin{equation}\label{eq:um_rebalancing}
N_i' = N_i - m\,t_i \coma w_{i,\uu(m)} = \frac{e_i(Q) - e_i(Q \setminus m T)}{m} \in \ZZ_{\ge 0} \fstop
\end{equation}

Unlike in \eqref{eq:kp_subtraction}, $T$ need not be a \texttt{Good} quiver. Generic FI alignments instead select a finite Dynkin quiver $T$ whose endpoints carry negative excess $e_i = -1$ \cite{Bourget:2023uhe,Giacomelli:2024ycb}. Whenever $T$ spans multi-edges of multiplicity $m_{ij}$ or vertices carrying $\ell_i$ adjoint hypermultiplets of unit charge in $Q$, preserving $\dim_{\mathbb{H}}\mathcal{M}_H(Q)$ requires tracking the Kac--Tits loop number \cite{Kac_1980,Crawley-Boevey2001,vanBeest:2021xyt}, defined as
\begin{equation}\label{eq:kac_tits_loops}
\ell_c(\bm{t}) = 1 - \sum_{i \in V_T} (1 - \ell_i)\,t_i^2 + \sum_{\{i,j\} \subset V_T} m_{ij}\,t_i t_j \fstop
\end{equation}
For $m \ge 2$, the $\ell_c(\bm{t})$ neutral meson blocks transform in the adjoint representation of $\UU(m)$ and attach as $\ell_c(\bm{t})$ adjoint loops (\texttt{@adj}) on the $\uu(m)$ rebalancing node. Adjoint multiplets of a $\UU(1)$ rebalancing node ($m = 1$) are instead gauge singlets that decouple from the SCFT and accumulate in \texttt{q.free\_hypers} \cite{vanBeest:2021xyt,Giacomelli:2025zqn}, together with adjoint loops of unit charge on any remaining node whose rank drops from $N_i \ge 2$ to $N_i' = 1$.

In particular, subtracting $m \cdot \fg^{(1)}$ as an FI deformation gives $\ell_c(\bm{a}^\vee) = 1$ in \eqref{eq:kac_tits_loops} and preserves $\dim_{\mathbb{H}}\mathcal{M}_H$, whereas Kraft--Procesi subtraction \eqref{eq:kp_subtraction} omits that loop and changes $\dim_{\mathbb{H}}\mathcal{M}_H$.

\paragraph{Two-Node FI Deformations, Kac--Tits Loops, and Free Hypermultiplets.}
The function \texttt{deform\_\allowbreak{}quiver} solves \eqref{eq:fi_vacuum} for two nodes \texttt{fi\_\allowbreak{}nodes=[u, v]} of ranks $(N_u, N_v)$ with $m = \gcd(N_u, N_v)$. This includes $m \cdot A_\ell$ chains of equal rank and multi-edge tail moves \cite{Giacomelli:2025zqn} together with $(m, 2m)$ $D_\ell$ forks \cite{Giacomelli:2024ycb} and exceptional vectors of coprime ranks \cite{Bourget:2023uhe}. We show five two-node FI flows in \Cref{fig:sec6_fi}:
\begin{enumerate}
    \item Subtracting $m \cdot [(1)\stackrel{3}{=}(1)]$ on $\UU(1)\stackrel{3}{=}\UU(1)$ and $\UU(2)\stackrel{3}{=}\UU(2)$ gives $\ell_c(1, 1) = 1 - 2 + 3 = 2$. At $m = 1$ (\Cref{fig:fi_nab_before}), both gauge nodes vanish and two free hypermultiplets decouple ($\dim_{\mathbb{H}}\mathcal{M}_H = 2$). The non-abelian case $m = 2$ (\Cref{fig:fi_nab_after}) instead leaves a $\UU(2)$ rebalancing node with two adjoint loops, forming $\UU(2)_{2\,\text{adj}}$ at $(\dim_{\mathbb{H}}\mathcal{M}_C, \dim_{\mathbb{H}}\mathcal{M}_H) = (1, 5)$.
    \item On unframed $T[\SU(4)]$ with FI couplings at the two $\UU(1)$ endpoints \texttt{[0, 3]} (\Cref{fig:fi_tsu4_tail}), subtracting the chain $(1)-(1)-(1)\stackrel{4}{=}(1)$ ($\ell_c = 1 - 4 + 6 = 3$ at $m = 1$) reduces $\uu(3) \to \uu(2)$ and attaches a $\uu(1)$ rebalancing node with a triple bond, decoupling $3$ free hypermultiplets at $(\dim_{\mathbb{H}}\mathcal{M}_C, \dim_{\mathbb{H}}\mathcal{M}_H) = (3, 6)$ \cite{Giacomelli:2025zqn}. By contrast, \texttt{mq.t\_su(4).deform("A2")} subtracts $(1)\stackrel{4}{=}(1)$ on \texttt{[2, 3]} and reproduces the graph of \Cref{fig:kp_tsu4_a3} plus $3$ free hypermultiplets. Thus $\dim_{\mathbb{H}}\mathcal{M}_H = 6$ is conserved.
    \item The $(1, 2)$ flow on $E_7^{(1)}$ at \texttt{fi\_\allowbreak{}nodes=[0, 1]} (\Cref{fig:fi_e7_d6}) propagates the VEV down the tail as $\uu(N) \to \uu(N - 2)$ and splits at the trivalent $\uu(4)$ hub. This subtracts a $D_6$ quiver of ranks $(1, 2, 2, 2, 1; 1)$ with $\ell_c = 0$, reaching $D_6^{(1)}$ at $(\dim_{\mathbb{H}}\mathcal{M}_C, \dim_{\mathbb{H}}\mathcal{M}_H) = (9, 1)$ \cite{Giacomelli:2024ycb}.
    \item On $E_8^{(1)}$ at \texttt{fi\_\allowbreak{}nodes=[7, 8]} of coprime ranks $(2, 3)$ (\Cref{fig:fi_e8,fig:fi_a7}), \texttt{Quiver\allowbreak{}Deformer} subtracts the finite-$E_8$ root vector $(1, 2, 3, 4, 5, 3, 2; 3)$ ($\ell_c = 0$, $m = 1$) and bridges the remaining $\uu(1)$ endpoints with a $\uu(1)$ rebalancing node. This gives the eight-node cycle $A_7^{(1)}$ at $(\dim_{\mathbb{H}}\mathcal{M}_C, \dim_{\mathbb{H}}\mathcal{M}_H) = (7, 1)$.
\end{enumerate}

\begin{figure}[t!]
\captionsetup[subfigure]{justification=centering}
\centering
\begin{subfigure}[b]{0.47\textwidth}
\centering
\begin{tikzpicture}[baseline=-0.35cm,font=\footnotesize]
    \node[node, label=below:{$1$}, fill=red!65] (a0) at (0.0, 0.0) {};
    \node[node, label=below:{$1$}, fill=red!65] (a1) at (1.1, 0.0) {};
    \draw (a0) -- node[midway, above] {$3$} (a1);
    \node at (-0.48, -1.0) {$-$};
    \node[node, label=below:{$1$}] (t0) at (0.0, -1.0) {};
    \node[node, label=below:{$1$}] (t1) at (1.1, -1.0) {};
    \draw (t0) -- node[midway, above] {$3$} (t1);
\end{tikzpicture}
$\;\longrightarrow\;$
\begin{tikzpicture}[baseline=-0.1cm,font=\footnotesize]
    \node at (0.0, 0.15) {$\varnothing$};
    \node at (0.0, -0.35) {$\scriptstyle +\,2\text{ free hypers}$};
\end{tikzpicture}
\caption{Abelian $\UU(1)\stackrel{3}{=}\UU(1) \to 2\text{ free hypers}$.}
\label{fig:fi_nab_before}
\end{subfigure}
\hfill
\begin{subfigure}[b]{0.49\textwidth}
\centering
\begin{tikzpicture}[baseline=-0.35cm,font=\footnotesize]
    \node[node, label=below:{$2$}, fill=red!65] (b0) at (0.0, 0.0) {};
    \node[node, label=below:{$2$}, fill=red!65] (b1) at (1.1, 0.0) {};
    \draw (b0) -- node[midway, above] {$3$} (b1);
    \node at (-0.48, -1.0) {$-$};
    \node[node, label=below:{$2$}] (s0) at (0.0, -1.0) {};
    \node[node, label=below:{$2$}] (s1) at (1.1, -1.0) {};
    \draw (s0) -- node[midway, above] {$3$} (s1);
\end{tikzpicture}
$\;\longrightarrow\;$
\begin{tikzpicture}[baseline=-0.1cm,font=\footnotesize]
    \node[node, label=below:{$2$}, fill=orange!65] (r0) at (0.0, -0.15) {};
    \draw (r0) to[out=45, in=135, loop, min distance=5mm] node[above] {$\scriptstyle 2$} (r0);
\end{tikzpicture}
\caption{Non-abelian $\UU(2)\stackrel{3}{=}\UU(2) \to \UU(2)_{2\,\text{adj}}$.}
\label{fig:fi_nab_after}
\end{subfigure}

\vspace{0.32cm}

\begin{subfigure}[b]{0.96\textwidth}
\centering
\begin{tikzpicture}[baseline=-0.35cm,font=\footnotesize]
    \node[node, label=below:{$1$}, fill=red!65] (c0) at (0.0, 0.0) {};
    \node[node, label=below:{$2$}] (c1) at (0.95, 0.0) {};
    \node[node, label=below:{$3$}, fill=green!50] (c2) at (1.90, 0.0) {};
    \node[node, label=below:{$1$}, fill=red!65] (c3) at (3.05, 0.0) {};
    \draw (c0) -- (c1) -- (c2);
    \draw (c2) -- node[midway, above] {$4$} (c3);
    \node at (-0.50, -1.0) {$-$};
    \node[node, label=below:{$1$}] (t0) at (0.0, -1.0) {};
    \node[node, label=below:{$1$}] (t1) at (0.95, -1.0) {};
    \node[node, label=below:{$1$}] (t2) at (1.90, -1.0) {};
    \node[node, label=below:{$1$}] (t3) at (3.05, -1.0) {};
    \draw (t0) -- (t1) -- (t2);
    \draw (t2) -- node[midway, above] {$4$} (t3);
\end{tikzpicture}
$\quad\longrightarrow\quad$
\begin{tikzpicture}[baseline=-0.2cm,font=\footnotesize]
    \node[node, label=below:{$1$}] (d0) at (0.0, 0.0) {};
    \node[node, label=below:{$2$}, fill=green!50] (d1) at (0.95, 0.0) {};
    \node[node, label=below:{$1$}, fill=orange!65] (d2) at (2.10, 0.0) {};
    \draw (d0) -- (d1);
    \draw (d1) -- node[midway, above] {$3$} (d2);
    \node at (1.05, -0.78) {$\scriptstyle +\,3\text{ free hypers}$};
\end{tikzpicture}
\caption{Unframed $T[\SU(4)]$ tail FI deformation at \texttt{fi\_nodes=[0, 3]} ($\dim_{\mathbb{H}}\mathcal{M}_C : 6 \to 3$, $\dim_{\mathbb{H}}\mathcal{M}_H = 6$).}
\label{fig:fi_tsu4_tail}
\end{subfigure}

\vspace{0.32cm}

\begin{subfigure}[b]{0.96\textwidth}
\centering
\begin{tikzpicture}[baseline=-0.2cm,font=\footnotesize]
    \node[node, label=below:{$1$}, fill=red!65] (e0) at (0.0, 0.0) {};
    \node[node, label=below:{$2$}, fill=red!65] (e1) at (0.72, 0.0) {};
    \node[node, label=below:{$3$}] (e2) at (1.44, 0.0) {};
    \node[node, label=below:{$4$}] (e3) at (2.16, 0.0) {};
    \node[node, label=below:{$3$}] (e4) at (2.88, 0.0) {};
    \node[node, label=below:{$2$}, fill=green!50] (e5) at (3.60, 0.0) {};
    \node[node, label=below:{$1$}] (e6) at (4.32, 0.0) {};
    \node[node, label=above:{$2$}] (e7) at (2.16, 0.62) {};
    \draw (e0) -- (e1) -- (e2) -- (e3) -- (e4) -- (e5) -- (e6);
    \draw (e3) -- (e7);
    \node at (-0.48, -1.78) {$-$};
    \node[node, label=below:{$1$}] (f0) at (0.0, -1.78) {};
    \node[node, label=below:{$2$}] (f1) at (0.72, -1.78) {};
    \node[node, label=below:{$2$}] (f2) at (1.44, -1.78) {};
    \node[node, label=below:{$2$}] (f3) at (2.16, -1.78) {};
    \node[node, label=below:{$1$}] (f4) at (2.88, -1.78) {};
    \node[node, label=right:{$1$}] (f5) at (2.16, -1.16) {};
    \draw (f0) -- (f1) -- (f2) -- (f3) -- (f4);
    \draw (f3) -- (f5);
\end{tikzpicture}
$\quad\longrightarrow\quad$
\begin{tikzpicture}[baseline=-0.05cm,font=\footnotesize]
    \node[node, label=below:{$1$}] (g0) at (0.0, 0.0) {};
    \node[node, label=below:{$2$}] (g1) at (0.72, 0.0) {};
    \node[node, label=below:{$2$}] (g2) at (1.44, 0.0) {};
    \node[node, label=below:{$2$}, fill=green!50] (g3) at (2.16, 0.0) {};
    \node[node, label=below:{$1$}] (g4) at (2.88, 0.0) {};
    \node[node, label=above:{$1$}] (g5) at (0.72, 0.62) {};
    \node[node, label=above:{$1$}, fill=orange!65] (g6) at (2.16, 0.62) {};
    \draw (g0) -- (g1) -- (g2) -- (g3) -- (g4);
    \draw (g1) -- (g5);
    \draw (g3) -- (g6);
\end{tikzpicture}
\caption{Unequal-rank $(1, 2)$ FI flow $E_7^{(1)} \to D_6^{(1)}$ at \texttt{fi\_nodes=[0, 1]} ($\dim_{\mathbb{H}}\mathcal{M}_C : 17 \to 9$).}
\label{fig:fi_e7_d6}
\end{subfigure}

\vspace{0.32cm}

\begin{subfigure}[b]{0.56\textwidth}
\centering
\begin{tikzpicture}[baseline=-0.2cm,font=\footnotesize]
    \node[node, label=below:{$1$}, fill=green!50] (h0) at (0.0, 0.0) {};
    \node[node, label=below:{$2$}] (h1) at (0.64, 0.0) {};
    \node[node, label=below:{$3$}] (h2) at (1.28, 0.0) {};
    \node[node, label=below:{$4$}] (h3) at (1.92, 0.0) {};
    \node[node, label=below:{$5$}] (h4) at (2.56, 0.0) {};
    \node[node, label=below:{$6$}] (h5) at (3.20, 0.0) {};
    \node[node, label=below:{$4$}, fill=green!50] (h6) at (3.84, 0.0) {};
    \node[node, label=below:{$2$}, fill=red!65] (h7) at (4.48, 0.0) {};
    \node[node, label=above:{$3$}, fill=red!65] (h8) at (3.20, 0.62) {};
    \draw (h0) -- (h1) -- (h2) -- (h3) -- (h4) -- (h5) -- (h6) -- (h7);
    \draw (h5) -- (h8);
    \node at (0.14, -1.78) {$-$};
    \node[node, label=below:{$1$}] (k1) at (0.64, -1.78) {};
    \node[node, label=below:{$2$}] (k2) at (1.28, -1.78) {};
    \node[node, label=below:{$3$}] (k3) at (1.92, -1.78) {};
    \node[node, label=below:{$4$}] (k4) at (2.56, -1.78) {};
    \node[node, label=below:{$5$}] (k5) at (3.20, -1.78) {};
    \node[node, label=below:{$3$}] (k6) at (3.84, -1.78) {};
    \node[node, label=below:{$2$}] (k7) at (4.48, -1.78) {};
    \node[node, label=right:{$3$}] (k8) at (3.20, -1.16) {};
    \draw (k1) -- (k2) -- (k3) -- (k4) -- (k5) -- (k6) -- (k7);
    \draw (k5) -- (k8);
\end{tikzpicture}
\caption{Coprime $(2, 3)$ FI alignment on $E_8^{(1)}$ (\texttt{[7, 8]}).}
\label{fig:fi_e8}
\end{subfigure}
\hfill
\begin{subfigure}[b]{0.38\textwidth}
\centering
\begin{tikzpicture}[baseline=-0.05cm,font=\footnotesize]
    \node at (-2.15, 0.0) {$\longrightarrow$};
    \node[node, label=above:{$1$}, fill=orange!65] (m0) at (0.0, 0.95) {};
    \node[node, label=above:{$1$}, fill=green!50] (m1) at (0.67, 0.67) {};
    \node[node, label=right:{$1$}] (m2) at (0.95, 0.0) {};
    \node[node, label=right:{$1$}] (m3) at (0.67, -0.67) {};
    \node[node, label=below:{$1$}] (m4) at (0.0, -0.95) {};
    \node[node, label=left:{$1$}] (m5) at (-0.67, -0.67) {};
    \node[node, label=left:{$1$}] (m6) at (-0.95, 0.0) {};
    \node[node, label=above:{$1$}, fill=green!50] (m7) at (-0.67, 0.67) {};
    \draw (m0) -- (m1) -- (m2) -- (m3) -- (m4) -- (m5) -- (m6) -- (m7) -- (m0);
\end{tikzpicture}
\vspace{0.35cm}
\caption{$A_7^{(1)}$ daughter ($\dim_{\mathbb{H}}\mathcal{M}_C = 7$).}
\label{fig:fi_a7}
\end{subfigure}
\caption{Two-node FI deformations \eqref{eq:fi_vacuum}--\eqref{eq:kac_tits_loops}, with FI nodes in red, nodes with positive deficit in green, and $\uu(m)$ rebalancing nodes in orange.}
\label{fig:sec6_fi}
\end{figure}

We compute all five two-node FI deformations of \Cref{fig:sec6_fi} in \texttt{MQTools} as follows:
\begin{lstlisting}[style=mqpython]
q_ab = mq.deform_quiver("(1)=3=(1)", fi_nodes=[0, 1])
q_nab = mq.deform_quiver("(2)=3=(2)", fi_nodes=[0, 1])
q_tsu4_tail = mq.deform_quiver(mq.t_su(4).unframe(), fi_nodes=[0, 3])
q_tsu4_a2 = mq.t_su(4).deform("A2")
e7 = mq.affine_dynkin_quiver("E7")
q_d6 = mq.deform_quiver(e7, fi_nodes=[0, 1])
q_a7 = mq.deform_quiver(e8, fi_nodes=[7, 8])
print("(1)=3=(1) FI      ->", str(q_ab).splitlines()[0],
      "| dims =", (q_ab.dim_cb, q_ab.dim_hb))
print("(2)=3=(2) FI      ->", str(q_nab).splitlines()[0],
      "| dims =", (q_nab.dim_cb, q_nab.dim_hb))
print("T[SU(4)] [0,3] FI ->", str(q_tsu4_tail).splitlines()[0],
      "| dims =", (q_tsu4_tail.dim_cb, q_tsu4_tail.dim_hb))
print("T[SU(4)] -A2 FI   -> free_hypers =", q_tsu4_a2.free_hypers,
      "| dims =", (q_tsu4_a2.dim_cb, q_tsu4_a2.dim_hb))
print("E7^(1) [0,1]->D6^(1):",
      q_d6.is_isomorphic(mq.affine_dynkin_quiver("D6"), False),
      "| dims =", (q_d6.dim_cb, q_d6.dim_hb))
print("E8^(1) [7,8]->A7^(1):",
      q_a7.is_isomorphic(mq.affine_dynkin_quiver("A7"), False),
      "| dims =", (q_a7.dim_cb, q_a7.dim_hb))
\end{lstlisting}
\begin{lstlisting}[style=mqoutput]
(1)=3=(1) FI      -> 2 free hypers | dims = (0, 2)
(2)=3=(2) FI      -> (2)@2 | dims = (1, 5)
T[SU(4)] [0,3] FI -> (1) - (2) === (1) + 3 free hypers | dims = (3, 6)
T[SU(4)] -A2 FI   -> free_hypers = 3 | dims = (5, 6)
E7^(1) [0,1]->D6^(1): True | dims = (9, 1)
E8^(1) [7,8]->A7^(1): True | dims = (7, 1)
\end{lstlisting}

\paragraph{Multi-Node FI Cascades to Star-Shaped Quivers.}
When $|\mathcal{A}| \ge 3$ gauge nodes carry non-zero FI parameters in \eqref{eq:fi_vacuum}, the RG flow factors into successive subtractions in which intermediate rebalancing vertices are held frozen (\texttt{freeze\_\allowbreak{}rebalancing=True}) so that later steps do not attach spurious edges to earlier $\uu(m_k)$ nodes \cite{vanBeest:2021xyt,Giacomelli:2024ycb}, taking the following form:
\begin{equation}\label{eq:multinode_fi_rules}
\begin{aligned}
(k,\, n,\, n+k)\; &: \quad -n\,A_{\ell_1} \;\xrightarrow{\;\text{freeze }\uu(n)\;}\; -k\,A_{\ell_2} \coma \\
2N_b = N_u + N_w\; &: \quad -N_u\,A_3 \;\xrightarrow{\;\text{freeze }\uu(N_u)\;}\; -(N_b - N_u)\,D_\ell \fstop
\end{aligned}
\end{equation}
Let us trace the $(k, n, n+k) = (1, 2, 3)$ decomposition of $E_8^{(1)} \to E_7^{(1)}$ (\texttt{fi\_\allowbreak{}nodes=[0, 2, 7]}) step by step in \Cref{fig:e8_step1,fig:e8_step2} \cite{vanBeest:2021xyt,Giacomelli:2024ycb}. Step~1 (\Cref{fig:e8_step1}) subtracts $2 A_6$ between the active $\UU(3)$ and $\UU(2)$ nodes, producing an intermediate quiver $Q_{\text{mid}}$ whose $\UU(2)$ rebalancing node links the green $\UU(2)$ and $\UU(3)$ vertices (with $\dim_{\mathbb{H}}\mathcal{M}_H(Q_{\text{mid}}) = 2$, so running the half-step by hand requires \texttt{check\_\allowbreak{}hb=False}). In Step~2 (\Cref{fig:e8_step2}), that $\UU(2)$ node is held frozen in cyan while $A_3$ is subtracted between the two red $\UU(1)$ vertices. The $\UU(1)$ rebalancing node then attaches only to the green $\UU(2)$ vertex, restoring $\dim_{\mathbb{H}}\mathcal{M}_H = 1$ on $E_7^{(1)}$.

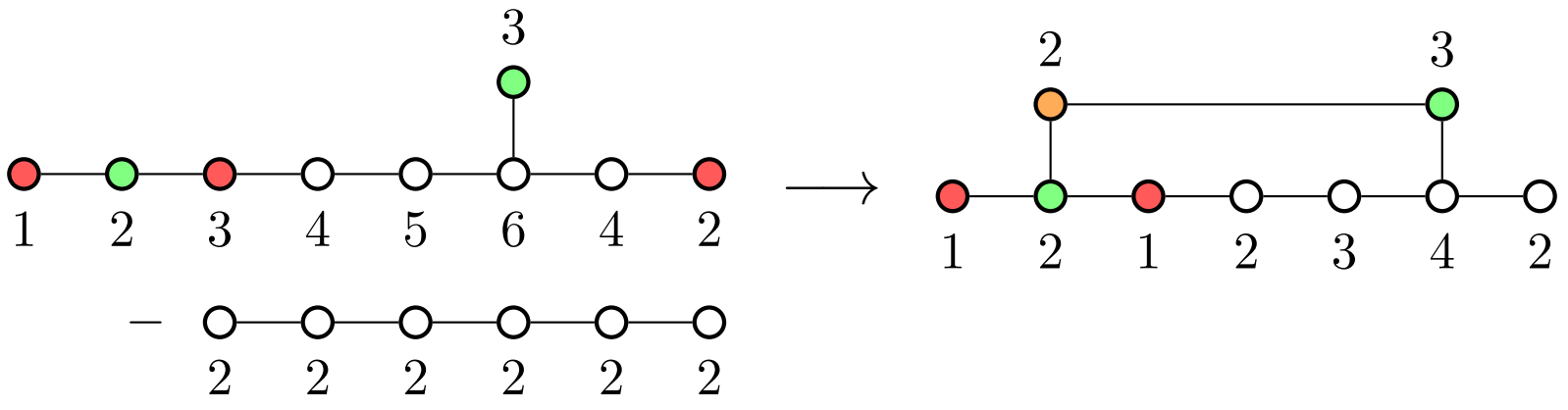
\begin{figure}[t!]
\captionsetup[subfigure]{justification=centering}
\centering
\begin{subfigure}[b]{0.96\textwidth}
\centering
\begin{tikzpicture}[baseline=-0.2cm,font=\footnotesize]
    \node[node, label=below:{$1$}, fill=red!65] (a0) at (0.0, 0.0) {};
    \node[node, label=below:{$2$}, fill=green!50] (a1) at (0.66, 0.0) {};
    \node[node, label=below:{$3$}, fill=red!65] (a2) at (1.32, 0.0) {};
    \node[node, label=below:{$4$}] (a3) at (1.98, 0.0) {};
    \node[node, label=below:{$5$}] (a4) at (2.64, 0.0) {};
    \node[node, label=below:{$6$}] (a5) at (3.30, 0.0) {};
    \node[node, label=below:{$4$}] (a6) at (3.96, 0.0) {};
    \node[node, label=below:{$2$}, fill=red!65] (a7) at (4.62, 0.0) {};
    \node[node, label=above:{$3$}, fill=green!50] (a8) at (3.30, 0.62) {};
    \draw (a0) -- (a1) -- (a2) -- (a3) -- (a4) -- (a5) -- (a6) -- (a7);
    \draw (a5) -- (a8);
    \node at (0.82, -1.0) {$-$};
    \node[node, label=below:{$2$}] (t0) at (1.32, -1.0) {};
    \node[node, label=below:{$2$}] (t1) at (1.98, -1.0) {};
    \node[node, label=below:{$2$}] (t2) at (2.64, -1.0) {};
    \node[node, label=below:{$2$}] (t3) at (3.30, -1.0) {};
    \node[node, label=below:{$2$}] (t4) at (3.96, -1.0) {};
    \node[node, label=below:{$2$}] (t5) at (4.62, -1.0) {};
    \draw (t0) -- (t1) -- (t2) -- (t3) -- (t4) -- (t5);
\end{tikzpicture}
$\;\longrightarrow\;$
\begin{tikzpicture}[baseline=-0.05cm,font=\footnotesize]
    \node[node, label=below:{$1$}, fill=red!65] (b0) at (0.0, 0.0) {};
    \node[node, label=below:{$2$}, fill=green!50] (b1) at (0.66, 0.0) {};
    \node[node, label=below:{$1$}, fill=red!65] (b2) at (1.32, 0.0) {};
    \node[node, label=below:{$2$}] (b3) at (1.98, 0.0) {};
    \node[node, label=below:{$3$}] (b4) at (2.64, 0.0) {};
    \node[node, label=below:{$4$}] (b5) at (3.30, 0.0) {};
    \node[node, label=below:{$2$}] (b6) at (3.96, 0.0) {};
    \node[node, label=above:{$2$}, fill=orange!65] (b7) at (0.66, 0.62) {};
    \node[node, label=above:{$3$}, fill=green!50] (b8) at (3.30, 0.62) {};
    \draw (b0) -- (b1) -- (b2) -- (b3) -- (b4) -- (b5) -- (b6);
    \draw (b5) -- (b8);
    \draw (b1) -- (b7) -- (b8);
\end{tikzpicture}
\caption{Step 1 of $E_8^{(1)} \to E_7^{(1)}$ (\texttt{fi\_nodes=[0, 2, 7]}): subtracting $2A_6$ attaches a $\UU(2)$ rebalancing node in orange ($Q_{\text{mid}}$).}
\label{fig:e8_step1}
\end{subfigure}

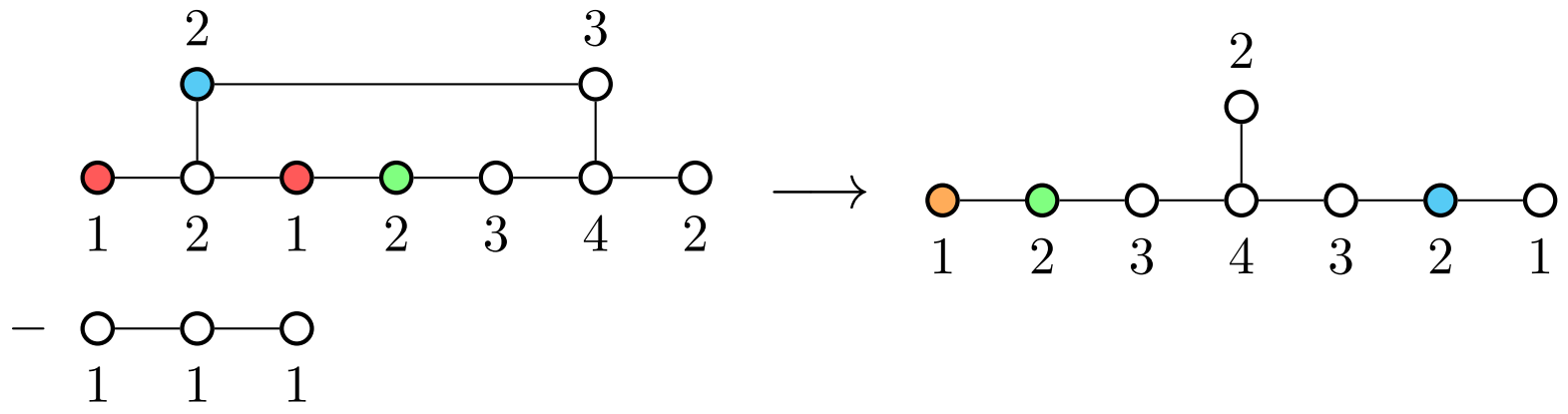
\vspace{0.32cm}

\begin{subfigure}[b]{0.96\textwidth}
\centering
\begin{tikzpicture}[baseline=-0.2cm,font=\footnotesize]
    \node[node, label=below:{$1$}, fill=red!65] (c0) at (0.0, 0.0) {};
    \node[node, label=below:{$2$}] (c1) at (0.66, 0.0) {};
    \node[node, label=below:{$1$}, fill=red!65] (c2) at (1.32, 0.0) {};
    \node[node, label=below:{$2$}, fill=green!50] (c3) at (1.98, 0.0) {};
    \node[node, label=below:{$3$}] (c4) at (2.64, 0.0) {};
    \node[node, label=below:{$4$}] (c5) at (3.30, 0.0) {};
    \node[node, label=below:{$2$}] (c6) at (3.96, 0.0) {};
    \node[node, label=above:{$2$}, fill=cyan!55] (c7) at (0.66, 0.62) {};
    \node[node, label=above:{$3$}] (c8) at (3.30, 0.62) {};
    \draw (c0) -- (c1) -- (c2) -- (c3) -- (c4) -- (c5) -- (c6);
    \draw (c5) -- (c8);
    \draw (c1) -- (c7) -- (c8);
    \node at (-0.46, -1.0) {$-$};
    \node[node, label=below:{$1$}] (s0) at (0.0, -1.0) {};
    \node[node, label=below:{$1$}] (s1) at (0.66, -1.0) {};
    \node[node, label=below:{$1$}] (s2) at (1.32, -1.0) {};
    \draw (s0) -- (s1) -- (s2);
\end{tikzpicture}
$\;\longrightarrow\;$
\begin{tikzpicture}[baseline=-0.05cm,font=\footnotesize]
    \node[node, label=below:{$1$}, fill=orange!65] (d0) at (0.0, 0.0) {};
    \node[node, label=below:{$2$}, fill=green!50] (d1) at (0.66, 0.0) {};
    \node[node, label=below:{$3$}] (d2) at (1.32, 0.0) {};
    \node[node, label=below:{$4$}] (d3) at (1.98, 0.0) {};
    \node[node, label=below:{$3$}] (d4) at (2.64, 0.0) {};
    \node[node, label=below:{$2$}, fill=cyan!55] (d5) at (3.30, 0.0) {};
    \node[node, label=below:{$1$}] (d6) at (3.96, 0.0) {};
    \node[node, label=above:{$2$}] (d7) at (1.98, 0.62) {};
    \draw (d0) -- (d1) -- (d2) -- (d3) -- (d4) -- (d5) -- (d6);
    \draw (d3) -- (d7);
\end{tikzpicture}
\caption{Step 2 (\texttt{freeze\_rebalancing=True}): subtracting $A_3$ with the cyan $\UU(2)$ node frozen reaches $E_7^{(1)}$.}
\label{fig:e8_step2}
\end{subfigure}

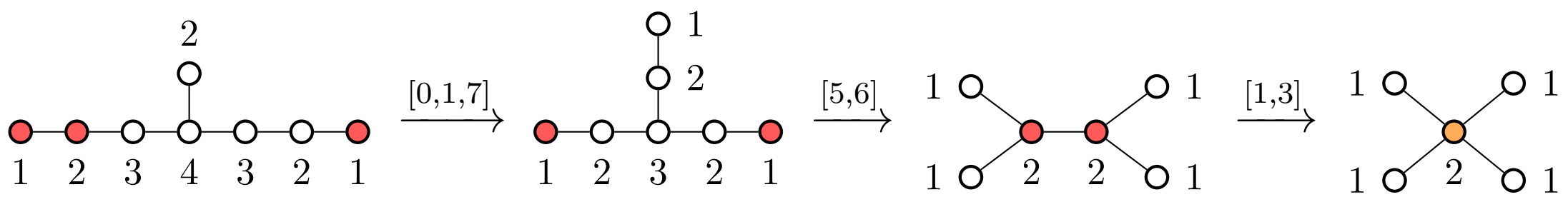
\vspace{0.35cm}

\begin{subfigure}[b]{0.98\textwidth}
\centering
\begin{tikzpicture}[baseline=0.0cm,font=\footnotesize]
    \node[node, label=below:{$1$}, fill=red!65] (e0) at (0.0, 0.0) {};
    \node[node, label=below:{$2$}, fill=red!65] (e1) at (0.52, 0.0) {};
    \node[node, label=below:{$3$}] (e2) at (1.04, 0.0) {};
    \node[node, label=below:{$4$}] (e3) at (1.56, 0.0) {};
    \node[node, label=below:{$3$}] (e4) at (2.08, 0.0) {};
    \node[node, label=below:{$2$}] (e5) at (2.60, 0.0) {};
    \node[node, label=below:{$1$}, fill=red!65] (e6) at (3.12, 0.0) {};
    \node[node, label=above:{$2$}] (e7) at (1.56, 0.54) {};
    \draw (e0) -- (e1) -- (e2) -- (e3) -- (e4) -- (e5) -- (e6);
    \draw (e3) -- (e7);
\end{tikzpicture}
$\xrightarrow{[0,1,7]}$
\begin{tikzpicture}[baseline=0.0cm,font=\footnotesize]
    \node[node, label=below:{$1$}, fill=red!65] (f0) at (0.0, 0.0) {};
    \node[node, label=below:{$2$}] (f1) at (0.52, 0.0) {};
    \node[node, label=below:{$3$}] (f2) at (1.04, 0.0) {};
    \node[node, label=below:{$2$}] (f3) at (1.56, 0.0) {};
    \node[node, label=below:{$1$}, fill=red!65] (f4) at (2.08, 0.0) {};
    \node[node, label=right:{$2$}] (f5) at (1.04, 0.50) {};
    \node[node, label=right:{$1$}] (f6) at (1.04, 1.00) {};
    \draw (f0) -- (f1) -- (f2) -- (f3) -- (f4);
    \draw (f2) -- (f5) -- (f6);
\end{tikzpicture}
$\xrightarrow{[5,6]}$
\begin{tikzpicture}[baseline=0.0cm,font=\footnotesize]
    \node[node, label=left:{$1$}] (g0) at (0.0, 0.42) {};
    \node[node, label=left:{$1$}] (g1) at (0.0, -0.42) {};
    \node[node, label=below:{$2$}, fill=red!65] (g2) at (0.56, 0.0) {};
    \node[node, label=below:{$2$}, fill=red!65] (g3) at (1.16, 0.0) {};
    \node[node, label=right:{$1$}] (g4) at (1.72, 0.42) {};
    \node[node, label=right:{$1$}] (g5) at (1.72, -0.42) {};
    \draw (g0) -- (g2) -- (g1);
    \draw (g2) -- (g3);
    \draw (g4) -- (g3) -- (g5);
\end{tikzpicture}
$\xrightarrow{[1,3]}$
\begin{tikzpicture}[baseline=0.0cm,font=\footnotesize]
    \node[node, label=below:{$2$}, fill=orange!65] (h0) at (0.55, 0.0) {};
    \node[node, label=left:{$1$}] (h1) at (0.0, 0.45) {};
    \node[node, label=left:{$1$}] (h2) at (0.0, -0.45) {};
    \node[node, label=right:{$1$}] (h3) at (1.10, 0.45) {};
    \node[node, label=right:{$1$}] (h4) at (1.10, -0.45) {};
    \draw (h1) -- (h0) -- (h2);
    \draw (h3) -- (h0) -- (h4);
\end{tikzpicture}
\caption{Continuation $E_7^{(1)} \to E_6^{(1)} \to Q_{\text{2-hub}} \to D_4^{(1)}$ at $\dim_{\mathbb{H}}\mathcal{M}_H = 1$ ($\dim_{\mathbb{H}}\mathcal{M}_C : 17 \to 11 \to 7 \to 5$).}
\label{fig:e8_to_d4_chain}
\end{subfigure}
\caption{Multi-node FI cascade \eqref{eq:multinode_fi_rules} from $E_8^{(1)}$ to the four-punctured star quiver $D_4^{(1)}$: (a)--(b) frozen-rebalancing decomposition of $E_8^{(1)} \to E_7^{(1)}$ (with the $\UU(2)$ rebalancing node from Step~1 frozen in cyan) and (c) further three-node and two-node FI steps passing through the non-star quiver $Q_{\text{2-hub}}$.}
\label{fig:sec6_e8_cascade}
\end{figure}

Using \texttt{fi\_\allowbreak{}nodes}, \texttt{deform\_\allowbreak{}quiver} applies \eqref{eq:multinode_fi_rules} without specifying intermediate node maps by hand. Starting from $E_7^{(1)}$ (\Cref{fig:e8_to_d4_chain}), a second three-node flow at \texttt{[0, 1, 7]} reaches $E_6^{(1)}$ ($\dim_{\mathbb{H}}\mathcal{M}_C = 11$), while subtracting $A_5$ between the two $\UU(1)$ leg tips \texttt{[5, 6]} produces the two-hub quiver $Q_{\text{2-hub}}$ ($\dim_{\mathbb{H}}\mathcal{M}_C = 7$). A further $-2A_2$ deformation on the two $\UU(2)$ hubs \texttt{[1, 3]} (or $-A_3$ on opposite $\UU(1)$ leaves) returns to the four-punctured star quiver $D_4^{(1)}$ with partitions $([1, 1]^4)$ at $\dim_{\mathbb{H}}\mathcal{M}_C = 5$. This cascade extends to higher rank $N = 3$ ($\dim_{\mathbb{H}}\mathcal{M}_H = 3$). Applying the same sequence of three-node and two-node FI deformations to the magnetic quiver $Q_{E_8}$ of 6d $E_8$ orbi-instantons ($\dim_{\mathbb{H}}\mathcal{M}_C = 57$) carries it through $Q_{E_7}$ ($d = 33$) and the Sicilian trinion mirror $\mathrm{MQ}(T_4)$ ($d = 21$) into two non-star intermediates ($d = 15, 11$). Its endpoint is a Class $\mathcal{S}$ star quiver of type $A_2$ with five punctures ($d = 9$), consisting of one full puncture $[1^3]$ and four minimal punctures $[2, 1]$ \cite{Benini:2010uu,Giacomelli:2024ycb}:
\begin{lstlisting}[style=mqpython]
a6_ug, a3_ug = mq.Quiver("(1)-(1)-(1)-(1)-(1)-(1)"), mq.Quiver("(1)-(1)-(1)")
q_mid = e8.deform(a6_ug, 2, mapping={i + 2: i for i in range(6)}, check_hb=False)
q_e7_fr = q_mid.deform(
    a3_ug, 1, mapping={0: 0, 1: 1, 2: 2}, check_hb=False, freeze_rebalancing=True
)
r1_chain = [e8]
for fi_s in ([0, 2, 7], [0, 1, 7], [5, 6], [1, 3]):
    r1_chain.append(mq.deform_quiver(r1_chain[-1], fi_nodes=fi_s))
print("Frozen 2-step E8->E7 iso:", q_e7_fr.is_isomorphic(e7, False),
      "| HB =", q_e7_fr.dim_hb, "->", [q.dim_hb for q in r1_chain])
print("HB=1 E8..D4 CB:", [q.dim_cb for q in r1_chain],
      "| star:", [q.is_star_shaped() for q in r1_chain])
print("IR D4^(1) legs:", r1_chain[-1].get_generating_partitions())
q_orbi = mq.star_quiver([[1] * 9, [3, 3, 3], [5, 4]])
n3_cas = [q_orbi]
for fi_s in ((1, 10, 7), (1, 7, 4), (1, 7), (1, 3), (0, 4)):
    n3_cas.append(mq.deform_quiver(n3_cas[-1], fi_nodes=fi_s))
print("N=3 orbi CB   :", [q.dim_cb for q in n3_cas])
print("N=3 star flags:", [q.is_star_shaped() for q in n3_cas])
print("IR 5p Class-S :", n3_cas[-1].get_generating_partitions())
\end{lstlisting}
\begin{lstlisting}[style=mqoutput]
Frozen 2-step E8->E7 iso: True | HB = 1 -> [1, 1, 1, 1, 1]
HB=1 E8..D4 CB: [29, 17, 11, 7, 5] | star: [True, True, True, False, True]
IR D4^(1) legs: [[1, 1], [1, 1], [1, 1], [1, 1]]
N=3 orbi CB   : [57, 33, 21, 15, 11, 9]
N=3 star flags: [True, True, True, False, False, True]
IR 5p Class-S : [[1, 1, 1], [2, 1], [2, 1], [2, 1], [2, 1]]
\end{lstlisting}

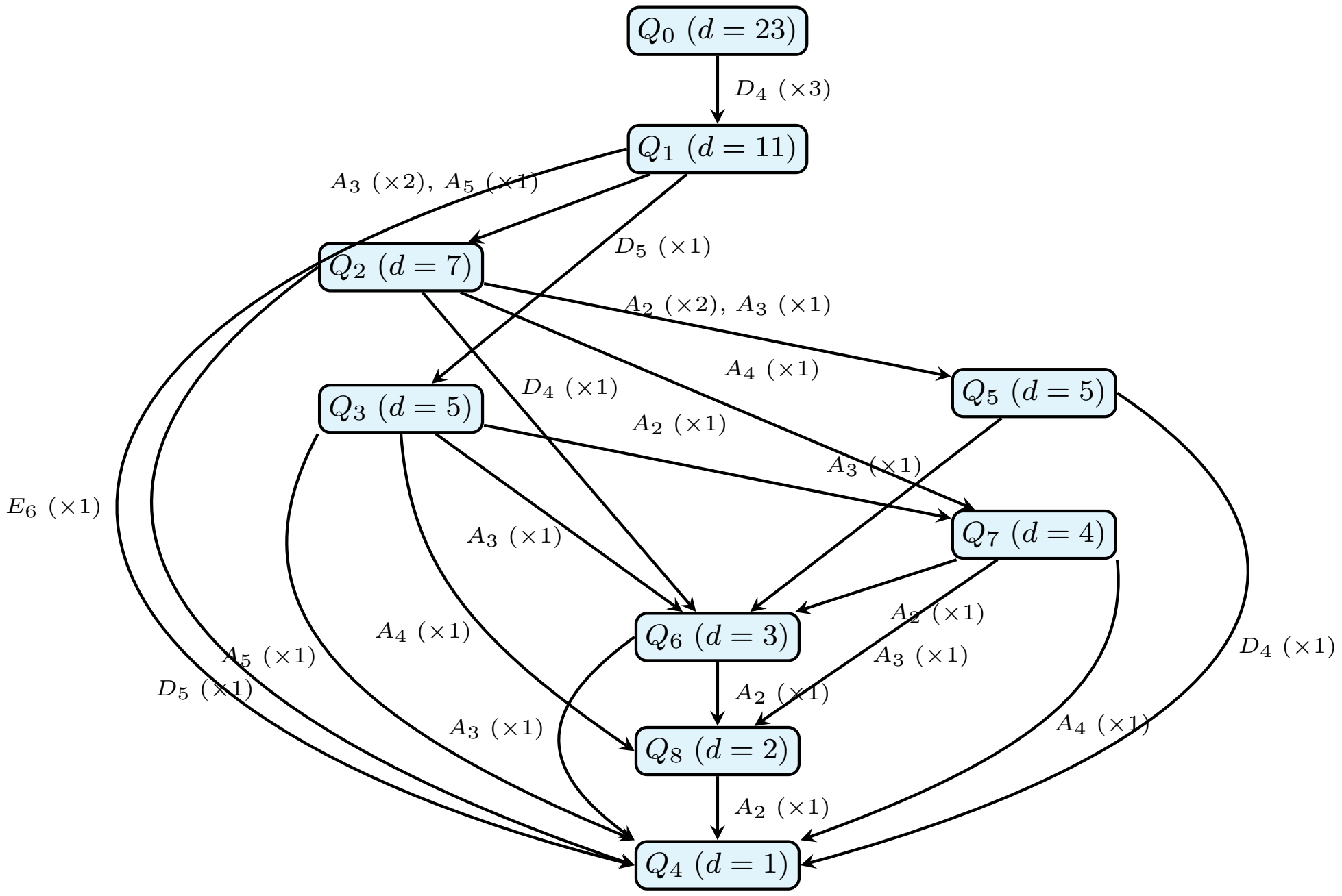
\begin{figure}[t!]
\centering
\begin{tikzpicture}[baseline=0,font=\scriptsize,yscale=0.76,xscale=2.35]
    \node[draw=black, thick, rounded corners=3pt, fill=cyan!10, inner sep=2.5pt] (Q0) at (0.0, 10.6) {$Q_{0}\; (d=23)$};
    \node[draw=black, thick, rounded corners=3pt, fill=cyan!10, inner sep=2.5pt] (Q1) at (0.0, 9.1) {$Q_{1}\; (d=11)$};
    \node[draw=black, thick, rounded corners=3pt, fill=cyan!10, inner sep=2.5pt] (Q2) at (-1.30, 7.6) {$Q_{2}\; (d=7)$};
    \node[draw=black, thick, rounded corners=3pt, fill=cyan!10, inner sep=2.5pt] (Q3) at (-1.30, 5.8) {$Q_{3}\; (d=5)$};
    \node[draw=black, thick, rounded corners=3pt, fill=cyan!10, inner sep=2.5pt] (Q4) at (0.0, 0.0) {$Q_{4}\; (d=1)$};
    \node[draw=black, thick, rounded corners=3pt, fill=cyan!10, inner sep=2.5pt] (Q5) at (1.30, 6.0) {$Q_{5}\; (d=5)$};
    \node[draw=black, thick, rounded corners=3pt, fill=cyan!10, inner sep=2.5pt] (Q6) at (0.0, 2.9) {$Q_{6}\; (d=3)$};
    \node[draw=black, thick, rounded corners=3pt, fill=cyan!10, inner sep=2.5pt] (Q7) at (1.30, 4.2) {$Q_{7}\; (d=4)$};
    \node[draw=black, thick, rounded corners=3pt, fill=cyan!10, inner sep=2.5pt] (Q8) at (0.0, 1.45) {$Q_{8}\; (d=2)$};
    \draw[->, >=stealth, thick] (Q0) -- node[midway, right] {$\scriptstyle D_{4}\; (\times 3)$} (Q1);
    \draw[->, >=stealth, thick] (Q1) -- node[pos=0.52, above left] {$\scriptstyle A_{3}\; (\times 2),\; A_{5}\; (\times 1)$} (Q2);
    \draw[->, >=stealth, thick] (Q1) -- node[pos=0.35, right] {$\scriptstyle D_{5}\; (\times 1)$} (Q3);
    \draw[->, >=stealth, thick, bend right=52] (Q1.west) to node[midway, left] {$\scriptstyle E_{6}\; (\times 1)$} (Q4.west);
    \draw[->, >=stealth, thick] (Q2) -- node[pos=0.52, above] {$\scriptstyle A_{2}\; (\times 2),\; A_{3}\; (\times 1)$} (Q5);
    \draw[->, >=stealth, thick] (Q2) -- node[pos=0.30, right] {$\scriptstyle D_{4}\; (\times 1)$} (Q6);
    \draw[->, >=stealth, thick] (Q2) -- node[pos=0.48, above right] {$\scriptstyle A_{4}\; (\times 1)$} (Q7);
    \draw[->, >=stealth, thick, bend right=34] (Q2.west) to node[pos=0.68, left] {$\scriptstyle D_{5}\; (\times 1)$} (Q4.west);
    \draw[->, >=stealth, thick] (Q3) -- node[pos=0.28, above right] {$\scriptstyle A_{2}\; (\times 1)$} (Q7);
    \draw[->, >=stealth, thick] (Q3) -- node[pos=0.58, left] {$\scriptstyle A_{3}\; (\times 1)$} (Q6);
    \draw[->, >=stealth, thick, bend right=12] (Q3.south) to node[pos=0.62, left] {$\scriptstyle A_{4}\; (\times 1)$} (Q8.west);
    \draw[->, >=stealth, thick, bend right=24] (Q3.south west) to node[pos=0.52, left] {$\scriptstyle A_{5}\; (\times 1)$} (Q4.north west);
    \draw[->, >=stealth, thick] (Q5) -- node[pos=0.25, left] {$\scriptstyle A_{3}\; (\times 1)$} (Q6);
    \draw[->, >=stealth, thick, bend left=38] (Q5.east) to node[midway, right] {$\scriptstyle D_{4}\; (\times 1)$} (Q4.east);
    \draw[->, >=stealth, thick] (Q6) -- node[midway, right] {$\scriptstyle A_{2}\; (\times 1)$} (Q8);
    \draw[->, >=stealth, thick, bend right=24] (Q6.west) to node[pos=0.45, left] {$\scriptstyle A_{3}\; (\times 1)$} (Q4.north west);
    \draw[->, >=stealth, thick] (Q7) -- node[pos=0.52, below right] {$\scriptstyle A_{2}\; (\times 1)$} (Q6);
    \draw[->, >=stealth, thick] (Q7) -- node[pos=0.58, right] {$\scriptstyle A_{3}\; (\times 1)$} (Q8);
    \draw[->, >=stealth, thick, bend left=22] (Q7.south east) to node[pos=0.55, right] {$\scriptstyle A_{4}\; (\times 1)$} (Q4.north east);
    \draw[->, >=stealth, thick] (Q8) -- node[midway, right] {$\scriptstyle A_{2}\; (\times 1)$} (Q4);
\end{tikzpicture}
\caption{\texttt{DeformerDiagram} of $2 \cdot E_6^{(1)}$ ($\dim_{\mathbb{H}}\mathcal{M}_H = 1$ on all $9$ theories, stratified by $d = \dim_{\mathbb{H}}\mathcal{M}_C$), generated with \texttt{dd\_e6.to\_tikz(layout="dimension")}.}
\label{fig:sec6_dd_2e6}
\end{figure}

\paragraph{Cyclic Multiple Vacua and RG-Flow Diagrams.}
On quivers with cycles, chordless paths between the FI nodes can produce distinct vacua at the same $\dim_{\mathbb{H}}\mathcal{M}_H$. Setting \texttt{return\_\allowbreak{}all=True} collects all such branches. For instance, $2 \cdot A_4^{(1)}$ at $[0, 2]$ admits $-2A_3$ along the short arc and $-2A_4$ along the long arc, giving two vacua at $(\dim_{\mathbb{H}}\mathcal{M}_C, \dim_{\mathbb{H}}\mathcal{M}_H) = (5, 1)$ and $(3, 1)$. When the FI nodes are not fixed in advance, \texttt{available\_\allowbreak{}deformations} (with \texttt{unit\_\allowbreak{}ranks=True} including unit-rank $D_\ell$ and $E_\ell$ quivers such as $D_4^{(1)} \to A_2^{(1)}$) and \texttt{deformation\_\allowbreak{}diagram} scan rescaled Dynkin quivers $m \cdot T$ to construct the RG-flow diagram of \texttt{Good} quivers that remain connected with $\Delta\dim_{\mathbb{H}}\mathcal{M}_H = 0$. For $2 \cdot E_6^{(1)}$ ($\dim_{\mathbb{H}}\mathcal{M}_C = 23$, $\dim_{\mathbb{H}}\mathcal{M}_H = 1$), this diagram contains $9$ theories and $20$ transitions converging onto the unique fixed point $Q_4 = A_1^{(1)}$ (\Cref{fig:sec6_dd_2e6}):
\begin{lstlisting}[style=mqpython]
vac_a4 = mq.deform_quiver(
    mq.affine_dynkin_quiver("A4", k=2), fi_nodes=[0, 2], return_all=True
)
d4_u = mq.affine_dynkin_quiver("D4").deform("D4", unit_ranks=True)
dd_e6 = mq.deformation_diagram(mq.affine_dynkin_quiver("E6", k=2))
hb_vals = {q.dim_hb for q in dd_e6.theories.values()}
print("2*A4^(1) [0,2] vacua :", [(v.dim_cb, v.dim_hb) for v in vac_a4],
      "| D4->A2^(1):", d4_u.is_isomorphic(mq.affine_dynkin_quiver("A2"), False))
print(f"2*E6^(1) DeformerDiag: {len(dd_e6)} theories, {len(dd_e6.edges)} edges, "
      f"HB={hb_vals}, sink={dd_e6.get_minimal_theories()}")
\end{lstlisting}
\begin{lstlisting}[style=mqoutput]
2*A4^(1) [0,2] vacua : [(5, 1), (3, 1)] | D4->A2^(1): True
2*E6^(1) DeformerDiag: 9 theories, 20 edges, HB={1}, sink=[4]
\end{lstlisting}

We can also save Hasse and RG-flow diagrams (\texttt{HasseDiagram} and \texttt{DeformerDiagram}) on disk. In particular, \texttt{.save()} writes either diagram to a \texttt{.mqdb} archive (\Cref{sec:databases_classification}), while \texttt{mq.load()} restores all leaf quivers and transition labels. Further examples covering scans over induced subquivers and four-node FI cascades, as well as spine galleries for higher-rank orbits, can be found in \href{https://www.amininno.com/mqtools/guides/12_quiver_subtractions/}{Guide~12} and \href{https://www.amininno.com/mqtools/guides/13_hasse_diagrams/}{Guide~13} (see also tutorials~12--13 and~17).

\section{Quiver Catalogs and \texorpdfstring{\texttt{.mqdb}}{.mqdb} Archives}\label{sec:databases_classification}

\subsection{The \texorpdfstring{\texttt{.mqdb}}{.mqdb} Archive Format and \texorpdfstring{\texttt{QuiverDatabase}}{QuiverDatabase} Catalogs}\label{subsec:mqdb_format}

Let us first describe how collections of quivers are stored on disk. In \texttt{mqtools.io}, \texttt{save} and \texttt{load} write and read archives (\texttt{.mqdb}) in compressed JSON that reconstruct every quiver $Q$ (including edge multiplicities, gauge or flavor groups, and \texttt{hs\_\allowbreak{}kwargs}) from its algebraic data without running code. Finite groups and Kac automorphisms, together with their lifting obstructions, are restored on loading. Nilpotent orbits and Hasse or RG-flow diagrams are preserved on the same footing as Hilbert series with integer or half-integer powers of $t$, keeping rational coefficients symbolic without numerical rounding and independent of the Python version.

Let us turn to catalogs of theories. Inside a \texttt{Quiver\allowbreak{}Database}, each \texttt{Quiver\allowbreak{}Record} pairs a quiver $Q$ with its Hilbert series or Hasse diagram, while also storing plethystic logarithms and HWG expansions together with symmetry labels and arXiv references. We can retrieve entries by integer position or record ID and filter them by vertex algebra (gauge or flavor) or by user-supplied conditions, whereas \texttt{.unique()} removes isomorphic duplicates while accounting for stored options. Records can also be written to JSON, CSV tables, or Pandas DataFrames.\footnote{The catalog of $1{,}639$ quivers converted from \texttt{QuiverLab} \cite{Zhong:2026yrv} is distributed in the repository as \texttt{mqtools\_database\_v1.mqdb} and queried below.}

Let us illustrate this layout on a \texttt{QuiverDatabase} with three entries, containing $T[\SU(3)]$ \cite{Gaiotto:2008ak} and $\SO(2)-[\USp(4)]$ with \texttt{half\_\allowbreak{}integer=True} magnetic fluxes in \texttt{hs\_\allowbreak{}kwargs} \cite{Bourget:2020xdz}, together with $D_4^{(1)}$ wreathed by $S_3$, which realizes $\overline{\mathcal{O}}_{\text{subreg}}(\fg_2)$ \cite{Hanany:2018dvd,Bourget:2020bxh}. Reloading the archive preserves every series and \texttt{compute\_\allowbreak{}hs} option:
\begin{lstlisting}[style=mqpython]
q_tsu3 = mq.t_su(3)
cb_ref = q_tsu3.coulomb_hs(order=3, refined=True)
q_os = mq.Quiver(
    ["SO(2)", "[USp(4)]"], [(0, 1, 1)], hs_kwargs={"half_integer": True}
)
q_d4 = mq.affine_dynkin_quiver("D4")
q_d4.hs_kwargs = {"group": "S3"}

db = mq.QuiverDatabase(metadata={"title": "Reference Moduli Catalog"})
db.add(
    q_tsu3, id="tsu3", label="T[SU(3)]",
    coulomb_hs=cb_ref.unrefine(), higgs_hs=q_tsu3.higgs_hs(order=3),
    hwg=cb_ref.to_hwg("A2", ["m1", "m2"]),
    hasse_diagram=mq.hasse_diagram(q_tsu3),
    algebra="A2", manifest_algebra="A2", order=3,
    arxiv="0807.3720", category="nilpotent_orbit",
)
db.add(
    q_os, id="so2_usp4", label="SO(2)-[USp(4)]",
    coulomb_hs=q_os.coulomb_hs(order=2), higgs_hs=q_os.higgs_hs(order=2),
    algebra="A1", manifest_algebra="U1", order=2,
    arxiv="2007.04667", category="orthosymplectic",
)
db.add(
    q_d4, id="d4_s3", label="D4^(1) / S3",
    wreathed_hs=q_d4.wreathed_hs(order=2), algebra="G2", order=2,
    arxiv="2005.05273", category="wreathed_affine",
)
mq.save(db, "catalog.mqdb")
reloaded = mq.load("catalog.mqdb")
print("SO filter :", reloaded.filter(algebra="SO").ids())
print("hs_kwargs :", reloaded[1].quiver.hs_kwargs,
      "| recomputed CB:", reloaded[1].compute_hs(order=2))
print(reloaded.summary())
\end{lstlisting}
\begin{lstlisting}[style=mqoutput]
SO filter : ['so2_usp4']
hs_kwargs : {'half_integer': True} | recomputed CB: 1 + 3*t + 5*t**2
QuiverDatabase (3 records)
--------------------------------------------------------------------------------
   #  ID                                Label                       Order  Status
--------------------------------------------------------------------------------
   0  tsu3                              T[SU(3)]                        3  OK    
   1  so2_usp4                          SO(2)-[USp(4)]                  2  OK    
   2  d4_s3                             D4^(1) / S3                     2  OK    
\end{lstlisting}

In the same way, \texttt{mq.load} reads \texttt{mqtools\_\allowbreak{}database\_\allowbreak{}v1.mqdb} ($1{,}639$ quivers converted from \cite{Zhong:2026yrv}), allowing us to filter entries by arXiv identifier or vertex algebra and compare stored series against \texttt{compute\_\allowbreak{}hs}. Let us check the entry for $G_2 - [\UU(4)]$ from \cite{Cremonesi:2013lqa}:
\begin{lstlisting}[style=mqpython]
lit_db = mq.load("mqtools_database_v1.mqdb")
rec_g2 = lit_db["2013-21__n_4"]
print(f"Loaded: {len(lit_db)} | 1309.2657: {len(lit_db.filter(arxiv='1309.2657'))}"
      f" | G2: {len(lit_db.filter(algebra='G2'))}")
print(f"{rec_g2.id}: {str(rec_g2.quiver).splitlines()[0]}"
      f" | stored t<=4: {rec_g2.hilbert_series.truncate(4)}")
print("Recomputed CB :", rec_g2.compute_hs(order=4))
\end{lstlisting}
\begin{lstlisting}[style=mqoutput]
Loaded: 1639 | 1309.2657: 127 | G2: 6
2013-21__n_4: (G2) - [U(4)] | stored t<=4: 1 + 2*t**2 + t**3 + 4*t**4
Recomputed CB : 1 + 2*t**2 + t**3 + 4*t**4
\end{lstlisting}

\subsection{Built-In Quiver Catalogs and Database Construction}\label{subsec:catalogs_connected}

Scans and machine-learning studies on moduli spaces require ensembles of non-isomorphic quivers filtered by node balance (\Cref{subsec:balance_automorphisms}) and by bounds on $\dim_{\mathbb{H}}\mathcal{M}_C$ or $\dim_{\mathbb{H}}\mathcal{M}_H$. \texttt{MQTools} organizes them into four groups:
\begin{enumerate}
    \item \textit{Dynkin and quotient families}: \texttt{dynkin\_\allowbreak{}quivers} and \texttt{affine\_\allowbreak{}dynkin\_\allowbreak{}quivers}, together with \texttt{quotient\_\allowbreak{}quivers}, collect the Dynkin quivers (finite or untwisted) and quotient legs used in \Cref{sec:subtractions_hasse}. Each family accepts bounds on rank or dimension and indexing by Cartan label.
    \item \textit{Graph-shape checks}: \texttt{is\_\allowbreak{}star\_\allowbreak{}shaped(q)} tests whether $Q$ is a simply-laced tree with at most one vertex of degree $\ge 3$. For stars without framing, \texttt{is\_\allowbreak{}e\_\allowbreak{}shaped(q, algebra)} checks whether the leg lengths match $[1, 2, 2]$ for $E_6$ or $[1, 2, k]$ ($k = 3, 4$) for $E_7$ and $E_8$. Finally, \texttt{is\_\allowbreak{}scaled\_\allowbreak{}affine(q)} detects multiples of affine Dynkin quivers. More precisely, it checks whether a unitary quiver without flavor nodes satisfies $\gcd_v N_v > 1$ and reduces upon division by $\gcd_v N_v$ to $\fg^{(1)}$ \cite{Cremonesi:2014xha}.
    \item \textit{Star catalogs for Class $\mathcal{S}$ and orbi-instantons}: \texttt{star\_\allowbreak{}quiver\_\allowbreak{}database} glues $k$ puncture tails $T_{\rho^{(a)}}[G]$ according to \eqref{eq:star_gluing} (\Cref{sec:lie_algebras}) onto a central hub of rank $N$ for Class $\mathcal{S}$ fixtures at genus zero \cite{Benini:2010uu,Cremonesi:2014vla}. Its specializations \texttt{e7\_\allowbreak{}quiver\_\allowbreak{}database} and \texttt{e8\_\allowbreak{}quiver\_\allowbreak{}database} with three tails generate unitary extensions of $E_7^{(1)}$ and $E_8^{(1)}$ of leg lengths $(1, \ge 3, \ge 3)$ and $(1, 2, \ge 5)$, which describe compactifications of 6d orbi-instantons and their mass deformations to 4d \cite{Mekareeya:2017jgc,Giacomelli:2024ycb}. All three functions accept unitary or orthosymplectic hubs (including choices of global form and discrete theta angle) together with dimension bounds and filtering for \texttt{Good} quivers.
    \item \textit{Multigraph and unitary catalogs}: \texttt{generate\_\allowbreak{}connected\_\allowbreak{}multigraphs} enumerates all connected multigraphs without self-loops on $n \ge 1$ vertices up to isomorphism, with bond multiplicities $A_{vw} \in \{0, 1, \dots, w_{\max}\}$, by augmentation \cite{McKay:1998} under bounds on the bond count and cycle rank $b_1 = |E_{\text{simple}}| - n + 1$. On each graph, \texttt{connected\_\allowbreak{}quiver\_\allowbreak{}database} assigns unitary gauge ranks and flavor leaves of degree $1$ up to $r_{\max}$ modulo automorphisms, with options to allow ugly nodes or exclude scaled-affine diagrams under bounds on the branch dimensions. Before scanning over the rank assignments, requiring $N_{f,v} - 2N_v \ge e_{\min}$ at every vertex $v$ without flavors tightens its upper bound $U_v$ through
    \begin{equation}\label{eq:rank_tightening}
    U_v \leftarrow \min\!\left(U_v,\, \left\lfloor \frac{1}{2}\!\left(\sum_{w \neq v} A_{vw} U_w - e_{\min}\right) \right\rfloor\right) \coma
    \end{equation}
with $U_v$ initialized to $r_{\max}$ and $e_{\min} = 0$ ($e_{\min} = -1$ when \texttt{include\_\allowbreak{}ugly=True}). Graphs where any $U_v$ drops below $1$ are discarded. The remaining quivers are then checked for collective monopoles with $\Delta = 1/2$ (\Cref{subsec:balance_automorphisms}).
\end{enumerate}

Note that one can combine these functions with \texttt{QuiverDatabase} to build \texttt{.mqdb} archives.

In the listing below, we count the $23$ unlabeled trees on $n = 8$ vertices, which give $16$ \texttt{Good} quivers of $\UU(N_v)$ nodes without framing at $r_{\max} = 3$, together with the framed multigraphs on $n = 4$ vertices with $w_{\max} = 2$ and $b_1 \le 1$ ($197$ quivers at $r_{\max} = 2$). We next save all entries at $n = 4$ from \texttt{connected\_\allowbreak{}quiver\_\allowbreak{}database} with $r_{\max} = 2$ and $\dim_{\mathbb{H}}\mathcal{M}_C \le 4$. In particular, entry \texttt{conn4\_\allowbreak{}07} recovers the balanced quiver $\UU(1) - \UU(2)([\UU(2)]) - \UU(1)$ of \Cref{fig:tsu4_1111_22} with $(\dim_{\mathbb{H}}\mathcal{M}_C, \dim_{\mathbb{H}}\mathcal{M}_H) = (4, 2)$, whose refined series (\Cref{sec:hilbert_series}) and \texttt{.to\_\allowbreak{}hwg} (\Cref{sec:symmetry_hwg}) give
\begin{equation}\label{eq:conn_4f_7_hwgs}
\begin{aligned}
\text{HWG}_{\mathcal{M}_C}(t; m_1, m_2, m_3) &= \PE\!\left[m_1 m_3 t + m_2^2 t^2\right] \coma \\
\text{HWG}_{\mathcal{M}_H}(t; \mu) &= \PE\!\left[\mu^2 t + (\mu^2 + 1) t^2 + \mu^2 t^3 - \mu^4 t^6\right] \coma
\end{aligned}
\end{equation}
where $(m_1, m_2, m_3)$ and $\mu$ are fugacities for the fundamental weights of $A_3$ and $A_1$, reproducing $\overline{\mathcal{O}}_{[2^2]} \subset \sl_4$ on $\mathcal{M}_C$ and the dual Slodowy slice $\mathcal{S}_{[2^2]}^{[4]}$ on $\mathcal{M}_H$ \cite{Hanany:2016gbz,Cabrera:2018ldc}:
\begin{lstlisting}[style=mqpython]
trees_8 = mq.generate_connected_multigraphs(8, max_edges=1, max_loops=0)
good_8 = mq.connected_quiver_database(8, max_rank=3, max_edges=1, max_loops=0)
multi_4 = mq.connected_quiver_database(
    4, max_rank=2, max_edges=2, max_loops=1, with_flavors=True
)
conn_4f = mq.connected_quiver_database(
    4, max_rank=2, with_flavors=True, max_cb=4
)
conn_db = mq.QuiverDatabase(metadata={"source": "connected_n4_r2"})
for i, q in enumerate(conn_4f):
    cb_r = q.coulomb_hs(order=2, refined=True)
    m = cb_r.identify_algebra(warn=False)
    alg = m["algebra"] if m else None
    conn_db.add(
        q, id=f"conn4_{i:02d}", coulomb_hs=cb_r.unrefine(),
        higgs_hs=q.higgs_hs(order=2), hs_refined=cb_r,
        algebra=alg, order=2, category="connected_unitary",
    )
mq.save(conn_db, "conn_n4.mqdb")
conn_rel = mq.load("conn_n4.mqdb")
q7 = conn_rel["conn4_07"].quiver
cb7 = q7.coulomb_hs(order=4, refined=True)
hb7 = q7.higgs_hs(order=6, refined=True)
print(f"n=8 trees: {len(trees_8)} -> {len(good_8)} Good | "
      f"n=4 (w<=2, b1<=1): {multi_4.count()} | saved: {len(conn_rel)}")
print("conn4_07 :", str(q7).splitlines()[0],
      "| alg_CB =", conn_rel["conn4_07"].algebra)
print("CB HWG PL:", cb7.to_hwg("A3", ["m1", "m2", "m3"]).pl())
print("HB HWG PL:", hb7.to_hwg("A1", ["mu"]).pl())
\end{lstlisting}
\begin{lstlisting}[style=mqoutput]
n=8 trees: 23 -> 16 Good | n=4 (w<=2, b1<=1): 197 | saved: 10
conn4_07 : (1) - (2)([U(2)]) - (1) | alg_CB = A3
CB HWG PL: m1*m3*t + m2**2*t**2
HB HWG PL: mu**2*t + (mu**2 + 1)*t**2 + mu**2*t**3 - mu**4*t**6
\end{lstlisting}

Let us next build a catalog of star-shaped quivers. Along a \texttt{Good} unitary leg $\UU(N_0) - \UU(N_1) - \cdots - \UU(N_m)$ without flavor nodes, the balance conditions $2N_j \le N_{j-1} + N_{j+1}$ impose rank convexity $N_0 - N_1 \ge N_1 - N_2 \ge \cdots \ge N_m \ge 1$. Every balanced star of unitary nodes without framing therefore describes a Class $\mathcal{S}$ theory at genus zero, whose puncture partitions $\rho^{(a)} \vdash N_0$ are returned by \texttt{get\_\allowbreak{}generating\_\allowbreak{}partitions()}. When flavor framing is present, \texttt{Quiver.star} also constructs star quivers outside this family, arising either from $T_\rho^\sigma$ tails with non-trivial $\sigma$ or from non-monotonic gauge ranks (unitary or orthosymplectic) stabilized by fundamental hypermultiplets. Here, we combine both families at central rank $N = 3$ in one catalog. The catalog collects Class $\mathcal{S}$ stars from \texttt{star\_\allowbreak{}quiver\_\allowbreak{}database} and wreathings of $E_6^{(1)}$ by non-trivial subgroups \cite{Bourget:2020bxh,Arias-Tamargo:2026rrf}, as well as framed stars and a copy of $E_6^{(1)}$. Applying \texttt{db.unique()} removes the duplicate of $E_6^{(1)}$ before writing the catalog to disk:
\begin{lstlisting}[style=mqpython]
star_db = mq.QuiverDatabase(metadata={"source": "custom_stars"})
for k in (3, 4):
    for q in mq.star_quiver_database(N=3, k=k, max_cb=12):
        star_db.add(
            q, coulomb_hs=q.coulomb_hs(order=1), order=1, category="class_s"
        )
for sg in star_db[0].quiver.get_subgroups().representatives():
    if not sg.is_trivial:
        q_w = star_db[0].quiver.copy()
        q_w.hs_kwargs = {"group": sg.name}
        star_db.add(
            q_w, id=f"e6_{sg.name}", wreathed_hs=q_w.wreathed_hs(order=1),
            order=1, category="wreathed_star",
        )
q_nc_u = mq.Quiver.star(3, [[4, "[5]"], [2, 1], [2, "[2]"], [1]])
q_nc_os = mq.Quiver.star(
    "SO(6)", [["USp(6)", "[SO(10)]"], ["USp(2)", "SO(2)"], ["USp(2)", "SO(2)"]],
    graph_type="OS",
)
q_dup = mq.Quiver.star(3, [[2, 1], [2, 1], [2, 1]])
for lbl, q in [("non_cls_u", q_nc_u), ("non_cls_os", q_nc_os), ("dup_e6", q_dup)]:
    star_db.add(q, id=lbl, category="custom_star")
mq.save(star_db.unique(by="quiver"), "stars.mqdb")
star_rel = mq.load("stars.mqdb")
print(f"Raw: {len(star_db)} -> unique: {len(star_rel)} | "
      f"dup_e6 rho: {q_dup.get_generating_partitions()}")
print(f"Framed stars: U=({q_nc_u.classify_quiver()}, {q_nc_u.dim_cb}, "
      f"{q_nc_u.dim_hb}) | OS=({q_nc_os.classify_quiver()}, "
      f"{q_nc_os.dim_cb}, {q_nc_os.dim_hb})")
print(f"Wreathed E6^(1) t^1: Z2={star_rel['e6_Z2'].wreathed_hs.coeff(1)}, "
      f"Z3={star_rel['e6_Z3'].wreathed_hs.coeff(1)}, "
      f"S3={star_rel['e6_S3'].wreathed_hs.coeff(1)}")
\end{lstlisting}
\begin{lstlisting}[style=mqoutput]
Raw: 9 -> unique: 8 | dup_e6 rho: [[1, 1, 1], [1, 1, 1], [1, 1, 1]]
Framed stars: U=(Good, 13, 18) | OS=(Good, 10, 20)
Wreathed E6^(1) t^1: Z2=52, Z3=30, S3=28
\end{lstlisting}

\subsection{Exhaustive FI-Deformation Scans and Non-Star Tunneling}\label{subsec:bfs_mqdb}

Mass deformations of 6d orbi-instantons and 4d Class $\mathcal{S}$ theories act on their magnetic quivers through FI subtractions with $\UU(m)$ rebalancing as in \eqref{eq:um_rebalancing} (\Cref{subsec:fi_deformations}) \cite{Giacomelli:2024ycb}. Star topology, however, need not hold at intermediate steps. Whenever a subtraction crosses the central hub of a star quiver $Q_0 \in \mathcal{S}$, the rebalancing node can bridge two or more legs, producing a two-hub or cyclic quiver $Q_1 \notin \mathcal{S}$ before a later subtraction lands back on $Q_2 \in \mathcal{S}$ \cite{Giacomelli:2024ycb}. A scan restricted to $\mathcal{S}$ at each step therefore misses star-shaped endpoints. Starting from seed quivers at fixed $h = \dim_{\mathbb{H}}\mathcal{M}_H$ and depth bound $d_{\max} \ge 0$ (\texttt{max\_\allowbreak{}tunnel\_\allowbreak{}depth}), \texttt{run\_\allowbreak{}bfs\_\allowbreak{}pipeline} instead scans multi-step chains ($1 \le k \le d_{\max} + 1$) of the form
\begin{equation}\label{eq:tunnel_chain}
Q_0 \xrightarrow{\; m_1 T_1 \;} Q_1 \xrightarrow{\; m_2 T_2 \;} \cdots \xrightarrow{\; m_k T_k \;} Q_k \coma Q_0, Q_k \in \mathcal{S} \coma Q_1, \dots, Q_{k-1} \notin \mathcal{S} \coma
\end{equation}
where $\mathcal{S}$ denotes the set of star-shaped quivers and each balanced quiver $Q_j$ remains connected with $\dim_{\mathbb{H}}\mathcal{M}_H(Q_j) = h$ after subtracting $m_j \cdot T_j$. For $d_{\max} = 0$, only single steps ($k = 1$) inside $\mathcal{S}$ are kept. Choosing $d_{\max} \ge 1$ instead traverses up to $d_{\max}$ non-star intermediates and records the resulting flows $Q_0 \to Q_k$ (such as $D_5 \to D_4$) inside a \texttt{DatabaseGraph}. Since different deformation sequences can reach the same quiver up to vertex relabeling (or frozen-node markers), \texttt{get\_\allowbreak{}quiver\_\allowbreak{}id} identifies isomorphic theories by combining Weisfeiler--Lehman invariants \cite{Weisfeiler:1976,Shervashidze:2011} with isomorphism checks \cite{Cordella:2004}. Intermediate generations of quivers are saved on disk through \texttt{DiskQueue}, keeping only the identifiers of visited theories in memory.

\begin{figure}[t!]
\captionsetup[subfigure]{justification=centering}
\centering
\begin{subfigure}[b]{0.31\textwidth}
\centering
\begin{tikzpicture}[baseline=0,font=\footnotesize,scale=0.82]
    \node[node, label=left:{$5$}, fill=red!65] (n0) at (0.396, -0.038) {};
    \node[node, label=right:{$2$}, fill=red!65] (n1) at (1.051, -0.102) {};
    \node[node, label=right:{$1$}] (n2) at (-0.235, 2.3) {};
    \node[node, label=right:{$2$}, fill=green!50] (n3) at (-0.121, 1.722) {};
    \node[node, label=right:{$3$}, fill=red!65] (n4) at (0.01, 1.143) {};
    \node[node, label=right:{$4$}, fill=red!65] (n5) at (0.17, 0.56) {};
    \node[node, label=right:{$1$}] (n6) at (-0.672, -2.212) {};
    \node[node, label=right:{$2$}] (n7) at (-0.449, -1.667) {};
    \node[node, label=right:{$3$}, fill=green!50] (n8) at (-0.21, -1.123) {};
    \node[node, label=right:{$4$}, fill=red!65] (n9) at (0.06, -0.582) {};
    \draw (n0) -- (n1);
    \draw (n0) -- (n5);
    \draw (n0) -- (n9);
    \draw (n2) -- (n3);
    \draw (n3) -- (n4);
    \draw (n4) -- (n5);
    \draw (n6) -- (n7);
    \draw (n7) -- (n8);
    \draw (n8) -- (n9);
\end{tikzpicture}
\caption{$\UV$ star of type $E_7$ ($\dim_{\mathbb{H}}\mathcal{M}_C = 26$).}
\label{fig:seed_e7}
\end{subfigure}
\hfill
\begin{subfigure}[b]{0.35\textwidth}
\centering
\begin{tikzpicture}[baseline=0,font=\footnotesize,scale=0.82]
    \node[node, label=right:{$1$}] (n0) at (0.979, -2.183) {};
    \node[node, label=right:{$1$}, fill=red!65] (n1) at (1.469, 1.769) {};
    \node[node, label=left:{$2$}, fill=red!65] (n2) at (0.505, 1.412) {};
    \node[node, label=right:{$1$}, fill=red!65] (n3) at (-0.013, 2.3) {};
    \node[node, label=left:{$1$}] (n4) at (-2.142, -1.067) {};
    \node[node, label=above:{$2$}] (n5) at (-1.209, -0.777) {};
    \node[node, label=right:{$3$}, fill=green!50] (n6) at (-0.191, -0.534) {};
    \node[node, label=right:{$2$}] (n7) at (0.441, -1.368) {};
    \node[node, label=right:{$2$}, fill=orange!65] (n8) at (0.16, 0.448) {};
    \draw (n0) -- (n7);
    \draw (n1) -- (n2);
    \draw (n2) -- (n3);
    \draw (n2) -- (n8);
    \draw (n4) -- (n5);
    \draw (n5) -- (n6);
    \draw (n6) -- (n7);
    \draw (n6) -- (n8);
\end{tikzpicture}
\caption{Two-hub intermediate ($\dim_{\mathbb{H}}\mathcal{M}_C = 14$).}
\label{fig:tunnel_mid}
\end{subfigure}
\hfill
\begin{subfigure}[b]{0.29\textwidth}
\centering
\begin{tikzpicture}[baseline=0,font=\footnotesize,scale=0.82]
    \node[node, label=right:{$1$}] (n0) at (0.501, -2.3) {};
    \node[node, label=right:{$1$}] (n1) at (-0.501, 2.3) {};
    \node[node, label=right:{$2$}] (n2) at (-0.259, 1.186) {};
    \node[node, label=above left:{$3$}] (n3) at (0.0, 0.0) {};
    \node[node, label=right:{$2$}] (n4) at (0.258, -1.186) {};
    \node[node, label=left:{$1$}, fill=orange!65] (n5) at (-1.226, -0.267) {};
    \node[node, label=right:{$1$}, fill=orange!65] (n6) at (1.226, 0.267) {};
    \draw (n0) -- (n4);
    \draw (n1) -- (n2);
    \draw (n2) -- (n3);
    \draw (n3) -- (n4);
    \draw (n3) -- (n5);
    \draw (n3) -- (n6);
\end{tikzpicture}
\caption{Class $\mathcal{S}$ star in the $\IR$ ($\dim_{\mathbb{H}}\mathcal{M}_C = 10$).}
\label{fig:tunnel_ir}
\end{subfigure}
\caption{Non-star tunnel \texttt{"D5->D4"} at $\dim_{\mathbb{H}}\mathcal{M}_H = 2$, generated with \texttt{.to\_tikz()}: (a) the seed quiver at $N = 5$ from \texttt{e7\_\allowbreak{}quiver\_\allowbreak{}database} showing the subquiver $2 \cdot D_5$ (red) and remaining junctions (green); (b) the non-star intermediate with a $\UU(2)$ rebalancing bridge (orange) between two hubs of degree $3$ and the next subquiver $D_4$; and (c) the Class $\mathcal{S}$ star of type $A_2$ with four punctures $([1^3]^2, [2, 1]^2)$ and two $\UU(1)$ rebalancing leaves (orange).}
\label{fig:e7_tunnel}
\end{figure}

We illustrate this two-step flow in \Cref{fig:e7_tunnel} on the seed quiver with $N = 5$ and $\dim_{\mathbb{H}}\mathcal{M}_H = 2$ from \texttt{e7\_\allowbreak{}quiver\_\allowbreak{}database} (\Cref{fig:seed_e7}). Its $\UV$ partitions are $([3, 2], [1^5], [1^5])$ at $\dim_{\mathbb{H}}\mathcal{M}_C = 26$. Subtracting $2 \cdot D_5$ through the central node $\UU(5)$ produces the non-star intermediate at $\dim_{\mathbb{H}}\mathcal{M}_C = 14$ (\Cref{fig:tunnel_mid}), in which a $\UU(2)$ rebalancing node bridges two hubs of degree $3$. A second subtraction by $D_4$ collapses the upper hub and restores star topology at the four-punctured fixture $([1^3]^2, [2, 1]^2)$ of type $A_2$ with $\dim_{\mathbb{H}}\mathcal{M}_C = 10$ (\Cref{fig:tunnel_ir}). At $d_{\max} = 0$, \texttt{run\_\allowbreak{}bfs\_\allowbreak{}pipeline} stops after one step inside $\mathcal{S}$ at $\dim_{\mathbb{H}}\mathcal{M}_C = 18$ ($([2, 1^2], [1^4], [1^4])$), whereas raising the bound to $d_{\max} = 1$ traverses the two-hub intermediates to recover both $\dim_{\mathbb{H}}\mathcal{M}_C = 10$ and the five-punctured star $([1^2]^5)$ of type $A_1$ at $\dim_{\mathbb{H}}\mathcal{M}_C = 6$:
\begin{lstlisting}[style=mqpython]
seed_e7 = mq.e7_quiver_database(N=5, min_hb=2, max_hb=2)[0]
q_mid = seed_e7.available_deformations()["D5"].apply()
q_ir = mq.deform_quiver(q_mid, "D4")
g0 = mq.run_bfs_pipeline([seed_e7], max_tunnel_depth=0)
g1 = mq.run_bfs_pipeline([seed_e7], max_tunnel_depth=1)
db_e7 = mq.QuiverDatabase(metadata={"seed": "E7_N5_HB2"})
for qid, q in g1.quivers().items():
    db_e7.add(q, id=qid[:10], label=f"star_CB{q.dim_cb}",
              coulomb_hs=q.coulomb_hs(order=2), order=2)
mq.save(db_e7, "e7_stars.mqdb")
rel_e7 = mq.load("e7_stars.mqdb")
print(f"D5->D4 : CB {seed_e7.dim_cb} (star={seed_e7.is_star_shaped()}) -> "
      f"{q_mid.dim_cb} (star={q_mid.is_star_shaped()}) -> "
      f"{q_ir.dim_cb} (legs={q_ir.get_legs_lengths()})")
print(f"d_max=0: {len(g0)} stars, {len(g0.transitions())} flows | "
      f"d_max=1: {len(g1)} stars, {len(g1.transitions())} flows")
print("Tunnels:", [d for _, _, d, _ in g1.transitions() if "->" in d])
print(rel_e7.summary())
\end{lstlisting}
\begin{lstlisting}[style=mqoutput]
D5->D4 : CB 26 (star=True) -> 14 (star=False) -> 10 (legs=[1, 1, 2, 2])
d_max=0: 2 stars, 3 flows | d_max=1: 4 stars, 10 flows
Tunnels: ['D5->D4', 'D7->A3', 'D7->D5', 'A3->A3', 'A6->A2', 'A6->A4', 'D4->A3']
QuiverDatabase (4 records)
--------------------------------------------------------------------------------
   #  ID                                Label                       Order  Status
--------------------------------------------------------------------------------
   0  e8be151cc1                        star_CB26                       2  OK    
   1  933124728a                        star_CB18                       2  OK    
   2  746e78287a                        star_CB10                       2  OK    
   3  9b079b82d8                        star_CB6                        2  OK    
\end{lstlisting}
Parallel and resumable scans at fixed $\dim_{\mathbb{H}}\mathcal{M}_H$ with \texttt{process\_\allowbreak{}hb\_\allowbreak{}seeds} or \texttt{Database\allowbreak{}Graph} are documented, together with format converters, in \href{https://www.amininno.com/mqtools/guides/17_catalogs_and_star_mergers/}{Guide~17} and \href{https://www.amininno.com/mqtools/guides/19_database_io_and_serialization/}{Guide~19} (as well as tutorials~17 and~19).

\section{Future Extensions}\label{sec:future}

We plan several extensions of \texttt{MQTools} for future releases:
\begin{enumerate}
    \item \textit{Integration with \texttt{Solver Agent}}: \texttt{MQTools} will be available as a tool inside \texttt{Solver Agent} \cite{Morgensztern:2026hij}, an agentic-AI framework designed for computations and research in high-energy physics.
    \item \textit{3d mirrors of Argyres--Douglas theories}: We will add constructors for magnetic quivers of 4d Argyres--Douglas and $D_p^b(G)$ theories from irregular punctures in Class $\mathcal{S}$ or Type IIB compactifications on threefold singularities, covering both unitary stars and orthosymplectic mirrors as well as non-simply-laced generalizations \cite{Xie:2012hs,DelZotto:2014kka,Closset:2020scj,Giacomelli:2020ryy,Closset:2020afy,Carta:2021whq,Carta:2021dyx,Carta:2022spy,Carta:2022fxc,Giacomelli:2025zqn}.
    \item \textit{General Fayet--Iliopoulos and mass deformations}: In the present release, \texttt{Quiver\allowbreak{}Deformer} subtracts one connected subquiver $m \cdot T$ at each step. We will extend it to general solutions of \eqref{eq:fi_vacuum} on $|\mathcal{A}|$ nodes and to RG flows triggered by mass deformations of irregular punctures \cite{vanBeest:2021xyt,Bourget:2023uhe,Giacomelli:2024ycb,Giacomelli:2025zqn}. Conversely, given a star-shaped or irregular quiver of type $A$, an inverse search will construct a candidate parent quiver for 6d orbi-instantons together with a sequence of \texttt{fi\_\allowbreak{}nodes} cascades flowing to it.
    \item \textit{Decorated subtraction and generalized quotients}: Future releases will include decorated quiver subtraction \cite{Bourget:2020mez,Bourget:2022ehw,Bourget:2022tmw} together with the decay and fission algorithms for unitary and orthosymplectic quivers \cite{Bourget:2023dkj,Bourget:2024mgn,Lawrie:2024wan}. Hyperk\"ahler quotients over multiple junctions (beyond a single central node) \cite{Hanany:2023tvn,Bennett:2024llh,Bennett:2025edk,Bennett:2026gtm} and quiver polymerization gauging diagonal subgroups of the flavor symmetry between legs \cite{Hanany:2024fqf} will be treated on the same footing. In addition, the resulting Hasse diagrams will carry labels of transverse slices for exceptional nilpotent orbits.
    \item \textit{Discrete anomaly cohomology}: On the symmetry side, \texttt{lifting\_\allowbreak{}obstruction} will be extended to $H^2(BH, \pi_1(G))$ for non-cyclic subgroups $H$ and outer automorphisms, paired with checks of $1$-form symmetries and $2$-group structure constants on general quivers \cite{Gaiotto:2014kfa,Tachikawa:2017gyf,Apruzzi:2021vcu,Bhardwaj:2023zix,Sacchi:2023omn,Arias-Tamargo:2026rrf}. The 't~Hooft anomaly polynomials follow from these data.
    \item \textit{Hall--Littlewood Hilbert series}: Monopole sums become costly when the central node has high rank. For Class $\mathcal{S}$ stars at genus zero and $T_\rho^\sigma[G]$ tails \cite{Cremonesi:2014uva,Lawrie:2026xxx}, one can instead glue puncture factors in the Hall--Littlewood basis \cite{Cremonesi:2014kwa,Cremonesi:2014vla,Bourget:2020xdz}. This removes the monopole sums along the tails and leaves only the sum over dominant fluxes of the central gauge group $G$, equivalently an integral over $G$ by Hall--Littlewood orthogonality \cite{Gadde:2011uv}. We plan to add this gluing routine to \texttt{MQTools} for both unitary and orthosymplectic magnetic quivers.
    \item \textit{3d superconformal index}: Hilbert series count only half-BPS operators. On $S^2 \times S^1$, summing over magnetic fluxes $\mathfrak{m}$ gives the superconformal index $\mathcal{I}(q, \eta)$ of the 3d $\mathcal{N}=4$ theory \cite{Bhattacharya:2008zy,Kim:2009wb,Imamura:2011su,Kapustin:2011jm}, which interpolates between the series of $\mathcal{M}_H$ and $\mathcal{M}_C$ \cite{Razamat:2014pta} and can be refined by discrete gauging on orthosymplectic quivers \cite{Harding:2025vov}.
\end{enumerate}

\subsubsection*{AI Disclosure}

\texttt{MQTools} has been developed with the assistance of Antigravity IDE \cite{google_antigravity_2026}, using Gemini 3.1 Pro, 4 Argon, and 4 Carbon at High effort. AI tools were also used to draft and refine the tutorials and package documentation, improving both code quality and the clarity of the exposition. All test examples for debugging the package were designed by the author, while the implementation of the code itself was carried out with the assistance of AI tools.

\subsubsection*{Acknowledgements}

I thank everybody I have worked with on 3d $\mathcal{N}=4$ SCFTs. Special thanks go to those who taught me everything I know about the subject: F.~Carta, W.~Harding, S.~Giacomelli, C.~Lawrie, and N.~Mekareeya. I would also like to thank M.~Danese, who encouraged me to release \texttt{MQTools} as an independent package. I am supported in part by DOE (HEP) Awards DE-SC0017647 and DE-SC0023719.

\bibliographystyle{JHEP}
\bibliography{mybib}

\end{document}